\documentclass[fleqn,usenatbib]{mnras}

\newif\ifARXIV
\ifdefined\ARXIVBUILD\ARXIVtrue\fi

\usepackage{graphicx}%
\usepackage{tikz}%
\usepackage{amsmath,amssymb,mathtools,mathrsfs,booktabs,multirow}
\usepackage{bm}
\usepackage{xcolor}
\usepackage[normalem]{ulem}
\usepackage{soul}
\usepackage{braket}
\usepackage[separate-uncertainty=true,multi-part-units=single]{siunitx}
\usepackage{scalerel}
\usepackage{enumitem}
\usepackage{bbm}
\usepackage{comment}

\definecolor{Mathematica1}{rgb}{0.368417, 0.506779, 0.709798}
\definecolor{Mathematica2}{rgb}{0.880722, 0.611041, 0.142051}
\definecolor{Mathematica3}{rgb}{0.560181, 0.691569, 0.194885}
\definecolor{darkred}{rgb}{0.545,0,0}
\definecolor{dullblue}{rgb}{0,0.298,0.49}
\definecolor{blue3}{RGB}{31, 119, 180}
\definecolor{andreapurple}{RGB}{130,0,180}
\definecolor{mnraslink}{HTML}{F26939}

\hypersetup{colorlinks=true
,urlcolor=mnraslink
,anchorcolor=mnraslink
,citecolor=mnraslink
,filecolor=mnraslink
,linkcolor=mnraslink
,menucolor=mnraslink
,pagecolor=mnraslink
,linktoc=all
,pdfproducer=medialab}

\newcommand{\md}{\mathrm{d}}

\defcitealias{hamilton2026galactokinetics}{GK1}
\defcitealias{GK2}{GK2}

\newcommand{\me}{\mathrm{e}}

\newcommand{\bJ}{\bm{J}}

\newcommand{\bN}{\bm{N}}
\newcommand{\br}{\bm{r}}
\newcommand{\bk}{\bm{k}}
\newcommand{\bx}{\bm{x}}

\let\btheta\relax
\newcommand{\btheta}{\bm{\theta}}
\newcommand{\bn}{\bm{n}}

\newcommand{\bOm}{\bm{\Omega}}
\newcommand{\nn}{\nonumber}

\newcommand{\p}{\partial}

\newcommand{\pattern}{\Omega_{\mathrm{p}}}

\def\beq{\begin{equation}}
\def\eeq{\end{equation}}

\usepackage{etoolbox}
\robustify{\cite}
\robustify{\citep}
\robustify{\citet}
\robustify{\citealt}
\robustify{\citeauthor}
\robustify{\citeyear}

\ifARXIV
  \makeatletter
  \renewcommand\ps@titlepage{\let\@mkboth\@gobbletwo
    \def\@oddhead{\footnotesize\@journal}\def\@oddfoot{}%
    \def\@evenhead{\footnotesize\@journal\hfill}\def\@evenfoot{}%
    \def\sectionmark##1{}\def\subsectionmark##1{}}
  \renewcommand\ps@headings{\let\@mkboth\markboth
    \def\@oddhead{\Large\hfill{\it\@shorttitle}\hspace{1.5em}\rm\@ddell\thepage}%
    \def\@oddfoot{}%
    \def\@evenhead{\Large\@ddell\thepage\hspace{1.5em}\it\@shortauthor\hfill}%
    \def\@evenfoot{}%
    \def\sectionmark##1{\markboth{##1}{}}\def\subsectionmark##1{\markright{##1}}}
  \renewcommand\ps@myheadings{\let\@mkboth\@gobbletwo
    \def\@oddhead{\Large\hfill\it\rightmark\hspace{1.5em}\rm\@ddell\thepage}%
    \def\@oddfoot{}%
    \def\@evenhead{\Large\@ddell\thepage\hspace{1.5em}\it\leftmark\hfill}%
    \def\@evenfoot{}%
    \def\sectionmark##1{}\def\subsectionmark##1{}}
  \renewcommand\@maketitle{\newpage
    \vspace*{7pt}
    {\raggedright \sloppy
     {\reset@font\huge \bf \@title \par}
     \vskip 16pt
     {\reset@font\LARGE
      \begin{tabular}[t]{@{}l@{}}\let\\=\author@nextline\@author%
      \end{tabular}
      \par}
     \vskip 22pt
    }%
  }
  \makeatother
  \AtBeginDocument{\pagestyle{headings}}
\fi

\title[Theory of radial heating and migration]{Theory of radial heating and migration}

\author[C. Hamilton, S. Modak and M. Winter-Granic]{
Chris Hamilton$^{1,2}$\thanks{E-mail: chamilton@princeton.edu},
Shaunak Modak$^{3,4,1}$
and Mila Winter-Granic$^{1}$
\\
$^{1}$Department of Astrophysical Sciences, Princeton University, Princeton, NJ 08544, USA\\
$^{2}$School of Natural Sciences, Institute for Advanced Study, Princeton, NJ 08540, USA\\
$^{3}$Center for Computational Astrophysics, Flatiron Institute, 162 5th Avenue, New York, NY 10010, USA\\
$^{4}$Canadian Institute for Theoretical Astrophysics, University of Toronto, 60 St.\ George Street, Toronto, ON M5S 3H8, Canada
}

\pubyear{2026}

\begin{document}
\label{firstpage}
\pagerange{\pageref{firstpage}--\pageref{lastpage}}
\maketitle

\begin{abstract}
Gravitational perturbations cause stars in galactic discs to change their orbits over Gyr timescales, driving radial heating and migration. This `radial transport' has been measured in the Milky Way, but there exists no unified theoretical framework with which to interpret the data.
Here, we present a kinetic theory of stochastically-driven radial transport in thin galactic discs. We show that the perturbations driving the transport fall into three dynamical regimes according to their coherence timescales: impulsive, quasilinear, and trapping. We characterize the distribution of action-space kicks in each regime; the second moment of this distribution gives the diffusion coefficients (hence the age--velocity dispersion relation, etc.) while its higher moments determine, e.g., the shape of the migration Green function. We apply these results to transport driven by dark matter substructure, interstellar medium (ISM) density fluctuations, and transient spirals, testing every result against numerical simulations. We compare our models with the transport observed in the Milky Way, and conclude that it was likely dominated by transient spiral structure with some contribution from the ISM; impulsive baths (e.g., dark matter subhaloes) are strongly disfavoured, as they drive too much heating per unit migration. Along the way, we explain why dynamical friction is negligible in disc transport, why the ISM drives the `coolest' transport of any realistic perturbation, why resonant trapping leads to strongly non-Gaussian radial migration, and much more. Within its regime of validity, this paper provides a general framework for describing radial transport as well as a practical toolkit for decoding our Galactic disc's history.
\end{abstract}

\ifARXIV
  \nokeywords
\else
  \begin{keywords}
  diffusion -- galaxies: kinematics and dynamics -- Galaxy: disc -- Galaxy: evolution -- Galaxy: kinematics and dynamics -- ISM: kinematics and dynamics
  \end{keywords}
\fi

  \makeatletter
  \renewcommand\tableofcontents{%
    \section*{CONTENTS}%
    \@starttoc{toc}%
    \vspace{6pt}}
  \renewcommand*\l@section[2]{%
    \ifnum \c@tocdepth >\z@
      \addpenalty{\@secpenalty}%
      \addvspace{0.4em \@plus\p@}%
      \setlength\@tempdima{1.5em}%
      \begingroup
        \parindent \z@ \rightskip \@pnumwidth
        \parfillskip -\@pnumwidth
        \leavevmode \bfseries
        \advance\leftskip\@tempdima
        \hskip -\leftskip
        #1\nobreak\hfil \nobreak\hb@xt@\@pnumwidth{\hss #2}\par
      \endgroup
    \fi}
  \renewcommand*\l@subsection{\@dottedtocline{2}{1.5em}{2.3em}}
  \renewcommand*\l@subsubsection{\@dottedtocline{3}{3.8em}{3.2em}}
  \makeatother
  \setcounter{tocdepth}{2}
  \tableofcontents

\section{Introduction}
\label{sec:Introduction}

How do stars move from one orbit to another? That is arguably \textit{the} central question of galactic disc evolution over secular (multi-Gyr) timescales. It is therefore a question of major relevance for decoding phase space data in the Milky Way \citep{hunt2025milky} and for understanding the connections between present-day, star-dominated galactic discs and the ancient, gas-rich discs observed at high redshifts by JWST (e.g., \citealt{kuhn2024jwst, Smethurst2025}). It is also an essential question when interpreting numerical simulations of galaxies evolving over cosmic time (e.g., \citealt{Ludlow2021-wk, zhang2026enhanced}). Unfortunately, we do not yet possess a consistent, predictive theoretical framework with which to answer it. The purpose of this paper is to begin to develop such a framework.

If the gravitational potential in a galaxy disc was perfectly axisymmetric and constant in time, then disc stars would remain on fixed orbits forever, in particular conserving their azimuthal angular momentum $J_\varphi$ (equivalently, the guiding radius of their parent circular orbit) and radial action $J_R$ (equivalently, their deviations from circularity). Non-axisymmetric and time-dependent fluctuations in the potential, however, can change stellar orbits. A major challenge is to understand which fluctuations are most important for driving changes in $J_\varphi$ (`radial migration') and $J_R$ (`radial heating') in galactic discs, and how these can be connected to observable quantities like the age--velocity dispersion relation (AVR) in the Solar neighbourhood. Many classic theoretical papers have studied aspects of this `orbital transport' problem, and, as we describe below, their historical development foreshadows the three key dynamical regimes around which we organize our own theory.

\begin{figure*}
    \centering
    \begin{tikzpicture}[
        seclink/.style={fill=white, fill opacity=0.95,
                        text opacity=1, rounded corners=1.2pt, inner sep=1.8pt, font=\small},
        citebelow/.style={font=\small, align=center,
                          textwidth=3.3cm}
    ]
        \node[anchor=south west, inner sep=0pt, outer sep=0pt] (regimesimg){\includegraphics[width=0.85\textwidth]{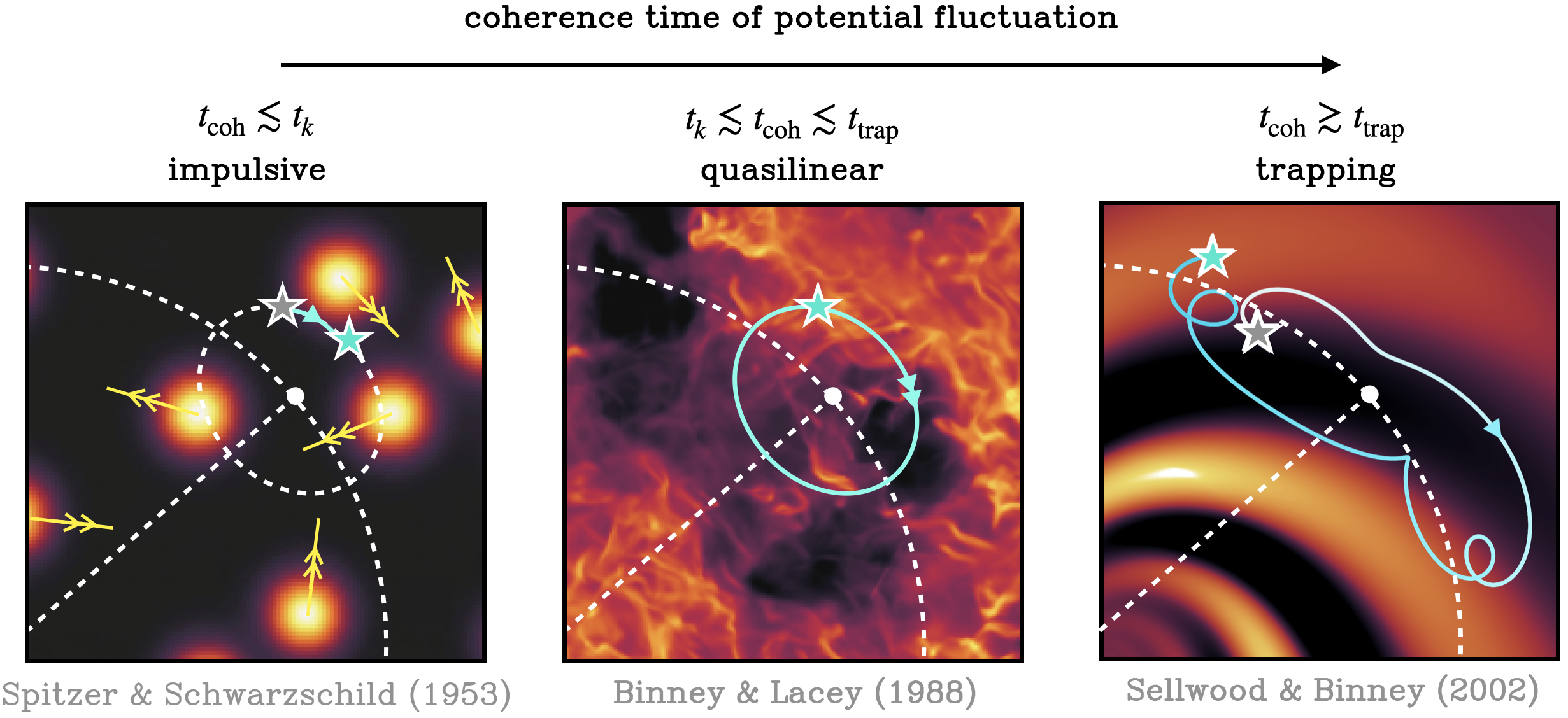}};
        \begin{scope}[x={(regimesimg.south east)},
                      y={(regimesimg.north west)}
        ]
            \node[seclink, anchor=south] at (0.17, 0.095) {\S\ref{sec:White_Noise_Regime}};
            \node[seclink, anchor=south] at (0.50, 0.095) {\S\ref{sec:Quasilinear_Regime}};
            \node[seclink, anchor=south] at (0.85, 0.095) {\S\ref{sec:Nonlinear_Regime}};
        \end{scope}
    \end{tikzpicture}
    \caption{The three dynamical regimes governing stochastically-driven radial transport in galactic discs. The dashed white lines illustrate a star's unperturbed orbit: its guiding centre rotates anticlockwise around the galactic centre (along the large dashed circle), while its epicycle rotates clockwise around the guiding centre (along the small dashed ellipse). The blue lines and arrows indicate the trajectory of the star during a typical interaction in that dynamical regime, and the background illustrations give an idea of the type of fluctuations that might exist in that regime (subhaloes, ISM substructure, and spiral arms, respectively). As explained in \S\ref{sec:demonstration}, the regime is determined by comparing the coherence time of gravitational potential fluctuations, $t_\mathrm{coh}$, to (i) the time $t_k$ for a star's epicyclic motion to cause the fluctuation torque upon it to change sign, given the fluctuation's wavenumber $k$, and (ii) the time $t_\mathrm{trap}$ for the star to be nonlinearly trapped by that fluctuation. The resulting progression from impulsive ($t_\mathrm{coh} \lesssim t_k$) to quasilinear ($t_k \lesssim t_\mathrm{coh} \lesssim t_\mathrm{trap}$) to trapping ($t_\mathrm{coh} \gtrsim t_\mathrm{trap}$) also traces the historical progression of theoretical understanding of radial transport in galactic discs, as indicated by the citations below each panel. We study these individual regimes in \S\S\ref{sec:White_Noise_Regime}, \ref{sec:Quasilinear_Regime}, and \ref{sec:Nonlinear_Regime}, respectively.}
    \label{fig:regimes}
\end{figure*}

First, the earliest work on disc transport considered the scattering of stellar orbits by discrete `clouds' of molecular gas---what we might now more generally call interstellar medium (ISM) substructure---in the \textit{impulsive} approximation, wherein a star is assumed to interact with each cloud on a timescale far shorter than its orbital period. \citet{spitzer1951} first proposed that such impulsive encounters could account for the observed AVR in the Solar neighbourhood, before presenting the first detailed calculation of impulsive heating from ISM clouds two years later ~\citep{spitzer1953}. Their ideas were subsequently extended and refined by many others, including generalizations to three dimensions and more realistic cloud populations (e.g., \citealt{julian1967effect, lacey1984influence, ida1993origin, shiidsuka1999evolution, Aumer2016-pr}). For a more comprehensive history, see~\citet{modak2026interstellar}.

Secondly, significant progress beyond this impulsive treatment came in 1988 with the work of \citet{Binney1988-zy}, hereafter `BL88' (see also \citealt{Kaufman1971-ld,dekker1976spiral,Carlberg1985-gf} for related earlier work). BL88 developed a systematic, \textit{quasilinear} action-space formalism describing orbital heating due to a broad class of weak (but potentially long-lived) gravitational potential fluctuations, including transient spiral structure. Rather than a simple superposition of uncorrelated impulsive kicks, they found that transport behaviour was dictated by the entire spatio-temporal power spectrum of potential fluctuations. Special emphasis was placed on the importance of \textit{resonances} between fluctuation frequencies (e.g., the pattern speed of a spiral) and stellar orbital frequencies. BL88 did not discuss radial migration at length, though their formalism allowed for it. Their work has subsequently inspired modern quasilinear theories that account for, e.g., the self-consistent collective amplification of potential fluctuations
\citep{piPichon2006-ak,fouvry2015secular2,fouvry2015secular,fouvry2015self}.

Thirdly, another step-change in our understanding occurred in 2002 thanks to \citet{Sellwood2002-lv},  hereafter `SB02'. These authors considered the gravitational interaction between a star on a near-circular orbit and a rigidly-rotating spiral arm, whose characteristic lifetime $\tau$ was much longer than the typical orbital period. SB02 made two distinct, but related, discoveries. First, they showed that if the star lies near the spiral's corotation resonance, its radial action $J_R$ will remain approximately invariant under the interaction, whereas its angular momentum $J_\varphi$ might be affected profoundly---in other words, there can be significant radial migration with little or no radial heating. Second, they showed that sufficiently long-lived spirals could \textit{trap} stellar orbits nonlinearly at the corotation resonance, leading to a qualitatively different type of transport than that described by BL88's quasilinear theory. Before 2002, most studies ignored both radial migration and trapping at corotation, but since SB02 these effects have been studied by many authors in numerical simulations with varying levels of sophistication (local vs. global models, models with and without gas accretion, isolated vs. externally perturbed systems, etc.): see, e.g., \citet{Roskar2008, schonrich2009chemical, rovskar2012radial, Minchev2012-ml, bird2012radial, grand2014orbits, vera2014effect, el2016breathing, Aumer2016-pr, daniel2019}.

Yet, the theories of 1953, 1988 and 2002 turn out to be insufficient to explain the full range of transport behaviour reported in numerical simulations and observed in the Milky Way in 2026. For instance, we now know that the ISM does not consist of a collection of spheroidal clouds, but is rather a rich, turbulent medium exhibiting a complex hierarchy of substructures in both space and time. Simulations have shown that this leads to orbital transport fundamentally different from that predicted by the `cloud' paradigm of Spitzer and Schwarzschild \citep{modak2026interstellar}. Also, while BL88's quasilinear work remains inspirational to theorists, its predictions have rarely been verified numerically and the associated heavy formalism has seldom been applied to realistic astrophysical scenarios. And the simple trapping analysis of SB02, valid for a single star interacting with an isolated spiral at its corotation resonance, has never been incorporated into a global kinetic theory and is known to be incomplete when multiple resonances begin to overlap \citep{rovskar2012radial, daniel2019}. Meanwhile, the observations have proceeded apace. Radial migration has been measured in the Milky Way's disc via several distinct methods \citep{Frankel2020-vy, 2025arXiv251209987Z, modak2026analytic}, and turns out to be an efficient process, proceeding approximately as a random walk with a typical disc star undergoing a $\sim 1$\,kpc step in guiding radius every $\sim 1$\,Gyr. When viewed in action space, Milky Way stars' orbits have radially migrated $\sim 10$ times more than they have been radially heated \citep{Frankel2020-vy,2025arXiv251209987Z,modak2026analytic}: we say colloquially that the `heating-to-migration ratio' is $\sim 0.1 \ll 1$, so the transport is `cool'. In short, understanding radial migration mechanisms in detail---and how they are related to heating, and how this might allow us to distinguish one astrophysical scenario from another---turns out to be absolutely key to unravelling the history of our Galaxy. No theory has yet been developed that can synthesize all this transport behaviour into one coherent, predictive framework.

This paper represents our attempt to develop such a theory. For simplicity and tractability, we focus exclusively on \textit{radial} transport here (i.e., radial heating and radial migration, ignoring vertical heating), and idealize the disc as two-dimensional. We also restrict ourselves to transport that is gradual and stochastic, i.e., that accumulates over many orbital periods under a persistent bath of weak potential fluctuations. Thus, we ignore transport that is driven by a small number of strong kicks from, e.g., mergers and infalling satellites \citep{toth1992galactic,velazquez1999sinking,benson2004heating,kazantzidis2008cold,quillen2009radial,bird2012radial}, and that driven by perturbations coherent over multiple Gyr like the Galactic bar \citep{Chiba2020-th,Chiba2021-cc,Chiba2022-qt}. These and other key assumptions are discussed in \S\ref{sec:assumptions}.

Subject to those assumptions, we write down a general transport theory whose central mathematical object is the distribution of action-space kicks---or, more properly, their `single-step transition probability density'. We show how one can extract from this transport theory observables like the AVR and the distribution of guiding-radius changes. We then render the theory analytically tractable by splitting potential fluctuations according to their coherence {timescales}. As illustrated in Figure~\ref{fig:regimes}, it turns out that there are three natural timescale regimes, which map directly onto the historical progression just described. First is the impulsive regime, in which the coherence time $t_\mathrm{coh}$ of potential fluctuations is very short compared to the stars' orbital periods (as studied by Spitzer \& Schwarzschild); second is the quasilinear regime, in which stars may cross multiple peaks and troughs of potential fluctuations within a coherence time (and was the focus of BL88); and third is the trapping regime, in which the coherence time is so long that stars' orbits are topologically altered during a single interaction (which was analysed by SB02). We explain how the regimes arise, how they are connected, and how one can predict and understand transport behaviour quantitatively in each of them, confirming our predictions with explicit numerical simulations. We thereby unify the transport theories of the past and extend them to meet the challenges of the present.

\subsection{Plan of this paper}
\label{sec:plan}

This is a long paper. However, it is not necessary to understand (or even read) the whole thing in order to use the results. The heaviest formalism is confined to \S\ref{sec:formalism} where we lay out the general framework and classify astrophysical perturbations into three dynamical regimes. The next three sections (\S\S\ref{sec:White_Noise_Regime}--\ref{sec:Nonlinear_Regime}) focus on developing concrete results in each of these regimes and backing them up with (astrophysically realistic) numerical examples. Readers who are primarily interested in the Milky Way can skip to \S\ref{sec:MW_anchor}, wherein we apply what we have learned and compare directly with observed transport. We discuss the limitations of our theory and its relation to the last 75 years of literature in \S\ref{sec:Discussion}, and we summarize in \S\ref{sec:Summary}. Many technical details are relegated to Appendices, as is a glossary summarizing the symbols used throughout the paper (Appendix~\ref{app:glossary}).

Below, we provide a more detailed roadmap of the paper.
\begin{itemize}
    \item \underline{\S\ref{sec:formalism}: General framework.} We list our assumptions and simplifications (\S\ref{sec:assumptions}), write down the general transport equations (\S\ref{sec:Kinetic_theory}), and take their diffusive limit as a special case (\S\ref{sec:diffusion_approximation}). We then introduce the impulsive, quasilinear and trapping regimes (\S\ref{sec:demonstration}), and collect the Milky Way measurements that we will compare with throughout the text (\S\ref{sec:appyling_theory}).
    \item \underline{\S\ref{sec:White_Noise_Regime}: The impulsive regime.} This section deals with gravitational perturbations that decorrelate before a star's orbit can respond. We develop several general results (\S\ref{sec:impulsive_coefficients}) and then apply them to white noise and fuzzy dark matter (\S\ref{sec:white_noise_examples}) and to subhaloes and compact clouds (\S\ref{sec:dm-substructures}).
    \item \underline{\S\ref{sec:Quasilinear_Regime}: The quasilinear regime.} This section focuses on somewhat longer-lived fluctuations where the star's orbital motion during a correlation time is significant to the interaction. We treat separately fluctuations in the long- (\S\ref{sec:QL_Stochastic_Long_Int}) and short-wavelength (\S\ref{sec:QL_Stochastic_Short_Int}) regimes, and apply the results to the turbulent interstellar medium (\S\ref{sec:ism}).
    \item \underline{\S\ref{sec:Nonlinear_Regime}: The trapping regime.} Sufficiently long-lived/strong fluctuations can trap stars at resonances and release them far from where they started. We focus on trapping at the corotation resonance, showing that the transition density is far from Gaussian and the transport is not necessarily diffusive (\S\ref{sec:trapping_kernel}). We apply this to transient spirals (\S\ref{sec:spiral_structure}), testing our predictions against simulations of isolated transients.
    \item \underline{\S\ref{sec:MW_anchor}: The Milky Way.} We ask what has driven the transport of stars in our Galactic disc, first with analytic arguments (\S\ref{sec:MW_analytic_arguments}) and then with more realistic simulations including transient spirals and the ISM (\S\ref{sec:MW_numerical}).
    \item \underline{\S\ref{sec:Discussion}: Discussion.} We discuss the limitations of the theory (\S\ref{sec:limitations}), offer some opinions on how one ought to measure transport in data and in simulations (\S\ref{sec:methodology}), and relate our results to the prior literature (\S\ref{sec:Literature}).
    \item \underline{\S\ref{sec:Summary}: Summary.} We list the main results of the paper and write down some outstanding questions.
    \item \underline{Appendices.} We provide a glossary of symbols (Appendix~\ref{app:glossary}), validate the test-particle paradigm numerically (Appendix~\ref{app:friction}), demonstrate the self-averaging of fluctuations in an explicit example (Appendix~\ref{app:selfaveraging}), and explain how we constructed our impulsive-regime numerical experiments (Appendix~\ref{app:impulsive_check}).
\end{itemize}
And you, dear reader, can reproduce every figure and number in this paper using the code at \url{https://github.com/hamiltonchris20/radial-heating-migration}.

\section{General framework}
\label{sec:formalism}

We begin in \S\ref{sec:assumptions} by listing the assumptions necessary to construct our transport theory, as well as some simplifications which are not strictly necessary but will make our exposition much more straightforward. Then in \S\ref{sec:Kinetic_theory}, we write down the general transport theory formalism. In \S\ref{sec:diffusion_approximation}, we introduce the diffusion approximation, and show how the associated diffusion coefficients can be used to describe radial heating and migration when that approximation is valid. In \S\ref{sec:demonstration}, we show that potential fluctuations fall naturally into three dynamical regimes according to their coherence time, and in \S\ref{sec:appyling_theory}, we set out the steps that we will follow, and the Milky Way measurements that we will use when we apply the theory to astrophysically relevant situations.

\subsection{Assumptions and simplifications}
\label{sec:assumptions}

We wish to construct a theory that can describe the radial heating (by which we mean any permanent change in a star's radial action $J_R$) and radial migration (any permanent change in its angular momentum $J_\varphi$) that occurs in galactic discs. In order to do this, we must make a few key assumptions, which we now list. Several of these are discussed in more detail in \S\ref{sec:limitations}.

\underline{Assumption 1} \textit{Mean field and weak fluctuations}. We assume that the galaxy's gravitational potential is dominated by an axisymmetric `mean field', i.e., the non-axisymmetric fluctuations are weak. More precisely, we assume that the mean field Hamiltonian (comprised of kinetic and mean-field potential terms) admits a set of angle-action coordinates $(\btheta, \bJ)$ with which we can describe stellar orbits. The non-axisymmetric fluctuations must be sufficiently weak that the mean field, as well as the orbital action of any disc star, only changes significantly on some \textit{relaxation timescale} $t_\mathrm{relax} \gg t_\mathrm{dyn}$, where $t_\mathrm{dyn}$ is the typical orbital timescale. Measurements of stellar kinematics tell us this is a good assumption for the recent history of the Milky Way disc (e.g., \citealt{Mackereth2019-cq}), although it must break down within the central few kpc where the potential is dominated by the bar \citep{hunt2025milky}. It might also break down in low mass and/or high-redshift galaxies whose shallow potentials are more susceptible to strong, rapidly-varying gas feedback \citep{el2016breathing, bland2025turbulent}, or during a major merger \citep{funakoshi2025thick}.

\underline{Assumption 2} \textit{Stationary and self-averaging fluctuations}. We assume that the (probabilistic) evolution of a star through two-dimensional action space can be derived from a statistically-stationary ensemble of potential fluctuations---or, more precisely, that the statistics of the fluctuations change on timescales $\gtrsim t_\mathrm{relax}$, i.e., at least several Gyr. We also assume that each random realization of the potential fluctuations deviates only weakly from the ensemble average of all possible realizations, so that the statistical evolution of the disc (and quantities measured at the population level, like the AVR) is independent of which particular realization we chose, even though the dynamics of any individual star \textit{is} realization-dependent. A system with this property is said to be \textit{self-averaging} \citep{brout1959statistical,mezard1987spin}. A corollary is that ensemble-averages and time-averages (on timescales $\gg t_\mathrm{coh}$, where $t_\mathrm{coh}$ is the coherence timescale of the fluctuations, but still $\ll t_\mathrm{relax}$) are equivalent, which is the \textit{ergodicity} of a stationary random process in its usual sense; and that $\btheta$-averages are equivalent too, because the fluctuation statistics are axisymmetric and the populations we follow are phase-mixed (see Simplification 4 below). We need self-averaging because we have only one Galaxy to observe, and no means of averaging over the ensemble of which it is supposed to be a typical member. While making this assumption is standard in the kinetic theory of stellar systems, it is not self-evidently true and indeed is known to break down in some idealized experiments \citep{roule2025long}. We test it for transient spirals in Appendix~\ref{app:selfaveraging}, finding it to hold at the $\sim 10$ per cent level in realistic cases.

\underline{Assumption 3} \textit{Independence of successive kicks.}
We assume successive action space kicks to be statistically independent whatever their source, so that the accumulation of action changes can be treated as a Markov process. This assumption is again standard, although it may be invalidated if the potential fluctuations in question depend on the history of the system. The most important such scenario is probably the groove instability cycle of \citep{sellwood2014transient}, where the pattern speed of one spiral perturbation is tied directly to the pattern speed of its predecessor.
\\ \\
In addition to these assumptions, we also make some simplifications which render the theory more tractable, but could, in principle, be relaxed.
\\ \\
\underline{Simplification 1} \textit{Nearly-circular orbits.} We focus on disc stars whose orbits are sufficiently close to circular that they can be described within a nearly-epicyclic\footnote{We say `nearly' epicyclic because it often turns out to be important to include the leading finite-$J_R$ corrections to the orbital frequencies \citep{dehnen1999improving,hamilton2026radial}, and our formalism allows for this.} approximation, i.e., that the parameter
\begin{align}
    \epsilon \equiv \bigg(\frac{\langle J_R\rangle}{J_\varphi}\bigg)^{1/2}
      = \sqrt{\frac{\gamma}{2}}\,\frac{\sigma}{V}
    \label{eqn:epsilon_def}
\end{align}
is small (e.g., \citealt[hereafter \citetalias{hamilton2026galactokinetics}]{hamilton2026galactokinetics}); corrections to the theory are typically $\mathcal{O}(\epsilon^2)$. Here, $\langle J_R \rangle$ is the mean radial action of stars with angular momentum $J_\varphi$ (see equation \eqref{eqn:meanJR} below), $\sigma$ is the radial velocity dispersion, $V$ is the circular speed, and $\gamma \equiv 2\Omega/\kappa$, where $\Omega$ is the circular frequency and $\kappa$ is the radial epicyclic frequency ($\gamma = \sqrt{2}$ for a flat rotation curve). In this approximation, a star oscillates about its guiding radius $R_\mathrm{g}$, defined by $J_\varphi = R_\mathrm{g}V(R_\mathrm{g})$, with epicyclic amplitude $a$, where
\begin{equation}
    J_R = \tfrac{1}{2}\kappa a^2, \qquad \langle J_R\rangle = \frac{\sigma^2}{\kappa},
    \label{eqn:epicycle}
\end{equation}
so that a star with $J_R = \langle J_R\rangle$ has $a = \sqrt{2}\,\sigma/\kappa$. All our numerical examples use a flat rotation curve, with circular speed $V(R) = V_0 = 220\,\mathrm{km\,s^{-1}}$ and unit of length $R_0 = 1$\,kpc, so that $\Omega = V_0/R$ and $\kappa = \sqrt{2}\,\Omega$; at $R = 8R_0$ the orbital period is $t_\mathrm{dyn} = 2\pi R/V_0 = 223$\,Myr. For reference, at the Solar circle $\epsilon \simeq 0.11$ for a population with $\sigma = 30\,\mathrm{km\,s^{-1}}$. This simplification is what allows us to make extensive use of the \textit{galactokinetics} formalism developed in \citetalias{hamilton2026galactokinetics} and \citet[hereafter \citetalias{GK2}]{GK2}. The insights we gain here should still hold qualitatively, but may not hold quantitatively, for significantly hotter stellar populations.

\underline{Simplification 2} \textit{Ignoring dynamical friction.}
A star subjected to stochastic gravitational potential fluctuations of the sort described above gets kicked around in action space. But in addition, the existence of that individual star causes some perturbation in the distribution of other stars (and/or gas, dark matter, etc.), and that perturbation backreacts on the original star---this is `dynamical friction'. In other words, dynamical friction is the price that the star pays for its own contribution to the potential fluctuations in the galaxy. It is a \textit{discreteness} effect, arising from the fact that (at least some of) the potential fluctuations in the system are due to the finite number of stars $N$. Dynamical friction on stars is therefore negligible in the limit $N\to \infty$.

We will ignore dynamical friction throughout this paper, which means we are assuming that the fluctuations kicking our stars around are $N$-independent. This is almost always true in disc dynamics since the `external' potential fluctuations like those due to the ISM and dark matter substructure typically dominate over finite-$N$ discreteness noise.

Note this simplification does not exclude fluctuations that are generated, in whole or in part, by the disc stars themselves, e.g., through collective amplification (`dressing') of the aforementioned external perturbations \citep{julian1966non, chavanis2023secular}, or through (e.g., spiral) instabilities, since in neither of these cases does the fluctuation amplitude depend on $N$. The only time friction is \textit{not} negligible is in stable, isolated (and astrophysically unrealistic) pure $N$-body discs (e.g., \citealt{Sellwood2012-ro,fouvry2015secular,hamilton2024kinetic,roule2025long,Binney2026}) in which neither `background noise' nor collisionless instabilities can swamp the finite-$N$ fluctuations. Our formalism is simply invalid there---see \S\ref{sec:Literature} for further discussion.

The neglect of dynamical friction has the useful corollary that massive stars and massless test particles behave identically, even when the massive stars contribute significantly to the potential fluctuations. That is, \textit{provided we supply the correct gravitational forcing}, we can treat all our stars as test particles. Said differently, if we run an $N$-body simulation with $N \to \infty$ massive stars, extract the gravitational forcing from that simulation, and then integrate a set of test particles with the same initial conditions through that force field, the test particles and massive stars will behave in the same way. This fundamental point is sometimes misunderstood or misinterpreted, so we demonstrate it explicitly in Appendix~\ref{app:friction}.

\underline{Simplification 3} \textit{Ignoring vertical structure.}  We assume that the radial heating and migration of stars does not depend on their vertical dynamics, so we can perform calculations as if the disc were two-dimensional. This approximation should be good as long as the in-plane component of the gravitational fluctuations is roughly independent of vertical position, which is true for the interaction between a disc of stars with scale height $H$ and the fluctuations produced by any surrounding bath of fluctuations with scale radius $\gg H$, since the statistics of those fluctuations are then the same throughout the thickness of the disc. Fuzzy dark matter (FDM), which we work through in \S\ref{sec:white_noise_examples}, is one example. However, this approximation can sometimes fail for fluctuations confined near the disc plane, such as ISM substructures, since these act differently on stars which make different vertical excursions away from the midplane. Sometimes, the effect of this vertical motion can be captured straightforwardly, by multiplying two-dimensional results with a simple scalar `vertical suppression factor' $\xi$ \citep{modak2026interstellar}; then the theory developed here will be accurate up to overall factors of $\xi$. In other cases, however, this approach can break down and inclusion of the vertical dynamics can explicitly alter, e.g., the predicted power-law index of the AVR \citep{lacey1984influence}.

\underline{Simplification 4} \textit{Ignoring angle-space structure.} Our theory will track the distribution of stars over the actions $\bJ$ only, and not over the orbital angles $\btheta$. Equivalently, whenever we speak of a `population' of stars---be it the disc as a whole or some sub-population within it---we assume that the members of that population are phase-mixed (i.e., their angles are distributed uniformly), and we ask only how the population spreads through action space (e.g., we never calculate angle-space diffusion coefficients). Ignoring the angle-space structure makes the theory much simpler. One obvious downside is that the theory is, at least formally, unable to describe the transport of stars via explicitly angle-dependent mechanisms, like those trapped in our Galactic bar's corotation resonance (e.g., \citealt{Chiba2020-th,Chiba2021-cc}). On the other hand, \cite{wintergranic2026stochastic} showed that, at least for ISM-driven transport, knowledge of the action-space diffusion tensor was enough to reproduce the \textit{full} six-dimensional (angle plus action) space behaviour, i.e., that the phase-mixed assumption was not at all restrictive. Given this, we expect the results of this paper will actually apply more widely than this simplification might suggest.

\subsection{Radial transport theory}
\label{sec:Kinetic_theory}

We now use the assumptions and simplifications listed in \S\ref{sec:assumptions} to set up our transport theory. We follow closely the notation that we used in \citetalias{hamilton2026galactokinetics}, although we also define quantities explicitly when their meaning is not obvious. A glossary of symbols used is provided in Appendix~\ref{app:glossary}.

The dominant mean field (Assumption 1) and neglect of vertical motion (Simplification 3) imply that we can describe orbits with the standard in-plane angle-action coordinates $\btheta = (\theta_\varphi, \theta_R)$ and $\bJ = (J_\varphi, J_R)$, with associated frequencies $\bm{\Omega}(\bJ) = (\Omega_\varphi, \Omega_R)$.
We then introduce the \textit{transition density} $W(\Delta \bJ \vert \bJ)$, the probability density that a star currently at $\bJ$ receives a kick $\Delta \bJ$ during a time interval $\Delta t$. We choose $\Delta t$ to be longer than the coherence time of the fluctuations, $t_\mathrm{coh}$ (which we will define carefully below), but shorter than the time $t_W$ over which the star wanders into a part of the disc where $W$ is significantly different:
\begin{align}
    t_\mathrm{coh} \ll \Delta t \ll t_{W}.
    \label{eqn:Delta_t_window}
\end{align}
In a single realization of the fluctuating potential, a star with a given $\bJ$ and $\btheta$ receives one definite kick. A probability distribution of kicks only appears once we average, so we define $W$ as an average over all realizations of the fluctuating potential and over the star's angles $\btheta$ (i.e., over where the star is on its orbit). Because the fluctuations are statistically stationary (Assumption 2), $W$ does not depend on the time at which the star receives the kick. We may average over $\btheta$ because the populations we follow are phase-mixed (Simplification 4). An average over realizations describes an ensemble of galaxies rather than our own Galaxy in particular, so to apply $W$ to our Galaxy we must assume that the Galaxy is self-averaging (Assumption 2). We test this assumption in Appendix~\ref{app:selfaveraging}.

Note that this same $W$ applies to every star with action $\bJ$, whatever its mass, because gravity accelerates all masses equally, and, once dynamical friction has been dropped (Simplification 2), a star's mass appears nowhere in its equation of motion. Similarly, a star's equation of motion does not depend on other passive labels such as age, chemical abundances, etc., so as a result, the theory we develop below applies unchanged to any sub-population selected on any of these passive labels, provided it is \textit{closed}, i.e., no stars enter or leave it.

By Simplification 4, any population of stars we wish to follow can be described by a density over actions alone, which we write as $P(\bJ, t)$. Assumption 3 then allows us to build the evolution of $P$ out of $W$: because successive kicks are statistically independent, the evolution is Markovian, and $P$ obeys a master equation balancing what flows into each $\bJ$ against what flows out over the interval $\Delta t$ (e.g.,
\S7.4.1 of \citealt{Binney2008-ou}):
\begin{align}
    \frac{\p P}{\p t} = \frac{1}{\Delta t}\int \md (\Delta \bJ) &\Big[ W(\Delta \bJ \vert \bJ - \Delta \bJ) P(\bJ - \Delta \bJ, t) \nn \\
    & - W(\Delta \bJ \vert \bJ) P(\bJ, t) \Big].
    \label{eqn:master_equation}
\end{align}
Two special choices of $P$ will recur throughout this paper. First, if we wish to consider an entire disc of stars, we can take $P$ to be the angle-averaged distribution function (DF) $f_0$, i.e.
\begin{align}
    {f_0(\bJ, t) \equiv \frac{1}{(2\pi)^2}\int \md \btheta \, f(\btheta, \bJ, t)},
    \label{eqn:f0_definition}
\end{align}
where $f(\btheta,\bJ,t)$ is the DF of the disc in angle-action space normalized so that $\int \md\btheta \, \md\bJ \, f(\btheta, \bJ, t) = M$ is the mass in stars. Second, if we instead consider a population born at a single action $\bJ_0$, then we take $P$ to be the Green function $G(\bJ, t \vert \bJ_0)$ of equation~\eqref{eqn:master_equation}. These two objects are used to answer quite different questions---for instance, $f_0$ might be used to calculate the AVR at fixed guiding radius, whereas $G$ is what one uses to model radial migration from Milky Way data (\S\ref{sec:MW_anchor}).

We will find it useful to rewrite the master equation~\eqref{eqn:master_equation} in terms of the moments of $W$, defined as
\begin{align}
    {\langle \Delta J_{i_1} \cdots \Delta J_{i_n}\rangle_\mathrm{ens} \equiv \int \md (\Delta \bJ)\, \Delta J_{i_1} \cdots \Delta J_{i_n} \, W(\Delta \bJ \vert \bJ),}
    \label{eqn:KM_moments}
\end{align}
where the subscript `$\mathrm{ens}$' denotes an ensemble average, a distinct operation from the phase space average $\langle ... \rangle$ used elsewhere in this paper.\footnote{We defined the phase space average in equation~(37) of
\citetalias{hamilton2026galactokinetics}, and reproduce it here for ease of reference:
\begin{equation}
    \langle q \rangle = \frac{1}{M} \int \md \btheta \, \md \bJ \, f(\btheta,
    \bJ) \, q(\btheta, \bJ).
    \label{eqn:brackets}
\end{equation}
We always take the integral here over all $\btheta$ and $J_R$, but typically only over a finite domain of $J_\varphi$. The quantities $f$ and $M$ are then the DF and total stellar mass of only those stars within that $J_\varphi$ domain. We will make the $J_\varphi$ integration domain clear whenever necessary in what follows.}
Note that the two averages are over different things---one over realizations of the fluctuating potential and over $\btheta$ at fixed $\bJ$, the other over the stars at fixed time---and we distinguish them explicitly because certain expressions like \eqref{eqn:heating_rate_exact} below involve both at once. The two are linked by Assumption 2: in a self-averaging disc, the average kick received by the stars of our one Galaxy that share the same $\bJ$ equals its ensemble average.
Expanding the integrand of \eqref{eqn:master_equation} in powers of $\Delta \bJ$ gives the Kramers--Moyal series (see, e.g., \citealt{Van_Kampen1992-hq}, or Appendix A of \citealt{caputo2026evolution}):
\begin{align}
    {\frac{\p P}{\p t} = \sum_{n \geq 1} \frac{(-1)^n}{n!} \frac{\p^n}{\p J_{i_1} \cdots \p J_{i_n}} \left[ \frac{\langle \Delta J_{i_1} \cdots \Delta J_{i_n}\rangle_\mathrm{ens}}{\Delta t} P \right].}
    \label{eqn:kramers_moyal}
\end{align}
This expansion is equivalent to the master equation~\eqref{eqn:master_equation}.

We now discuss how the quantities just defined are related to heating and migration. The most basic question one can ask about radial heating is the rate at which the mean radial action over some domain of action space,
\begin{equation}
    \langle J_R \rangle = \frac{(2\pi)^2}{M} \int \md \bJ\,J_R\,f_0(\bJ, t),
    \label{eqn:meanJR}
\end{equation}
evolves in time (here $M$ is the mass in stars enclosed in the domain of interest). Taking the time derivative of \eqref{eqn:meanJR} and using the master equation~\eqref{eqn:master_equation} directly with $P=f_0$, one finds that $\md \langle J_R\rangle/\md t$ is just the phase space average of the \textit{first} moment of the kick distribution:
\begin{align}
    \frac{\md \langle J_R \rangle}{\md t} = \bigg\langle \frac{\langle \Delta J_R \rangle_\mathrm{ens}}{\Delta t} \bigg\rangle .
    \label{eqn:heating_rate_exact}
\end{align}
Note that no truncation of the Kramers--Moyal series is involved, nor must $W$ be Gaussian for \eqref{eqn:heating_rate_exact} to hold.

The mean radial action $\langle J_R \rangle$ tells us about average properties of the stellar population, but not about the motions of individual stars. The latter are better captured by the root-mean-square change in radial action,
\begin{align}
    \mathrm{rms} \,\delta J_R(t)  &\equiv \bigg( \frac{1}{N}\sum_{i=1}^N [J_R^i(t)-J_R^i(0)]^2 \bigg)^{1/2},
    \label{eqn:rms_delta_JR_definition}
\end{align}
where the index $i = 1,...,N$ labels individual stars. In general this quantity cannot be calculated from $f_0$ alone---for instance, two stars could swap places in action space, and this would modify rms $\delta J_R$ without causing any change to $f_0$. Instead, we must calculate the Green function $G$; then the right hand side of \eqref{eqn:rms_delta_JR_definition} is just the square root of the quantity
\begin{align}
    \int \md \bJ_0 \, P(\bJ_0, 0) \int \md \bJ \, G(\bJ, t  \vert \bJ_0) \, (J_R - J_{R,0})^2.
    \label{eqn:rms_from_propagator}
\end{align}
On the other hand, it is possible to sidestep the calculation of $G$ in special cases. For instance, if we are studying a population of stars that have been heated in $J_R$ by an amount much larger than their typical initial $J_R$ values, then we must have
\begin{align}
    \mathrm{rms} \, \delta J_R \simeq \langle J_R^2 \rangle^{1/2},
    \label{eqn:rms_deltaJR_cold}
\end{align}
which is a moment of $f_0$ alone, so the Green function is never required. This simplifies even further if the DF happens to follow the Schwarzschild form
\begin{equation}
     f_0(\bJ) =  \frac{F_0}{2\pi \langle J_R \rangle}\,\me^{-J_R/\langle J_R\rangle},
     \label{eqn:Schwarzchild}
 \end{equation}
since in that case $\langle J_R^2 \rangle = 2\langle J_R\rangle^2$, so that $\mathrm{rms} \, \delta J_R \simeq \sqrt{2}\,\langle J_R \rangle$. Here $F_0(J_\varphi) \equiv 2\pi\int \md J_R\, f_0$ is the distribution of angular momentum \citepalias[equation~24 of][]{hamilton2026galactokinetics}. We will often draw the initial conditions of our numerical experiments from \eqref{eqn:Schwarzchild}, but we will not assume that the DF retains this form as it evolves; in general it does not (see \S\ref{sec:radial_heating_theory}).

Analogously, we are also interested in the rms change in angular momentum,
\begin{align}
    \mathrm{rms} \,\delta J_\varphi(t)  &\equiv \bigg( \frac{1}{N}\sum_{i=1}^N [J_\varphi^i(t)-J_\varphi^i(0)]^2 \bigg)^{1/2},
    \label{eqn:rms_delta_Jphi_definition}
\end{align}
which is a basic measure of radial migration. This can be calculated as the square root of the expression \eqref{eqn:rms_from_propagator} with the replacement $(J_R-J_{R,0})^2 \to (J_\varphi-J_{\varphi,0})^2$. Unfortunately in this case, there is no analogue of equation~\eqref{eqn:rms_deltaJR_cold}, so calculating the Green function really is necessary.

\subsection{The diffusion approximation}
\label{sec:diffusion_approximation}

The ratio of successive terms in the Kramers--Moyal expansion \eqref{eqn:kramers_moyal} is $\mathcal{O}(\beta)$, where
\begin{align}
    {\beta \equiv \frac{\vert \Delta \bJ \vert}{\mathcal{J}_P} ,}
    \label{eqn:KM_epsilon}
\end{align}
and $\mathcal{J}_P$ is the action-space scale over which $P$ varies significantly.\footnote{One might also compare $\vert \Delta \bJ \vert$ with the scale $\mathcal{J}_W$ over which $W$ changes significantly, but we already assumed $\vert \Delta \bJ \vert \ll \mathcal{J}_W$ by writing down the inequality \eqref{eqn:Delta_t_window}.} For our purposes $\vert \Delta \bJ\vert$ is always finite: the maximum kick size is of order the resonant island width associated with corotation trapping (see \S\ref{sec:Nonlinear_Regime}), which corresponds to a typical change of $\lesssim 2$\,kpc in guiding radius if the kick is entirely in $J_{\varphi}$; in the absence of trapping, the maximum $\vert \Delta \bJ\vert$ is almost always much smaller than this. Thus, whether or not $\beta$ is small is usually dictated not by $\vert \Delta \bJ\vert$ but rather by the size of $\mathcal{J}_P$. If we are considering the evolution of a smooth disc DF ($P=f_0$, so $\mathcal{J}_P \sim$ several kpc guiding radius) then we will often have $\beta \ll 1$, whereas if we are considering the spreading of an initially narrow population ($P=G$) then we can
easily have $\beta \gtrsim 1$.

Supposing $\beta \ll 1$, we can truncate \eqref{eqn:kramers_moyal} at second order in $\beta$ to arrive at the general form of the Fokker--Planck equation, which we write as the divergence of a flux in action space:
\begin{align}
    \frac{\partial P}{\partial t} = - \sum_i \frac{\partial}{\partial J_i} \bigg[ A_i P - \frac{1}{2}\sum_{j} \frac{\partial}{\partial J_j} \left(D_{ij}P\right) \bigg],
    \label{eqn:FP_general}
\end{align}
where
\begin{align}
    A_i(\bJ) & \equiv \frac{\langle \Delta J_i\rangle_{\rm ens}}{\Delta t}, \\
    D_{ij}(\bJ) & \equiv \frac{\langle \Delta J_i\Delta J_j\rangle_{\rm ens}}{\Delta t}.
    \label{eqn:diffusion_tensor}
\end{align}
What is more, for our problem the quantities $A_i$ and $D_{ij}$ are closely related, because the transport we are considering is driven by conservative, Hamiltonian forces. As a result, the transport equation must preserve phase volumes. In particular, it must leave a uniform phase-space density invariant, i.e., the flux in the square bracket of \eqref{eqn:FP_general} must vanish if $P$ is independent of $\bJ$. This leads to the relation\footnote{This is different from the relation that sometimes appears in reduced one-dimensional models of radial migration (e.g., \citealt{sanders2015extended,Frankel2020-vy,2025arXiv251209987Z}), which is imposed by requiring angular momentum conservation. We disagree with the latter requirement, as we discuss in detail in \S\ref{sec:methodology}.}
\begin{align}
    A_i = \frac{1}{2} \sum_j \frac{\partial D_{ij}}{\partial J_j}.
    \label{eqn:drift_diffusion_relation}
\end{align}
Physically, $D_{ij}$ tells us how stars spread out in action space, while $A_i$ tells us that they also \textit{drift} towards the part of action space in which the diffusion coefficients are larger. Substituting \eqref{eqn:drift_diffusion_relation} into \eqref{eqn:FP_general}, we get the diffusion equation
\begin{align}
    \frac{\partial P}{\partial t} = \frac{1}{2}\sum_{ij} \frac{\partial}{\partial J_i} \left(D_{ij}\frac{\partial P}{\partial J_j}\right).
    \label{eqn:diffusion_general}
\end{align}
Writing this explicitly in terms of the azimuthal and radial actions, we have
\begin{align}
    \frac{\partial P}{\partial t} & = \frac{1}{2}\frac{\partial}{\partial J_\varphi} \left( D_{\varphi\varphi}\frac{\partial P}{\partial J_\varphi} + D_{\varphi R}\frac{\partial P}{\partial J_R} \right) \nonumber \\
    & \quad + \frac{1}{2}\frac{\partial}{\partial J_R} \left( D_{\varphi R}\frac{\partial P}{\partial J_\varphi} + D_{RR}\frac{\partial P}{\partial J_R} \right).
    \label{eqn:Diffusion_Equation}
\end{align}

\subsubsection{Radial heating}
\label{sec:radial_heating_theory}

The radial heating rate \eqref{eqn:heating_rate_exact} followed directly from the Kramers--Moyal expansion, but to evaluate it one needs to know the first moment of $W$. However, if the evolution of $f_0$ happens to be diffusive, then we can write the heating rate in terms of the second moment, which is often easier to calculate. Taking the time derivative of \eqref{eqn:meanJR} and applying \eqref{eqn:Diffusion_Equation} with $P=f_0$, ignoring terms associated with fluxes across the boundaries of the action space domain, and integrating by parts in $J_R$, we soon arrive at
\begin{align}
    \frac{\md \langle J_R \rangle}{ \md t}
    &= -\frac{(2\pi)^2}{2M} \int \md \bJ  \left( D_{\varphi R} \frac{\p f_0}{\p J_\varphi} + D_{R R} \frac{\partial f_0}{\partial J_R} \right).
    \label{eqn:heating_rate}
\end{align}
Often the coefficients $ D_{\varphi R}$ and $D_{RR}$ are comparable in magnitude (see, for example, \S\ref{sec:White_Noise_Regime}). However, the DF's gradients usually are not comparable: typically we expect $\vert \p f_0 /\p J_\varphi \vert \sim \epsilon^2 \vert \p f_0 /\p J_R \vert $ where $\epsilon \ll 1$ (see equation~\eqref{eqn:epsilon_def}). Because of this we can typically ignore the first term in the large bracket in \eqref{eqn:heating_rate} and write
\begin{align}
    \frac{\md \langle J_R \rangle}{ \md t} \simeq -\frac{(2\pi)^2}{2M} \int \md J_\varphi \int \md J_R \,D_{RR }\frac{\partial f_0}{\partial J_R}.
    \label{eqn:heating_rate_approx}
\end{align}

A very common scenario is when $D_{RR}$ has a power-law dependence on $J_R$, which we may parameterize as
\begin{equation}
    D_{RR}(\bJ) \equiv d_{RR} J_R^{\alpha_R},
    \label{eqn:DRR_power}
\end{equation}
where $\alpha_R$ can be positive or negative (but is always less than $2$ in physically relevant cases, as we will see). In this case the diffusion equation can be solved exactly \citep[see also][]{ting2026shape,modak2026interstellar}.
Let
\begin{equation}
    f_R(J_R, t) \equiv \frac{(2\pi)^2}{M}\int \md J_\varphi \, f_0(\bJ, t)
    \label{eqn:fR_definition}
\end{equation}
be the distribution of radial actions among the stars in the $J_\varphi$ domain of interest,
normalized such that $\int_0^\infty \md J_R \, f_R = 1$.
Integrating \eqref{eqn:Diffusion_Equation} with $P=f_0$ over this domain,
dropping the term in $D_{\varphi R}$ for the reason given above \eqref{eqn:heating_rate_approx},
and assuming that $D_{RR}$ does not vary much with $J_\varphi$ across the domain, we find
\begin{equation}
    \frac{\p f_R}{\p t} = \frac{1}{2}\frac{\p}{\p J_R} \bigg( D_{RR}\, \frac{\p f_R}{\p J_R} \bigg).
    \label{eqn:fR_diffusion}
\end{equation}
For the power law \eqref{eqn:DRR_power}, this equation has the self-similar solution
\begin{equation}
    f_R(J_R, t) = \frac{1}{\Gamma\big(1+\frac{1}{2-\alpha_R}\big)\,\widetilde{J}(t)}\,\exp\bigg[ -\bigg( \frac{J_R}{\widetilde{J}(t)}\bigg)^{2-\alpha_R}\,\bigg],
    \label{eqn:fR_selfsimilar}
\end{equation}
where $\Gamma(z)$ is the Gamma function and
\begin{equation}
    \widetilde{J}(t) \equiv \Big[ \tfrac{1}{2}(2-\alpha_R)^2\,d_{RR} \, t \Big]^{1/(2-\alpha_R)},
    \label{eqn:Jtilde}
\end{equation}
as may be checked by direct substitution. This solution carries no flux through $J_R = 0$, and it describes a population whose stars were all born with $J_R = 0$ at $t=0$. Its moments are
\begin{equation}
    \langle J_R^n \rangle = \frac{\Gamma\big(\frac{n+1}{2-\alpha_R}\big)}{\Gamma\big(\frac{1}{2-\alpha_R}\big)}\,\widetilde{J}^{\,n},
    \label{eqn:JR_moments}
\end{equation}
so the mean radial action grows as
\begin{equation}
    \langle J_R \rangle(t) = \frac{\Gamma\big(\frac{2}{2-\alpha_R}\big)}{\Gamma\big(\frac{1}{2-\alpha_R}\big)}\, \Big[\tfrac{1}{2}(2-\alpha_R)^2\, d_{RR}\,t\Big]^{1/(2-\alpha_R)},
    \label{eqn:mean_JR_evolution_cold}
\end{equation}
and, by \eqref{eqn:rms_deltaJR_cold},
\begin{equation}
    \mathrm{rms} \,\delta J_R \simeq  \bigg[\frac{\Gamma\big(\frac{3}{2-\alpha_R}\big)}{\Gamma\big(\frac{1}{2-\alpha_R}\big)}\bigg]^{1/2}\, \Big[ \tfrac{1}{2}(2-\alpha_R)^2\,d_{RR} \, t \Big]^{1/(2-\alpha_R)}.
    \label{eqn:rms_deltaJR_approx}
\end{equation}
Meanwhile, since $\langle J_R \rangle = \sigma^2/\kappa$ \eqref{eqn:epicycle}, equation~\eqref{eqn:mean_JR_evolution_cold} leads to the heating law
\begin{equation}
    \sigma \propto t^{1/[2(2-\alpha_R)]};
    \label{eqn:sigma_power}
\end{equation}
in estimating this scaling we have assumed that we are interested in a narrow enough domain of $J_\varphi$ such that $\kappa$ does not vary significantly.

A few remarks are in order. First, real populations are not born perfectly cold, but they forget the velocity dispersion they were born with once they have been heated significantly, meaning \eqref{eqn:fR_selfsimilar} is often a very good approximation.\footnote{For instance, an old stellar population in the Milky Way today might have $\sigma(\mathrm{today}) \sim 40$\,km\,s$^{-1}$ but have been born with $\sigma(0) \sim 4$\,km\,s$^{-1}$, so $\langle J_R(\mathrm{today}) \rangle / \langle J_R(\mathrm{0}) \rangle \sim 100$.} Second, for $\alpha_R = 1$---which we will see turns out to be a common scaling for the diffusion coefficient across many different perturbations---the solution \eqref{eqn:fR_selfsimilar} is \textit{exactly} the Schwarzschild distribution \eqref{eqn:Schwarzchild}, with $\langle J_R \rangle = d_{RR}\,t/2$. In this case, by taking moments of \eqref{eqn:Diffusion_Equation} under the same assumptions that led to \eqref{eqn:fR_diffusion}, one finds for any initial distribution of $J_R$
\begin{align}
    \langle J_R \rangle(t) &= \langle J_R \rangle(0) + \tfrac{1}{2}\,d_{RR} \, t,
    \label{eqn:mean_JR_evolution}
    \\
    \mathrm{rms} \,\delta J_R(t) &= \big[ d_{RR}\,t\,\langle J_R \rangle(t) \big]^{1/2}.
    \label{eqn:rms_deltaJR_alpha1}
\end{align}
Third, whenever $D_{RR}$ is not a single power law in $J_R$, or the population is born warm and $\alpha_R \neq 1$, equation~\eqref{eqn:fR_diffusion} is easily integrated numerically (see, e.g., \S\ref{sec:ism}).

\subsubsection{Radial migration}
\label{sec:radial_migration_theory}

Radial migration concerns changes in angular momentum, and as such it is often useful to study not the full distribution $P(\bJ, t)$ but rather the marginalized angular momentum distribution $\mathcal{P}(J_\varphi, t) = \int_0^\infty \md J_R \, P$.

In the diffusive limit, we can integrate \eqref{eqn:Diffusion_Equation} with respect to $J_R$ to get
\begin{equation}
    \frac{\p \mathcal{P}}{\p t} = \frac{1}{2} \frac{\p}{\p J_\varphi} \int_0^\infty \md J_R\,\bigg(
    D_{\varphi\varphi}\frac{\p P}{\p J_\varphi } + D_{\varphi R}\frac{\p P}{\p J_R}
    \bigg).
    \label{eqn:dFdt_general}
\end{equation}
If $\mathcal{P}$ is initially very narrow in angular momentum space, then the first term in the bracket will dominate the right hand side of equation~\eqref{eqn:dFdt_general}, and the second one can be dropped.\footnote{This is not true for arbitrary $P$, for instance if we model a smooth disc DF by taking $P=f_0$. In that case both terms must be kept---see \S\ref{sec:methodology}, especially equation~\eqref{eqn:fokker_planck_1D_drift}.} If we also assume that the radial actions are distributed in the same way at every $J_\varphi$ of interest, so that $P \simeq \mathcal{P}(J_\varphi, t)\,f_R(J_R, t)$ with $f_R$ a solution of \eqref{eqn:fR_diffusion}, and that $D_{\varphi\varphi}$ varies slowly in angular momentum space compared to $P$, then we find
\begin{equation}
    \frac{\p \mathcal{P}}{\p t} \simeq  \frac{1}{2} D  \frac{\p^2 \mathcal{P}}{\p J_\varphi^2}  ,
    \label{eqn:dFdt_diffusion}
\end{equation}
where
\begin{equation}
    D(t) \equiv \langle D_{\varphi\varphi} \rangle = \int_0^\infty \md J_R \, f_R(J_R, t)\, D_{\varphi\varphi}
    \label{eqn:D_definition}
\end{equation}
is just the phase space average of $D_{\varphi\varphi}(\bJ)$ taken over a narrow $J_\varphi$ range. If $D_{\varphi\varphi}$ also has a power-law dependence on $J_R$,
\begin{equation}
    D_{\varphi\varphi}(\bJ) \equiv d_{\varphi\varphi} J_R^{\alpha_\varphi},
    \label{eqn:Dphiphi_power}
\end{equation}
with $\alpha_\varphi > -1$, then for a population born cold the solution \eqref{eqn:JR_moments} leads to an explicit time dependence for $D$:
\begin{align}
     D(t) &= d_{\varphi\varphi} \langle J_R^{\alpha_\varphi}\rangle = c_{\alpha_\varphi \alpha_R} \,  t^{\alpha_\varphi/(2-\alpha_R)},
\end{align}
where we defined
\begin{align}
    c_{\alpha_\varphi \alpha_R}(J_\varphi) & \equiv  d_{\varphi\varphi}\,\frac{\Gamma\big(\frac{1+\alpha_\varphi}{2-\alpha_R}\big)}{\Gamma\big(\frac{1}{2-\alpha_R}\big)}
    \Big[\tfrac{1}{2}(2-\alpha_R)^2\, d_{RR}\Big]^{\alpha_\varphi/(2-\alpha_R)}.
    \label{eqn:def_Calpha}
\end{align}
Equation~\eqref{eqn:dFdt_diffusion} is a diffusion equation with time-dependent diffusion coefficient, which may be straightforwardly solved using Green functions:
\begin{equation}
    \mathcal{P}(J_\varphi, t) = \int \md J_\varphi' \, \mathcal{P}(J_\varphi', 0) \,G_{\alpha_\varphi \alpha_R}(J_\varphi - J_\varphi', t),
    \label{eqn:F0_solution_pure_diffusion}
\end{equation}
where $G_{\alpha_\varphi \alpha_R}$ is a Gaussian
\begin{align}
   G_{\alpha_\varphi \alpha_R}(J, t) & = \frac{1}{\sqrt{2\pi S_{\alpha_\varphi \alpha_R}^2(t)}} \me^{-J^2/[2S^2_{\alpha_\varphi \alpha_R}(t)]}
   \label{eqn:green_function_pure_diffusion}
\end{align}
with time-dependent variance given by
\begin{align}
    S^2_{\alpha_\varphi \alpha_R}(t) &\equiv \frac{ c_{\alpha_\varphi \alpha_R} }{\left(  \frac{\alpha_\varphi}{2-\alpha_R} + 1\right)} \,t^{\frac{\alpha_\varphi}{2-\alpha_R} + 1}.
\end{align}
The rms change in angular momentum \eqref{eqn:rms_delta_Jphi_definition} can be read off from the argument of the exponential in \eqref{eqn:green_function_pure_diffusion}:
\begin{align}
    & \mathrm{rms} \,\delta J_\varphi(t)  \simeq \left[ \frac{c_{\alpha_\varphi \alpha_R}}{\left(\frac{\alpha_\varphi}{2-\alpha_R} + 1\right)} \right]^{1/2} t^{1/2+ \alpha_\varphi/[2(2-\alpha_R)]}.
    \label{eqn:rms_deltaJphi_approx}
\end{align}

An important special case is when $\alpha_\varphi=0$. Then $D$ has no time dependence, and the Green function \eqref{eqn:green_function_pure_diffusion} reduces to the standard Gaussian with variance $Dt$, regardless of the value of $\alpha_R$. In addition \eqref{eqn:rms_deltaJphi_approx} returns the standard random walk result rms $\delta J_\varphi \propto t^{1/2}$.

\subsubsection{Heating versus migration}
\label{sec:heating_v_migration}

A key diagnostic we will use in this paper is the heating to migration ratio $\mathrm{rms} \,\delta J_R / \mathrm{rms} \,\delta J_\varphi$. Using the solutions \eqref{eqn:rms_deltaJR_approx} and \eqref{eqn:rms_deltaJphi_approx}, we can write an explicit formula for how this ratio evolves in time (subject to the assumptions used to derive those solutions):
\begin{align}
    \frac{\mathrm{rms}\,\delta J_R}{\mathrm{rms}\,\delta J_\varphi} & = \bigg[\frac{\Gamma\big(\frac{3}{2-\alpha_R}\big)}{\Gamma\big(\frac{1+\alpha_\varphi}{2-\alpha_R}\big)}\,\frac{2+\alpha_\varphi-\alpha_R}{(2-\alpha_R)\,d_{\varphi\varphi}}\bigg]^{1/2} \nn \\
    & \times \Big[\tfrac{1}{2}(2-\alpha_R)^2\,d_{RR}\Big]^{\frac{2-\alpha_\varphi}{2(2-\alpha_R)}}\,
    t^{\frac{\alpha_R - \alpha_\varphi}{2(2-\alpha_R)}}.
    \label{eqn:heating_migration_ratio_approximate_n1}
\end{align}
Note that this ratio generically increases with time for most physically relevant values of $\alpha_R$ and $\alpha_\varphi$, but is constant in time in the special case of $\alpha_\varphi = \alpha_R \equiv \alpha \neq 2$, where it reduces to $[(1+\alpha)\,d_{RR}/d_{\varphi\varphi}]^{1/2}$ (see \S\ref{sec:QL_Stochastic_Short_Int}).

\subsection{Classifying perturbations}
\label{sec:demonstration}

Consider a test star with epicyclic amplitude $a$ (i.e., typical radial velocity $\sim \sigma = \kappa a/\sqrt{2}$; see equation~\eqref{eqn:epicycle}), being perturbed by a single, transient potential fluctuation $\delta \phi(\br, t)$. Let the fluctuation have wavenumber $\bk = (k_\varphi, k_R)$, which we recall from \citetalias{hamilton2026galactokinetics} is defined at the star's original guiding radius $R_\mathrm{g}$, and write $m \equiv \vert k_\varphi\vert R_\mathrm{g}$ for its azimuthal harmonic, $k\equiv \vert \bk \vert$ for its modulus, $\lambda \equiv 2\pi/k$ for the corresponding wavelength, and $\eta \sim \vert \delta\phi\vert/(V^2/2)$ for the peak dimensionless amplitude of the fluctuation, where $V$ is the local circular speed.

The key quantity governing this interaction is the fluctuation's \textit{coherence time} $t_\mathrm{coh}$. We define this as the characteristic timescale over which the fluctuation could deliver a coherent torque\footnote{Throughout this discussion we mean `torque' in the generalized sense of `rate of change of action', $\dot{\bJ} = -\partial \delta \phi/\partial \btheta$.} to a star with guiding radius $R_\mathrm{g}$ \textit{if that star were on a circular orbit}. In the case of a flyby perturbation like that from a dark matter subhalo, $t_\mathrm{coh}$ will usually be of order the impact parameter of the flyby divided by its relative velocity. By contrast, a fluctuation tied to the disc like a spiral or ISM substructure has a characteristic rotation frequency $\pattern$ (with some dispersion if, e.g., it is shearing), and then $t_\mathrm{coh}$ may instead be the time over which some component of the torque changes sign due to azimuthal drift, $\sim \pi / (m\vert \Omega+n_R\kappa/m -\pattern\vert)$ with $n_R\in \mathbb{Z}$. This timescale can become very large near corotation ($n_R=0$) or Lindblad ($n_R=\pm 1$) resonances. In other cases, $t_\mathrm{coh}$ may be set not by a structure's kinematics but rather by its intrinsic lifetime, such as the growth/decay time of a spiral or the feedback decorrelation time in the ISM.

\subsubsection{Three regimes}

Next, we reinstate the star's full epicyclic orbital motion and use it to ask two questions of $t_\mathrm{coh}$.

First: is $t_\mathrm{coh}$ long enough that the orbital motion actually matters for the interaction, or could we calculate the torques as if the star never moved? The answer depends on the perturbation's \textit{wavelength} $\lambda$. If the wavelength is short, $ka \gg 1$, then the star can cross multiple peaks and troughs of the fluctuation during an epicycle; the characteristic time it takes for the star's orbit to modify the effect of the perturbation is the time to cross half a wavelength, $\sim \pi/(k\sigma) = \sqrt{2}\pi/(k a \kappa) \ll \pi/\kappa$. Alternatively, if the wavelength is intermediate or long, $ka \lesssim 1$, these crossings don't occur, but some components of the torque still oscillate on the epicyclic timescale $\sim \pi/\kappa$. So, let us define the wavelength-dependent timescale
\begin{align}
    t_k \equiv \mathrm{min} \left\{ \frac{\pi}{k\sigma}, \frac{\pi}{\kappa} \right\} = \frac{\pi}{\kappa}\,\mathrm{min}\left\{\frac{\sqrt{2}}{ka}, 1\right\}.
    \label{eqn:t_k}
\end{align}
If $t_\mathrm{coh}$ is short compared to $t_k$, the orbital motion of our star is of no importance for computing the torque delivered to it, and the interaction lies in the \underline{impulsive regime}:
\begin{equation}
    t_\mathrm{coh} \lesssim  t_k,
    \label{eqn:white_noise_def}
\end{equation}
which will be the focus of \S\ref{sec:White_Noise_Regime}.

Second: supposing an interaction is \textit{not} in the impulsive regime \eqref{eqn:white_noise_def}, can we calculate torques as if the star moved on its unperturbed epicyclic orbit, or does the perturbed motion itself alter the torques the star feels? In other words---do we have to account for nonlinear trapping or not? The answer again depends on perturbation wavelength. At the corotation resonance in particular, provided $ka \lesssim 1$, trapping is possible and occurs on a timescale\footnote{We take $t_\mathrm{trap}$ to be half the libration period of a trapped orbit in the pendulum approximation (see, e.g., \S IV.F.1 of \citealt{hamilton2024kinetic}). We also use the pendulum approximation when estimating the trapping island's half width in equation~\eqref{eqn:island_half_width}.}
\begin{align}
    t_\mathrm{trap} &\simeq {\frac{t_\mathrm{dyn}}{\sqrt{2\eta}\,m}} \nn \\
    & \simeq {790} \, \mathrm{Myr} \times \bigg( \frac{m}{2} \bigg)^{-1} \bigg( \frac{\eta}{{0.01}} \bigg)^{-1/2} \bigg( \frac{t_\mathrm{dyn}}{{223}\, \mathrm{Myr}} \bigg),
    \label{eqn:t_lib_CR}
\end{align}
and applies to stars with angular momenta $J_\varphi \in (J_\mathrm{CR} - J_\mathrm{h}, J_\mathrm{CR} + J_\mathrm{h})$, where $J_\mathrm{CR} = R_\mathrm{CR}V$ is the angular momentum of a circular orbit at corotation and
\begin{equation}
    J_\mathrm{h} \simeq \sqrt{2\eta}\,J_\mathrm{CR},
    \label{eqn:island_half_width}
\end{equation}
is the trapping island's half width on a flat rotation curve. On the other hand, for $k a \gg 1$ the torque oscillates during the epicycle and trapping is destroyed, effectively setting $t_\mathrm{trap} \to \infty$. Closely analogous arguments hold at Lindblad resonances, although the pendulum approximation, and hence the formula \eqref{eqn:t_lib_CR}, may need to be modified there \citetext{\citealp{HenrardLemaitre1983, collett1997capture, quillen2003chaos, binney2020angle, polyachenko2020lynden}; M. Winter-Granic \& C. Hamilton, in prep.}. If the coherence time is shorter than the trapping time, then torques can be calculated along the unperturbed orbit, and we say the interaction is in the \underline{quasilinear regime}:
\begin{equation}
    t_k \lesssim t_\mathrm{coh} \lesssim t_\mathrm{trap},
    \label{eqn:quasilinear_def}
\end{equation}
which we will study in \S\ref{sec:Quasilinear_Regime}. Finally, if the coherence time is longer than the trapping time then the interaction is in the \underline{trapping regime}:
\begin{equation}
    t_\mathrm{coh} \gtrsim t_\mathrm{trap},
    \label{eqn:nonlinear_def}
\end{equation}
which we tackle in \S\ref{sec:Nonlinear_Regime}.

Note the results we develop below are strictly valid in asymptotic regimes, i.e., where the $\lesssim$ and $\gtrsim$ symbols in \eqref{eqn:white_noise_def} and \eqref{eqn:quasilinear_def}-\eqref{eqn:nonlinear_def} can be replaced with $\ll$ and $\gg$. In other words, we develop a separate theory for each regime, and each theory is most accurate when the relevant inequality is satisfied comfortably rather than marginally. We measure where the crossover between the quasilinear and the trapping description actually falls in \S\ref{sec:spiral_structure}.

\subsubsection{Numerical example}

\begin{figure*}
    \centering
    \includegraphics[width=0.97\textwidth]{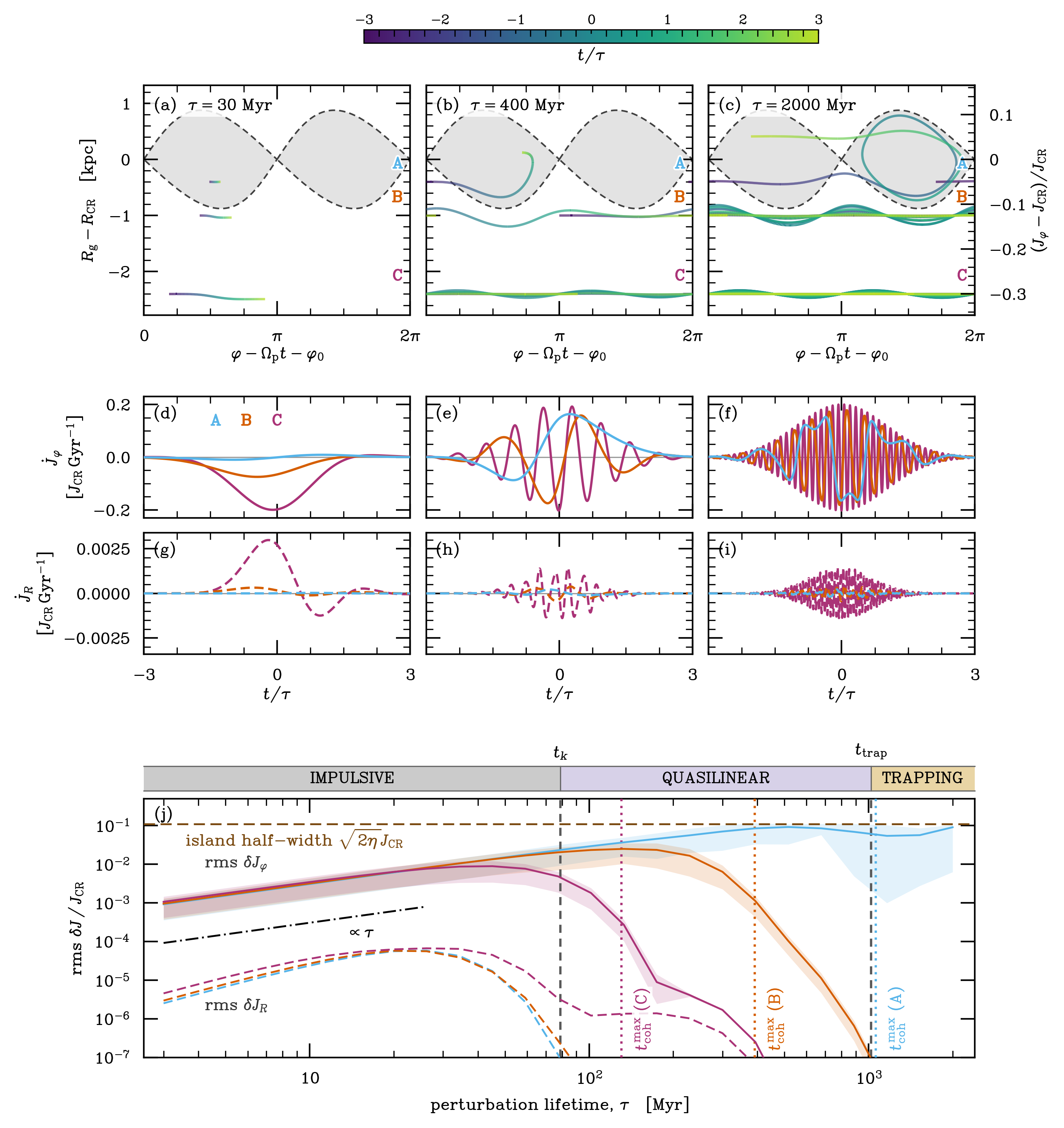}
    \caption{Stars A, B and C start on circular orbits at $R_0 = 7.6$, $7.0$ and $5.6\,$kpc respectively. A single transient $m=2$ logarithmic spiral (see \eqref{eq:spiral_potential}) perturbs the stars, and the lifetime $\tau$ of the spiral differs between columns. In panels (a)--(c) we show the stars' trajectories in the plane $(\varphi - \pattern t - \varphi_0,\, R_\mathrm{g} - R_\mathrm{CR})$ over the time interval $-3\tau < t < 3\tau$, with each star labelled at the right-hand edge of the panels in order of $R_\mathrm{g} - R_\mathrm{CR}$ in the colour used for it throughout: blue for A, vermilion for B and purple for C. The grey shading shows the libration region at corotation computed in the pendulum approximation. In panels (d)--(f) we show $\dot{J}_\varphi$ and in panels (g)--(i) $\dot{J}_R$ for the same three stars over the same time window. In panel (j) we show rms $\delta J_\varphi$ (solid lines) and rms $\delta J_R$ (dashed lines) as functions of $\tau$, one colour per star, averaged over {$24$} realizations of the azimuthal phase angle $\varphi_0$; shaded bands span the 16th--84th percentile of $\vert \delta J_\varphi\vert$. Coloured dotted vertical lines show the ceiling $t_\mathrm{coh}^\mathrm{max}$ that azimuthal drift places on each star's coherence time at corotation, $\pi/(m\vert\Omega-\pattern\vert) = 1060$, $390$ and $130\,$Myr for A, B and C respectively. The horizontal brown dashed line shows the corotation island half-width $\sqrt{2\eta}\, J_\mathrm{CR} = 0.11\, J_\mathrm{CR}$. The ribbon above panel (j) divides the $\tau$ axis at $t_k = \pi/\kappa = 79\,$Myr (equation~\eqref{eqn:t_k}, evaluated at corotation) and at $t_\mathrm{trap} = {1020}\,$Myr (equation~\eqref{eqn:t_lib_CR}).}
    \label{fig:one_spiral_torque}
\end{figure*}

In Figure~\ref{fig:one_spiral_torque} we demonstrate these three regimes explicitly: we consider stars on initially circular orbits at three different radii in a disc with a flat rotation curve ($V=220$\,km\,s$^{-1}$), subject to a transient spiral perturbation of the form
\begin{align}
    &\delta \phi(\br, t) \equiv -\eta \frac{V^2}{2}\sqrt{\frac{R_\mathrm{ref}}{R}}  \me^{-t^2/(2\tau^2)} \nn \\
    &\quad\quad\times \cos[m(\varphi-\varphi_0-\pattern t)+m\cot\alpha\,\ln (R/R_\mathrm{ref})].
    \label{eq:spiral_potential}
\end{align}
Here $\tau$ sets the spiral's lifetime, $\alpha$ is its pitch angle, and $\varphi_0$ is a constant phase offset. We set $m=2$, $\alpha = 25^\circ$, $\eta = 0.006$, $R_\mathrm{ref} = 8$\,kpc, and choose the pattern speed $\pattern = V/R_\mathrm{CR}$ with $R_\mathrm{CR} = 8$\,kpc. Star A (blue)'s initial guiding radius is within range of the corotation island (computed at $t=0$, the time of the spiral's peak amplitude, in the pendulum approximation), star B (vermilion) just grazes its separatrix, and star C (purple) is well outside the island. In every case we choose azimuthal phases such that $\varphi - \varphi_0 = 1.68$ at  $t=0$. Given these choices, it is easy to evaluate the three relevant timescales for this fluctuation. Since the stars begin on circular orbits the epicyclic branch of \eqref{eqn:t_k} is inoperative, leaving $t_k = \pi/\kappa \simeq 79$\,Myr at corotation, while from equation~\eqref{eqn:t_lib_CR} we find $t_\mathrm{trap} = {1020}\,$Myr. The coherence time is $t_\mathrm{coh}=\tau$ at small $\tau$, but is set by the drift time $\pi/(m\vert\Omega + n_R\kappa/m - \pattern\vert)$ once $\tau$ exceeds that value. At corotation (where $n_R=0$) that ceiling is
\begin{align}
    t_\mathrm{coh}^\mathrm{max} \equiv \frac{\pi}{m\vert\Omega-\pattern\vert},
    \label{eqn:t_coh_max}
\end{align}
equal to $1060$, $390$ and $130\,$Myr for stars A, B and C respectively.

In panels (a)--(c) of Figure~\ref{fig:one_spiral_torque}, we show the trajectories of stars A, B and C in the plane $(\varphi - \pattern t - \varphi_0,\, R_\mathrm{g} - R_\mathrm{CR})$ over the time interval $-3\tau < t < 3\tau$, for three values of $\tau$. The grey islands in these panels show the libration region of the corotation resonance calculated at peak spiral amplitude in the pendulum approximation. In panels (d)--(i) we show the `torques' $\dot{J}_\varphi$ and $\dot{J}_R$ experienced by stars A, B and C in each case. We see that for short spiral lifetimes ($\tau = 30$\,Myr, left column) the torques hardly oscillate with time, whereas at larger $\tau$ (middle and right columns) they oscillate significantly. Stars B and C in the middle and right columns hardly vary their guiding radii, but star A's guiding radius changes significantly. In fact, at $\tau = 2000$ Myr (right column), star A gets nonlinearly trapped, librates around the corotation island, and is then released on the opposite side of resonance from which it started, but about an equal distance away.

In panel (j) we show the rms changes in $J_\varphi$ and $J_R$ that resulted from repeating all these experiments again for many more values of $\tau \in [3, 2000]\,$Myr, and each time performing not just one simulation, but an \textit{ensemble} of $24$ simulations with different azimuthal phases $\varphi_0$ for the spiral. The solid (dashed) lines show the average rms\,$\delta J_\varphi$ (rms $\delta J_R$) of each ensemble, while the shaded bands show the $16$th--$84$th percentile of $\vert \delta J_\varphi\vert $. The ribbon above panel (j) divides the $\tau$ axis into impulsive, quasilinear and trapping regimes. Each star's coherence time $t_\mathrm{coh}$ is given by $\tau$ only as far as its own vertical coloured dotted line, which indicates the value $t_\mathrm{coh}^\mathrm{max}$ (equation \eqref{eqn:t_coh_max}). To the right of these lines we always have $t_\mathrm{coh} = t_\mathrm{coh}^\mathrm{max}$. In the impulsive regime, stars get action kicks that are proportional to the duration of the kick $\tau$. In the quasilinear regime, after the perturbation decays the net kick to $J_R$ is zero for all stars, reflecting the adiabatic invariance of $J_R$ when $\kappa\tau \gg 1$. The change in $J_\varphi$ sustained by stars B and C also decreases significantly once the spiral lifetime exceeds their maximum possible coherence time, because they now drift out of phase with the spiral azimuthally. However, the change in $J_\varphi$ sustained by star A continues to grow all the way towards the trapping regime, where it saturates near the island half-width (equation \eqref{eqn:island_half_width}, brown dashed line).

\subsubsection{Classification diagram}

The impulsive \eqref{eqn:white_noise_def}, quasilinear \eqref{eqn:quasilinear_def} and trapping \eqref{eqn:nonlinear_def} regimes will form the basis of our exposition for the rest of this paper. Of course, galactic discs are not subject to just one fluctuation, but rather a whole series of stochastic fluctuations, and the purpose of this paper is precisely to understand the resulting stochastic evolution. Thus when classifying fluctuations in this paper, the quantities $t_\mathrm{coh}$, $\bk$, $\eta$ etc. introduced in the beginning of this section are to be read as properties of the dominant part of the fluctuation spectrum.

\begin{figure*}
    \centering
    \includegraphics[width=0.97\textwidth]{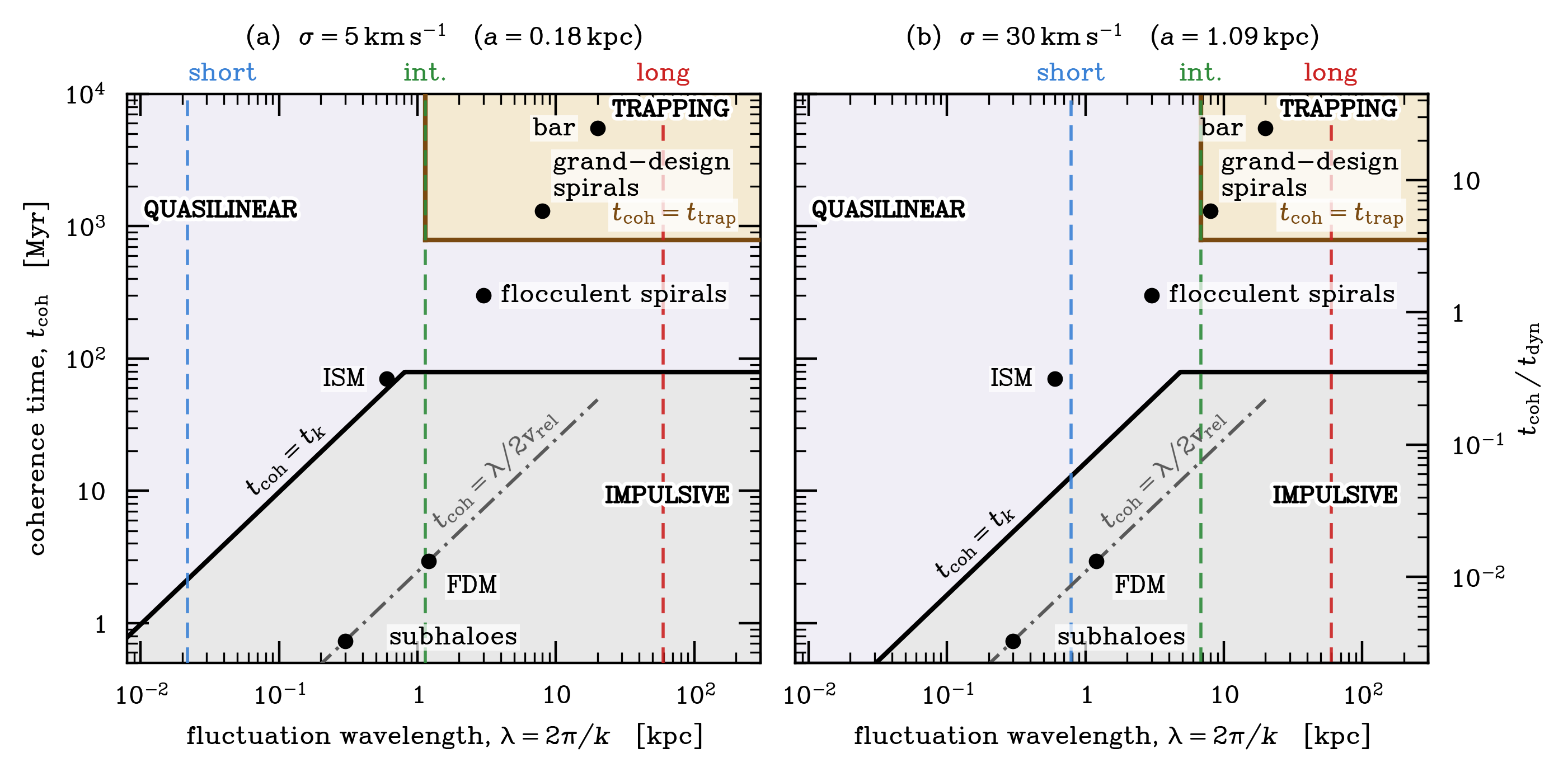}
    \caption{Schematic map of the three dynamical regimes, in the plane of fluctuation wavelength $\lambda = 2\pi/k$ and coherence time $t_\mathrm{coh}$, for (a) a cool and (b) a warm stellar population. In both panels we take $R_\mathrm{g} = 8\,$kpc and a flat rotation curve with $V = 220\,\mathrm{km\,s^{-1}}$, so that $t_\mathrm{dyn} = 223\,$Myr and $\pi/\kappa = 79\,$Myr. Solid black lines show the timescale $t_k$ of equation~\eqref{eqn:t_k}. Solid brown lines bound the trapping region: its lower edge is $t_\mathrm{trap} = {790}\,$Myr, which we calculate from \eqref{eqn:t_lib_CR} with $m\eta^{1/2} = 0.2$. Grey, purple and gold shading mark the impulsive, quasilinear and trapping regions respectively. Vertical dashed lines show the short, intermediate and long wavelength loci of \citetalias{hamilton2026galactokinetics}. The locations of various astrophysical perturbers on this diagram indicate the dynamical regime in which they might sit. The dot-dashed line is the flyby locus $t_\mathrm{coh}=\lambda/2v_\mathrm{rel}$ evaluated at $v_\mathrm{rel} = 200\,\mathrm{km\,s^{-1}}$, on which we place subhaloes and fuzzy dark matter.}
    \label{fig:timescale_diagram}
\end{figure*}

In Figure~\ref{fig:timescale_diagram}, we map this classification onto the plane of fluctuation wavelength and coherence time, for representative cool ($\sigma = 5\,$km\,s$^{-1}$) and warm ($\sigma = 30\,$km\,s$^{-1}$) stellar populations. The solid black impulsive/quasilinear boundary is $t_\mathrm{coh}=t_k$ from \eqref{eqn:t_k}. The lower edge of the trapping region is \eqref{eqn:t_lib_CR} evaluated at $m\eta^{1/2} = 0.2$ (relevant for, e.g., a two-armed spiral with $\eta = 0.01$), and its left edge is the intermediate wavelength locus $ka=1$. We also show where various astrophysical perturbations sit on this diagram, and hence which dynamical regime they are likely to occupy. The dot-dashed line is $t_\mathrm{coh} = {\lambda}/{2 v_\mathrm{rel}}$ with $v_\mathrm{rel} = 200\,\mathrm{km\,s^{-1}}$, appropriate for fast-moving substructures like subhaloes or FDM with impact parameters comparable to the structure size---these clearly sit in the impulsive regime. For the other perturbations we took $t_\mathrm{coh}$ to be the typical lifetime of that structure. We see that ISM substructure and flocculent spiral fluctuations are classified as quasilinear, while grand design spirals and galactic bars can drive transport in the trapping regime. Note also that every astrophysical fluctuation in Figure~\ref{fig:timescale_diagram} is classified the same way (impulsive/quasilinear/trapping) for both the cool (panel (a)) and warm (panel (b)) stellar populations, even though their \textit{wavelength} regime can change significantly \citepalias{hamilton2026galactokinetics}.

These three dynamical regimes are also intimately related. The impulsive regime is a special case of the quasilinear one: we recover the impulsive results from quasilinear theory when the fluctuation spectrum is flat (i.e., white noise) across every frequency that a star's own motion can supply (see \S\ref{sec:QL_Stochastic_Short_Int}). This means that if one is not sure about whether an interaction should be classified as impulsive, one can always play it safe by treating it as quasilinear. Also, if many trapping perturbations exist simultaneously, their combined gravitational potentials may overlap so as to destroy the coherence needed for nonlinear trapping \citep{Chirikov1979-fj}, rendering the dynamics effectively quasilinear. Similarly, superposing many impulsive kicks on top of a nonlinear trapping perturbation can result in effectively quasilinear evolution \citep{Duarte2019-mi, hamilton2023galactic}.

\subsection{Applying the theory}
\label{sec:appyling_theory}

We will use the classification just described to develop our kinetic theory in the impulsive, quasilinear and trapping regimes in \S\S\ref{sec:White_Noise_Regime}, \ref{sec:Quasilinear_Regime} and \ref{sec:Nonlinear_Regime} respectively. Each of those sections ends with one or more applications to astrophysically relevant scenarios. In every application the procedure is mechanical, proceeding through the same six steps:
\begin{enumerate}[label=(\roman*), leftmargin=*]
    \item \underline{Characterizing the fluctuations.} We specify the statistics of the fluctuating potential, and from them its dominant wavelength $\lambda$, peak dimensionless amplitude $\eta$ and coherence time $t_\mathrm{coh}$ (and its azimuthal harmonic $m$, where it has one).
    \item \underline{Classifying the regime.} We evaluate the timescale $t_k$, and also $t_\mathrm{trap}$ if the fluctuations can trap stars, and compare these timescales with $t_\mathrm{coh}$. This gives the regime through \eqref{eqn:white_noise_def}, \eqref{eqn:quasilinear_def} and \eqref{eqn:nonlinear_def}, or equivalently locates the perturbation on Figure~\ref{fig:timescale_diagram}.
    \item \underline{Evaluating the coefficients/transition density.} In the impulsive and quasilinear regimes we calculate the diffusion tensor $D_{ij}$; in the trapping regime we need the transition density $W$.
    \item \underline{Reading off predictions.} For diffusive problems we might extract the power-law indices $\alpha_R$ and $\alpha_\varphi$ defined in \eqref{eqn:DRR_power} and \eqref{eqn:Dphiphi_power} and substitute them into the results of \S\ref{sec:diffusion_approximation}. For non-diffusive problems we compute the moments of the accumulated kicks directly from $W$.
    \item \underline{Numerical verification.} We compare the predictions against a simulation in which the fluctuations are prescribed.
    \item \underline{Application to the Milky Way.} We compare what we have learned to measurements of transport in the Milky Way's disc.
\end{enumerate}

To facilitate step (vi), we write down here the Milky Way measurements that we use throughout this paper, together with the errors that we assign to them. Broadly speaking, the data tell us that old disc stars have migrated by several kpc in guiding radius while remaining on low-eccentricity orbits. More precisely, fitting action-space chemodynamical models to Gaia/APOGEE red-clump stars, \citet{Frankel2020-vy} find that for stars of age $\simeq 6$\,Gyr near the Sun radial migration satisfies
\begin{equation}
    \label{eqn:rmsJphi}
    \mathrm{rms} \,\, \delta J_\varphi \simeq (620 \pm 60) \  \mathrm{kpc\, km\,s}^{-1},
\end{equation}
while radial heating is
\begin{equation}
    \label{eqn:rmsJR}
    \mathrm{rms} \,\, \delta J_R \simeq (63 \pm 6) \, \mathrm{kpc \  km\,s}^{-1}.
\end{equation}
The radial heating-to-migration ratio is therefore
\begin{equation}
    \label{eqn:ratio}
    \frac{\mathrm{rms} \,\, \delta J_R}{\mathrm{rms} \,\, \delta J_\varphi} \simeq 0.10 \pm 0.02.
\end{equation}
The central values in \eqref{eqn:rmsJphi}--\eqref{eqn:ratio} are those of \citet{Frankel2020-vy}, and we use them in every comparison with the Milky Way that follows. The errors are ours, and we chose them as follows. Frankel et al.\ give only the formal uncertainties of their fit, which are about one per cent in the amplitudes. A better guide is the difference between independent analyses. Firstly, \citet{modak2026analytic} measured an rms change in guiding radius of $(2.79\pm0.07)$\,kpc for stars of the same age. Dividing \eqref{eqn:rmsJphi} by the circular speed of $235\,\mathrm{km\,s^{-1}}$ that Frankel et al.\ adopted gives $2.64$\,kpc. The two measurements therefore differ by $6$ per cent. We therefore assign an error of $10$ per cent to $\mathrm{rms}\,\delta J_\varphi$. Secondly, \citet{2025arXiv251209987Z} found a ratio $\mathrm{rms}\,\delta J_R/\mathrm{rms}\,\delta J_\varphi = 0.075\pm0.022$ for the low-$\alpha$ disc, which is lower than \eqref{eqn:ratio} but compatible with it. We adopt the size of their error for the ratio. Thirdly, we know of no second measurement of $\mathrm{rms}\,\delta J_R$ on its own, so we assign it the same $10$ per cent as $\mathrm{rms}\,\delta J_\varphi$. Finally, the ages of the stars are themselves uncertain by about $30$ per cent \citep{modak2026analytic}. Whenever we plot the Milky Way transport results in a figure below, their error bars are the ones given here.

We should be clear that none of these numbers is a direct measurement. Each comes from fitting to the data a chemodynamical model that has a prescribed heating law and a prescribed (usually Gaussian) migration Green function, and so each inherits those assumptions. We argue in \S\ref{sec:methodology} against reading the fitted coefficients as transport coefficients. Relatedly, we demonstrate in \S\ref{sec:Nonlinear_Regime} that the Green function need not be Gaussian at all. Nevertheless, the numbers above give us something concrete against which to compare our theory, and since similar numbers have been arrived at by multiple groups they are likely close to the truth, despite underlying systematic issues.

Another popular quantity to measure is the heating law for radial velocity dispersion, $\sigma \propto \tau^{\beta_R}$. \citet{Frankel2020-vy} measure this within the same fit that gave \eqref{eqn:rmsJphi}--\eqref{eqn:ratio}, obtaining $\beta_R \simeq 0.3$ and $\sigma \simeq 43\,\mathrm{km\,s^{-1}}$ at $\tau=6$\,Gyr. By contrast, \citet{sharma2021fundamental} combined GALAH, LAMOST, APOGEE, \textit{Kepler} and \textit{Gaia} data and measured $\beta_R = 0.251 \pm 0.006 $, with $\sigma \simeq 40$--$45\,\mathrm{km\,s^{-1}}$ at $\tau = 6$\,Gyr. Earlier work with APOGEE and \textit{Gaia} put the index in the range $0.3$--$0.4$ and found the low- and high-$\alpha$ discs to heat quite differently \citep{Mackereth2019-cq}. Note that the scatter between these determinations, $\beta_R \in (0.25,0.4)$, is larger than many of their individual error bars. We should therefore be careful not to read too much into a prediction for $\beta_R$.

Anyway, if one proposes a transport mechanism in the Galactic disc---or proposes, say, a new form of dark matter that would lead to transport---it must be consistent with these measurements, within the errors. In Figure~\ref{fig:subhalo}, where we compare a predicted velocity dispersion with the Milky Way, we take as a round reference value $\sigma = 40\,\mathrm{km\,s^{-1}}$ for disc stars of age $10$\,Gyr, and we assign it errors of $10$ per cent in $\sigma$ and $30$ per cent in age.

\section{The impulsive regime}
\label{sec:White_Noise_Regime}

In this section we focus exclusively on the  impulsive regime \eqref{eqn:white_noise_def}. In \S\ref{sec:impulsive_coefficients} we work out the diffusion coefficients for any bath of impulsive fluctuations, and the transport behaviour that follows from them.  We then apply these results twice. In \S\ref{sec:white_noise_examples} we apply them to a fluctuating potential prescribed as a Gaussian white noise field, taking FDM as our main example. In \S\ref{sec:dm-substructures} we apply them to dark matter subhaloes and compact clouds.

In the impulsive regime the diffusion approximation (\S\ref{sec:diffusion_approximation}) is exact, so \eqref{eqn:Diffusion_Equation} is formally equivalent to the full Kramers--Moyal expansion.  The reason for this is that the coherence time is negligible, so every interval $\Delta t$, however short, encompasses many weak kicks, and $W(\Delta \bJ \vert \bJ)$ is Gaussian by the central limit theorem.\footnote{More quantitatively, the accumulated action change over an interval $\Delta t$ satisfying \eqref{eqn:Delta_t_window} is a sum of $\Delta t/t_\mathrm{coh}$ statistically independent increments, so by the central limit theorem the even moments grow as $\langle \vert\Delta \bJ\vert^n\rangle_\mathrm{ens} \propto \Delta t^{n/2}$, and for every $n\geq 3$ we have $\displaystyle \frac{\langle \Delta J_{i_1}\cdots \Delta J_{i_n}\rangle_\mathrm{ens}}{\Delta t} \propto \Delta t^{n/2 - 1} \xrightarrow[\ \Delta t \to 0\ ]{} 0$, where we let $t_\mathrm{coh} \to 0$ first, at fixed diffusion coefficients.} We can therefore completely characterize the distribution of action space kicks in the impulsive regime by calculating their second moments, i.e., the diffusion coefficients.

\subsection{Diffusion coefficients}
\label{sec:impulsive_coefficients}

Each impulsive encounter changes a star's velocity by some $\Delta \bm{v}= (\Delta v_\varphi, \Delta v_R)$ without changing its position. We therefore wish to calculate the action space diffusion coefficients $D_{ij}$ (equation~\eqref{eqn:diffusion_tensor}) due to an uncorrelated series of such velocity kicks.

Since $J_\varphi = Rv_\varphi$, an impulsive kick in velocity corresponds to a kick in angular momentum of $\Delta J_\varphi = R \Delta v_\varphi$. We can calculate the coefficient $D_{\varphi\varphi}$ by squaring this and ensemble-averaging, which in this case means averaging over many weak kicks at a fixed spatial position $\br(\btheta, \bJ)$, and then averaging over angles $\btheta$ at fixed action $\bJ$. Using the fact that the angle-average of ${R^2}$ returns $R_\mathrm{g}^2(J_\varphi)$ up to relative corrections $\mathcal{O}(\epsilon^2)$, we can calculate to this accuracy
\begin{align}
    D_{\varphi\varphi} = \frac{J_\varphi}{\Omega} \frac{\langle (\Delta v_\varphi)^2 \rangle_\mathrm{ens}}{\Delta t}.
    \label{eqn:D_phiphi_Formal}
\end{align}
To get the corresponding result for $D_{RR}$, we calculate the infinitesimal change in $J_R = \frac{1}{2}v_R^2/\kappa + \frac{1}{2}\kappa (R-R_\mathrm{g})^2$ due to the velocity kick, square the result, and perform the same averages. We find, to the same accuracy as before,
\begin{align}
   D_{RR} &=  \frac{J_R}{\kappa}\left[ \gamma^2 \frac{\langle (\Delta v_\varphi)^2\rangle_\mathrm{ens}}{\Delta t}  +\frac{\langle (\Delta v_R)^2\rangle_\mathrm{ens}}{\Delta t} \right].
    \label{eqn:D_RR_Formal}
\end{align}
An analogous calculation of $ D_{\varphi R}$ returns the result
\begin{align}
   D_{\varphi R} &= -\gamma^2 \frac{J_R}{\Omega} \frac{\langle  (\Delta v_\varphi)^2\rangle_\mathrm{ens}}{\Delta t} = - \gamma^2 \frac{J_R}{J_\varphi}D_{\varphi\varphi},
    \label{eqn:D_phiR_Formal}
\end{align}
meaning we need not calculate $D_{\varphi\varphi}$ and $D_{\varphi R}$ separately: knowledge of one is enough to determine the other.

A few comments are warranted regarding the diffusion coefficients \eqref{eqn:D_phiphi_Formal}--\eqref{eqn:D_phiR_Formal}. First, note that there are no surviving terms $\propto \langle \Delta v_\varphi \Delta v_R\rangle_\mathrm{ens}$. We did not assume this quantity is zero, but rather the prefactors in front of all such terms vanish when we perform the $\btheta$ averages. Second, we see that the signs of the diffusion coefficients are fixed: we always have $D_{\varphi\varphi} \geq 0$, $D_{RR}\geq 0$, and $D_{\varphi R} \leq 0 $.\footnote{In fact, these sign rules are true whether or not the orbits are epicyclic. This is obvious for $D_{\varphi\varphi}$ and $D_{RR}$ since they are averages of squared quantities. As for $D_{\varphi R}$, without making any epicyclic expansion one can show that
\begin{equation}
    D_{\varphi R} = \frac{J_\varphi}{\Omega_R}\Big[ 1 -
    \langle R^2 \rangle_{\btheta} \langle R^{-2} \rangle_{\btheta}
    \Big] \frac{\langle (\Delta v_\varphi)^2 \rangle_\mathrm{ens}}{\Delta t} \leq 0,
    \label{eqn:D_phiR_exact}
\end{equation}
where $\Omega_R$ is the radial frequency, $\langle ... \rangle_{\btheta}$ denotes an average over the unperturbed orbit, and we used the Cauchy--Schwarz inequality $\langle R^2 \rangle_{\btheta} \langle R^{-2} \rangle_{\btheta} \geq 1$.} Third, the typical magnitudes of the coefficients are related by
\begin{equation}
    D_{RR} \sim \vert D_{\varphi R} \vert \sim \epsilon_R^2 D_{\varphi\varphi},
\end{equation}
a result already found in BL88.

We can make further progress by assuming something about the action-dependence of the kick rate $\langle \vert \Delta \bm{v}\vert^2\rangle_\mathrm{ens}/\Delta t$. There are two limiting regimes where this is simple: when either the structures that are producing the fluctuations have a much higher velocity dispersion than the stars they scatter (e.g., a collection of subhaloes with velocity dispersion $\sigma_\mathrm{halo} \simeq 150$ km/s), or when they have a much lower velocity dispersion than the stars they scatter (e.g., a collection of cold, compact clouds nearly corotating with the disc). In the first case, the kick rate is independent of the star's own velocity and so $\langle \vert \Delta \bm{v}\vert^2\rangle_\mathrm{ens}/\Delta t$ is independent of $J_R$. Then the coefficients \eqref{eqn:D_phiphi_Formal} and \eqref{eqn:D_RR_Formal} are of power law form---see equations~\eqref{eqn:Dphiphi_power} and \eqref{eqn:DRR_power}---with $\alpha_\varphi = 0$ and $\alpha_R=1$, so over a narrow enough range in $J_\varphi$ the formulae of \S\ref{sec:diffusion_approximation} give
\begin{align}
\mathrm{rms}\,\delta J_R &\propto t,
    \label{eqn:impulse_rmsdJR} \\
    {\sigma} &\propto t^{1/2},
    \label{eqn:impulse_sigma} \\
    \mathrm{rms}\,\delta J_\varphi &\propto t^{1/2},
    \label{eqn:impulse_rmsdJphi} \\
    \mathrm{rms}\,\delta J_R / \mathrm{rms}\,\delta J_\varphi &\propto t^{1/2}.
    \label{eqn:impulse_rmsratio}
\end{align}
In the second case, the star encounters perturbers at a rate proportional to its own random speed $v$, but each encounter delivers an impulse proportional to $1/v$, so the kick rate---the encounter rate times the squared impulse---falls as $1/v \propto J_R^{-1/2}$. Then \eqref{eqn:D_phiphi_Formal} and \eqref{eqn:D_RR_Formal} are still of power law form, but with $\alpha_\varphi = -1/2$ and $\alpha_R=1/2$, and the formulae of
\S\S\ref{sec:radial_heating_theory}--\ref{sec:heating_v_migration} give
\begin{align}
    \mathrm{rms}\,\delta J_R &\propto t^{2/3},
    \label{eqn:impulse_rmsdJR_cold} \\
    {\sigma} &\propto t^{1/3},
    \label{eqn:impulse_sigma_cold} \\
    \mathrm{rms}\,\delta J_\varphi &\propto t^{1/3},
    \label{eqn:impulse_rmsdJphi_cold} \\
    \mathrm{rms}\,\delta J_R / \mathrm{rms}\,\delta J_\varphi &\propto t^{1/3}.
    \label{eqn:impulse_rmsratio_cold}
\end{align}
Equation~\eqref{eqn:impulse_sigma_cold} is the result of \citet{spitzer1953} for the growth of the velocity dispersion of a stellar population due to impulsive encounters with a bath of cold perturbers.

\subsection{White noise; fuzzy dark matter}
\label{sec:white_noise_examples}

Our first application is a bath of fluctuations that is uncorrelated in time, prescribed as a Gaussian random {field}. We treat it first because it is the simplest case, because the intuition gained will help us throughout the applications that follow, and because several astrophysically relevant perturbations (including those arising in FDM models) are of this kind.

\textit{Characterizing the fluctuations.}
Fluctuations with very short coherence time are almost never of long wavelength (see Figure~\ref{fig:timescale_diagram}), so we will assume they are of short or intermediate wavelength. Then, following \citetalias{hamilton2026galactokinetics}, we can expand in plane waves:
\begin{equation}
    \delta \phi(\br, t) = \sum_{\bk} \delta \phi_{\bk}(t) \me^{i\bk\cdot \br},
    \label{eqn:wave_expansion}
\end{equation}
where $\bk = (k_\varphi, k_R)$ is the local wavenumber. By assumption, the amplitudes $\delta \phi_{\bk}$ are delta-correlated in time, and we also take different wavenumbers to be uncorrelated, so that
\begin{equation}
    \langle \delta \phi^*_{\bk}(t) \delta \phi_{\bk'}(t') \rangle_\mathrm{ens} = Q_{\bk}\, \delta_{\bk}^{\bk'}\, \delta (t-t'),
    \label{eqn:delta_correlator}
\end{equation}
for some coefficients $Q_{\bk}$. The second of these assumptions is not very restrictive: for a bath that is statistically homogeneous on the scales of interest, translation invariance of the two-point function forces distinct wavenumbers to be uncorrelated whatever the statistics of the field, because nonlinearity enters only the higher correlators.\footnote{This assumption does not hold completely generally, however. A field that is homogeneous in \textit{shearing} coordinates rather than in the plane does correlate different radial wavenumbers at different times, because a single shearing wave is carried through $k_R$ by the shear. We retain those correlations explicitly in \S\ref{sec:QL_Stochastic_Short_Int}.}
We will pass to the continuum by writing
\begin{equation}
    \sum_{\bk}(...)\,Q_{\bk} \to \int \md \bk\, (...)\, Q(\bk),
    \label{eqn:sum_to_integral}
\end{equation}
so that $Q(\bk)$ is the fluctuation power per unit area of wavenumber space, with the factor $(2\pi)^{-2}$ that usually accompanies a two-dimensional Fourier integral absorbed into its definition, i.e. normalized so that
\begin{align}
    \int \md \bk \; Q(\bk) = \int_{-\infty}^{\infty}\!\!\md s\;
    \langle \delta\phi(\br, t)\, \delta\phi(\br, t-s)\rangle_\mathrm{ens} .
    \label{eqn:Q_normalisation}
\end{align}
Every wavenumber integral in this paper carries the same convention.  For a fluctuating field confined to a periodic box of side $L$, as in \S\ref{sec:ism}, the corresponding statement is $\sum_{\bk} \to (L/2\pi)^2\int\md\bk$, so that the power carried by one mode of the box is $(2\pi/L)^2 Q(\bk)$.

In practice, one is rarely handed a potential spectrum; instead one has a density spectrum and must convert it. Solving Poisson's equation for a mass distribution with in-plane wavenumber $\bk$ and vertical profile $\rho_{\bk}(z)$ gives the potential in the plane as
\begin{equation}
    \delta\phi_{\bk}(z=0) = -\frac{2\pi G}{\vert\bk\vert}
    \int \md z'\, \rho_{\bk}(z')\,\me^{-\vert\bk\vert\vert z'\vert}.
    \label{eqn:poisson_layer}
\end{equation}
For reference (and because it is a physically-motivated model for many relevant fluctuations), we use a simple exponential ansatz to illustrate the scalings of $\delta\phi_{\bk}$ with $\bk$: if $\rho_{\bk}(z) = (\delta\Sigma_{\bk}/2H)\,\me^{-\vert z\vert/H}$ where $\delta\Sigma_{\bk}$ is the surface density fluctuation, then
\begin{equation}
  \delta \phi_{\bk}(z=0) = -\frac{2\pi G\, \delta \Sigma_{\bk}}
  {\vert \bk \vert (1+\vert \bk \vert H)}.
  \label{eqn:poisson_layer_exp}
\end{equation}
In the limit of a razor-thin disc of fluctuations, $H \to 0$, we find $\delta \phi_{\bk} \propto \delta \Sigma_{\bk} / \vert \bk \vert$, while for a much thicker quasi-homogeneous distribution, $H \gg \vert \bk\vert^{-1}$, we have $\delta \phi_{\bk} \propto \delta \Sigma_{\bk} /\vert \bk \vert^{2}$. Squaring and integrating over the lifetime of a fluctuation, we find that
\begin{equation}
    Q_{\bk} = \left(\frac{2\pi G}{\vert \bk \vert}\right)^{2} \big\langle \vert \delta\Sigma_{\bk}\vert^2 \big\rangle_\mathrm{ens} \, \tau_{\bk},
    \quad \tau_{\bk} \equiv \int_{-\infty}^{\infty} \md s\; C_{\bk}(s),
    \label{eqn:poisson_conversion}
\end{equation}
where
\begin{equation}
    C_{\bk}(s) \equiv \frac{\langle \delta\Sigma^*_{\bk}(t)\,\delta\Sigma_{\bk}(t+s) \rangle_\mathrm{ens}}
    {\langle \vert\delta\Sigma_{\bk}\vert^2 \rangle_\mathrm{ens}}
    \label{eqn:autocorrelation}
\end{equation}
is the temporal autocorrelation function of $\delta\Sigma_{\bk}$,
which does not depend on $t$ for stationary fluctuations and satisfies $C_{\bk}(0)=1$.

For much of this subsection we take the potential spectrum to be an isotropic power law,
\begin{equation}
    Q(\bk) = \frac{\eta V_\mathrm{ref}^3}{k_\mathrm{ref}^3} \left(\frac{k}{k_\mathrm{ref}} \right)^p,
    \quad k_\mathrm{min} < k < k_\mathrm{max},
    \label{eqn:GRF_Power_Spectrum}
\end{equation}
where $\eta$ is a dimensionless fluctuation strength, $V_\mathrm{ref}$ is a reference velocity that enters only through the combination $\eta V_\mathrm{ref}^3$ (in all numerical calculations we take $V_\mathrm{ref} = 220\,\mathrm{km\,s^{-1}}$), $k \equiv \vert\bk\vert$, and $k_\mathrm{ref}$ is a fixed reference wavenumber. The reference scales appear cubed because a bath that is delta-correlated in time has a spectrum with dimensions of (potential)$^2\times$area$\times$time; the crossing time $1/(k_\mathrm{ref}V_\mathrm{ref})$ of the reference scale supplies the time, and keeps $\eta$ dimensionless. If there is no preferred scale for the fluctuations---if, for instance, they arise from Poisson-distributed point masses---and if $\tau_{\bk}$ is constant, then \eqref{eqn:poisson_conversion} gives exactly $p = -2$ for a flattened distribution of perturbers and $p = -4$ for a homogeneous one. Having more power concentrated on large (small) scales than this corresponds to a steeper (shallower) power law index $p$.

It turns out that FDM supplies fluctuations of precisely this kind: a roughly isotropic, homogeneous spectrum with index $p=-4$ over a large range of $k$ values, with
a built-in Gaussian cutoff at the high-$k$ end \citep{hui2017ultralight}. More precisely, quantum interference in a halo of particle mass $\mu = 10^{-22}$\,eV and one-dimensional velocity dispersion $\sigma_\mathrm{halo}=150\,\mathrm{km\,s^{-1}}$ produces density fluctuations correlated over the reduced de Broglie length and the associated timescale
\begin{equation}
    \bar\lambda_\mathrm{dB} = \frac{\hbar}{\mu\sigma_\mathrm{halo}} \simeq 130\,\mathrm{pc},
    \quad t_\mathrm{coh} = \frac{\bar\lambda_\mathrm{dB}}{\sigma_\mathrm{halo}}
    \simeq 0.8\,\mathrm{Myr}.
    \label{eqn:fdm_scales}
\end{equation}
Treating the halo wavefunction as a Gaussian random field with a Maxwellian velocity distribution
gives the density spectrum in closed form \citep{hui2017ultralight, bar2019relaxation}:
\begin{equation}
    P_\rho(k) = \pi^{3/2}\,\bar\lambda_\mathrm{dB}^3\,\rho_0^2\, \me^{-k^2\bar\lambda_\mathrm{dB}^2/4},
    \label{eqn:fdm_density_spectrum}
\end{equation}
normalized so that $\int \md^3\bk\,P_\rho/(2\pi)^3 = \rho_0^2$ where $\rho_0$ is the mean-field local halo density, i.e., so that the FDM granules are order-unity density fluctuations. Since $\bar\lambda_\mathrm{dB}$ is about a hundred parsecs while the halo properties vary on kiloparsec scales, we may treat the bath as locally homogeneous and isotropic. The corresponding potential spectrum is
\begin{align}
    {Q_\mathrm{FDM}(\bk)} = \frac{\eta_\mathrm{FDM}V_\mathrm{ref}^3}{\bar\lambda_\mathrm{dB}}\, k^{-4}\, \mathcal{F}(k\bar\lambda_\mathrm{dB}),
    \label{eqn:fdm_Q}
\end{align}
i.e., the power law \eqref{eqn:GRF_Power_Spectrum} with $p=-4$ and $k_\mathrm{ref} = 1/\bar\lambda_\mathrm{dB}$, multiplied by a cutoff function that takes the form\footnote{To see this, note that Poisson's equation turns \eqref{eqn:fdm_density_spectrum} into $(4\pi G/k^2)^2P_\rho(k)$; a star in the plane feels the $k_z$ integral of that, $\int\md k_z(\cdots)/2\pi$, which flattens $k^{-4}P_\rho$ to $k^{-3} P_\rho$; and the force decorrelates as the granule pattern is carried past the star, which by \eqref{eqn:poisson_conversion} returns $\tau_{\bk} = \sqrt{2\pi}/(k v_\mathrm{rel})$. Carrying out the $k_z$ integral yields the result given in \eqref{eqn:fdm_Q}--\eqref{eqn:amplitude_FDM}. For reference, $\mathcal{F}(x) \to 1$ as $x\to 0$ and $\mathcal{F}$ decays super-exponentially for $x\gtrsim2$.}
\begin{equation}
    \mathcal{F}(x) = \left(1-\frac{x^2}{2}\right)\,\mathrm{erfc}\left(\frac{x}{2}\right) + \frac{x}{\sqrt{\pi}}\,\me^{-x^2/4},
    \label{eqn:cutoff_FDM}
\end{equation}
and the amplitude is given by
\begin{align}
    \eta_\mathrm{FDM} & = \frac{\sqrt{2}\,\pi^2 G^2\rho_0^2 \bar\lambda_\mathrm{dB}^4}{v_\mathrm{rel}\,V_\mathrm{ref}^3} \nn \\
    & \simeq 2.4\times 10^{-9} \bigg(\frac{\rho_0}{0.01\,M_\odot\,\mathrm{pc^{-3}}}\bigg)^{2}
    \bigg(\frac{\mu}{10^{-22}\,\mathrm{eV}}\bigg)^{-4}.
    \label{eqn:amplitude_FDM}
\end{align}
In the numerical estimate of the amplitude above, we have evaluated $\eta_\mathrm{FDM}$ at $v_\mathrm{rel} = (V^2+\sigma_\mathrm{halo}^2)^{1/2} \simeq 266\,\mathrm{km\,s^{-1}}$. Note that we have used $v_\mathrm{rel}$ rather than the $\sigma_\mathrm{halo}$ of \eqref{eqn:fdm_scales} because two motions move the granules relative to a disc star: the star's orbital motion through the non-rotating halo, at speed $V$, and the granules' own motion, at $\sigma_\mathrm{halo}$. Neither of these is the star's \textit{random} velocity, $\sigma \lesssim 50\,\mathrm{km\,s^{-1}}$, which barely affects $v_\mathrm{rel}$. The kick rate is therefore the same for every star in the population, so fuzzy dark matter is an example of the first of the two limits of \S\ref{sec:impulsive_coefficients}, with $\alpha_\varphi = 0$, $\alpha_R = 1$.

\textit{Classifying the regime.}
A white-noise bath is by construction the limit $t_\mathrm{coh}/t_k \to 0$: its bandwidth exceeds every dynamical frequency available to the star, so the interaction is impulsive (equation \eqref{eqn:white_noise_def}). To show that FDM is also in this state we take $k \sim 1/\bar\lambda_\mathrm{dB}$ and follow the short-wavelength branch of \eqref{eqn:t_k} to estimate
\begin{equation}
    \frac{t_\mathrm{coh}}{t_k} \sim \frac{\bar\lambda_\mathrm{dB}/\sigma_\mathrm{halo}}{\pi\bar\lambda_\mathrm{dB}/\sigma} = \frac{\sigma}{\pi\sigma_{\mathrm{halo}}} \ll 1,
    \label{eqn:fdm_impulsive}
\end{equation}
since disc orbits are much cooler than halo orbits. Here $t_\mathrm{coh}$ is the lifetime of the granules. If we instead use the shorter timescale on which a disc star sees the granule pattern change (i.e., exchanging $\sigma_\mathrm{halo}$ for $v_\mathrm{rel}$), the ratio \eqref{eqn:fdm_impulsive} is smaller still.

\textit{Evaluating the coefficients.}
To calculate the diffusion coefficients for white noise fluctuations, we require the velocity increments $\langle (\Delta v_\varphi)^2\rangle_\mathrm{ens}$ and $\langle (\Delta v_R)^2\rangle_\mathrm{ens}$ that enter \eqref{eqn:D_phiphi_Formal}--\eqref{eqn:D_phiR_Formal}. Using the equation of motion $\md \bm{v}/\md t = -\p \delta \phi/\p \br$ with the expansion \eqref{eqn:wave_expansion} and the correlator \eqref{eqn:delta_correlator}, for the azimuthal increment we have
\begin{align}
    \langle (\Delta v_\varphi)^2 \rangle_\mathrm{ens} & = \sum_{\bk}k_\varphi^2 Q_{\bk},
    \label{eqn:impulsive_Delta_vphivphi}
\end{align}
and for the radial increment, we find
\begin{align}
    \langle (\Delta v_R)^2 \rangle_\mathrm{ens} &= \sum_{\bk}k_R^2 Q_{\bk}.
    \label{eqn:impulsive_Delta_vRvR}
\end{align}
Substituting these into \eqref{eqn:D_phiphi_Formal} and \eqref{eqn:D_RR_Formal}, we find the azimuthal diffusion coefficient
\begin{align}
    D_{\varphi\varphi} & = \frac{J_\varphi}{\Omega} \int \md \bk\, k_\varphi^2 Q(\bk),
    \label{eqn:D_phiphi_impulsive}
\end{align}
and the radial diffusion coefficient
\begin{align}
    D_{RR} & = \frac{J_R}{\kappa}  \int \md \bk \big[ \gamma^2 k_\varphi^2 + k_R^2 \big]Q(\bk).
    \label{eqn:D_RR_impulsive}
\end{align}
For an isotropic spectrum $Q(\vert \bk \vert)$, we therefore always have the relation
\begin{align}
    D_{RR} = \frac{\gamma \big( 1 + \gamma^2 \big)}{2} \, \frac{J_R}{J_\varphi} D_{\varphi\varphi}.
    \label{eqn:D_RR_k}
\end{align}
Also, since $D_{\varphi R}$ follows from the identity \eqref{eqn:D_phiR_Formal}, we need only calculate one of these three coefficients explicitly, which we take to be $D_{\varphi\varphi}$.

Putting the power law \eqref{eqn:GRF_Power_Spectrum} into \eqref{eqn:D_phiphi_impulsive} and assuming $p \neq -4$ gives
\begin{align}
    D_{\varphi\varphi} = \frac{\pi \eta V_\mathrm{ref}^3 k_\mathrm{ref} J_\varphi}{(4+p)\Omega} \bigg[ \left( \frac{k_\mathrm{max}}{k_\mathrm{ref}}\right)^{4+p} - \left( \frac{k_\mathrm{min}}{k_\mathrm{ref}}\right)^{4+p}\bigg].
    \label{eqn:D_phiphi_k}
\end{align}
So for $p > -4$ the transport is dominated by the smallest scales, $k \sim k_\mathrm{max}$, and for $p < -4$ by the largest, $k \sim k_\mathrm{min}$. At exactly $p=-4$ we instead find
\begin{align}
    D_{\varphi\varphi}  = \frac{\pi \eta V_\mathrm{ref}^3 k_\mathrm{ref} J_\varphi}{\Omega} \, \ln\frac{k_\mathrm{max}}{k_\mathrm{min}} .
    \label{eqn:D_phiphi_k_log}
\end{align}
The Coulomb logarithm on the right hand side is expected, since $p=-4$ is precisely the spectrum of a three-dimensional homogeneous Poisson field of perturbers (\S\ref{sec:dm-substructures}). Note from \eqref{eqn:fdm_Q} that FDM has $p=-4$ from the largest wavelengths (or, more precisely, wavelengths comparable to the dark matter halo scale radius) down to the cutoff at the de Broglie wavelength.

\textit{Reading off predictions.}
The coefficients \eqref{eqn:D_phiphi_impulsive}--\eqref{eqn:D_RR_impulsive} are of power-law form (equations~\eqref{eqn:Dphiphi_power} and \eqref{eqn:DRR_power}) with $\alpha_\varphi = 0$ and $\alpha_R=1$. Thus, over a range in $J_\varphi$ narrow enough that $\Omega$, $\kappa$ and the spectrum $Q(\bk)$ may all be treated as approximately fixed, the results of \S\ref{sec:diffusion_approximation} give
\begin{align}
    {\langle J_R\rangle(t)} &{= \langle J_R\rangle(0) + \tfrac{1}{2}\,d_{RR}\,t ,}
    \label{eqn:impulsive_JR_of_t}
    \\
    {\mathrm{rms}\,\delta J_R} &{= \big[d_{RR}\,t\, \langle J_R\rangle(t)\big]^{1/2} ,}
    \label{eqn:impulsive_scalings_a}
    \\
    \mathrm{rms}\,\delta J_\varphi &= \big(D_{\varphi\varphi}\, t\big)^{1/2},
    \label{eqn:impulsive_scalings_b}
    \\
    \sigma &= {\big[\sigma^2(0) + \kappa\, d_{RR}\,t/2\big]^{1/2}} ,
    \label{eqn:impulsive_scalings_c}
\end{align}
where $d_{RR} \equiv D_{RR}/J_R$ can be read off from \eqref{eqn:D_RR_impulsive} (or from \eqref{eqn:D_RR_k}--\eqref{eqn:D_phiphi_k_log} for isotropic power-law spectra). Furthermore, dividing \eqref{eqn:impulsive_scalings_a} by \eqref{eqn:impulsive_scalings_b} and using the isotropy relation \eqref{eqn:D_RR_k}, we find the ratio
\begin{equation}
    \frac{\mathrm{rms}\,\delta J_R}{\mathrm{rms}\,\delta J_\varphi} = \bigg({\frac{\gamma(1+\gamma^2)}{2}}\, \frac{\langle J_R\rangle(t)}{J_\varphi}\bigg)^{1/2} \simeq 1.5 \, \epsilon(t),
  \label{eqn:impulsive_ratio}
\end{equation}
where $\langle J_R\rangle(t)$ is the \textit{current} mean radial action \eqref{eqn:impulsive_JR_of_t}, $\epsilon$ is the small parameter given in equation \eqref{eqn:epsilon_def}, and we substituted $\gamma=\sqrt{2}$. We emphasize that nothing about the perturbers appears explicitly here: an isotropic, impulsive bath of fluctuations \textit{always} drives heating and migration in a ratio fixed by the total heating (via $\langle J_R \rangle(t)$) and the local slope of the rotation curve (via $\gamma$).

\textit{Numerical verification.}
To test these predictions, we performed simulations of a flat-rotation-curve shearing sheet (e.g., \citealt{GoldreichLyndenBell1965, binney2020shearing}) centred at $R_\mathrm{g} = 8R_0$, integrating the orbits of $N = 3000$ massless tracers through a prescribed isotropic Gaussian random field of potential fluctuations with the spectrum \eqref{eqn:GRF_Power_Spectrum}.  We take $\eta = 1.6\times10^{-8}$ and $\lambda_\mathrm{ref} = 2\pi/k_\mathrm{ref} = 0.1R_0$, and choose units $R_0 = 1\,$kpc and $V_0 = 220\,$km/s. We also drive the sheet with the FDM spectrum \eqref{eqn:fdm_Q} itself, $k^{-4}\mathcal{F}(k\bar\lambda_\mathrm{dB})$, with $\mu = 10^{-22}$\,eV and $\sigma_\mathrm{halo} = 150\,\mathrm{km\,s^{-1}}$, normalized to the large-scale power of the $p = -4.3$ spectrum. With that experiment we therefore test our predictions for a marginal $k^{-4}$ spectrum with a de Broglie cutoff; the amplitude of the real bath, $\eta_\mathrm{FDM}$, enters only the Milky Way estimate below. For both our pure power law spectra and FDM-motivated fluctuation fields, new realizations are drawn every $0.05\,R_0/V_0 = 0.22$\,Myr, ensuring the fluctuations meet the impulsive requirement $t_{\mathrm{coh}}/t_k \ll 1$. We draw the stars' initial orbits from a Schwarzschild DF that is homogeneous in $J_\varphi$ over the (narrow) extent of the simulated sheet and has a very small velocity dispersion
$\sigma = 0.003V_0$. We describe the construction more fully in Appendix~\ref{app:impulsive_check}.

\begin{figure}
    \centering
    \includegraphics[width=0.95\columnwidth]{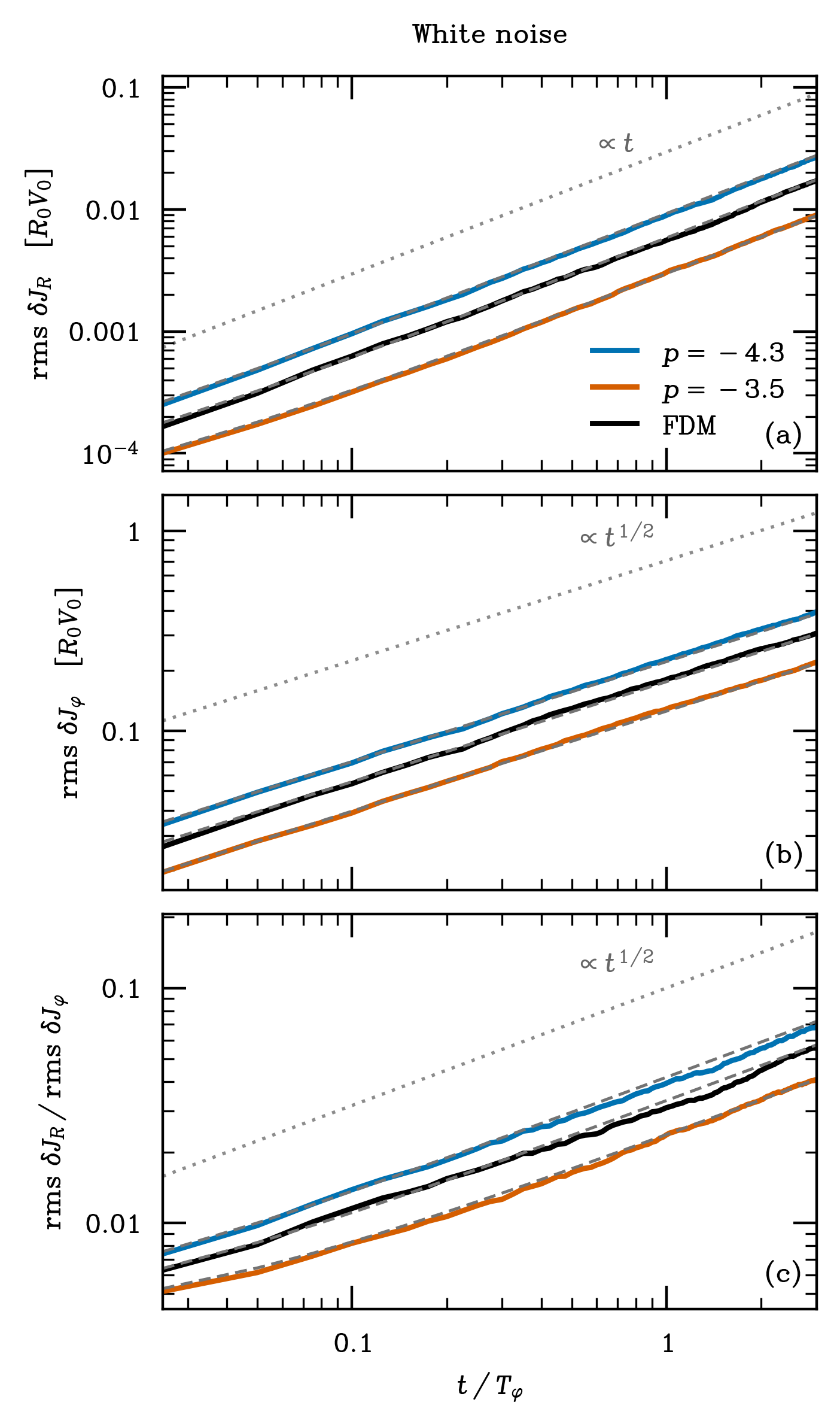}
    \caption{Transport in a shearing sheet driven by three prescribed isotropic white-noise spectra, for a population of $N=3000$ stars born on nearly circular orbits. In panels (a), (b) and (c) we plot $\mathrm{rms}\,\delta J_R$, $\mathrm{rms}\,\delta J_\varphi$ and their ratio as functions of time, in units of the circular period $T_\varphi$ at the centre of the sheet. Blue and vermilion lines are for the power-law spectrum \eqref{eqn:GRF_Power_Spectrum} with $p=-4.3$ and $p=-3.5$ respectively. Black lines are for the fuzzy dark matter spectrum \eqref{eqn:fdm_Q}, which we normalize to have the same large-scale power as the spectrum with $p=-4.3$. Grey dashed lines show the predictions \eqref{eqn:impulsive_scalings_a}, \eqref{eqn:impulsive_scalings_b}, and \eqref{eqn:impulsive_ratio}, and dotted grey lines show the asymptotic slope of each panel.}
    \label{fig:impulsive_check}
\end{figure}

In Figure~\ref{fig:impulsive_check} we compare the evolution of $\mathrm{rms}\,\delta J_R(t)$, $\mathrm{rms}\,\delta J_\varphi(t)$ and their ratio measured from simulations against \eqref{eqn:impulsive_scalings_a}, \eqref{eqn:impulsive_scalings_b} and \eqref{eqn:impulsive_ratio}, for three spectra: $p=-4.3$, $p=-3.5$, and the FDM spectrum, band-limited at wavelengths $\lambda_\mathrm{min} = 0.1R_0$ and $\lambda_\mathrm{max} = 2R_0$. We see that all three numerical examples follow the theoretical predictions very closely.

\begin{figure}
    \centering
    \includegraphics[width=0.95\columnwidth]{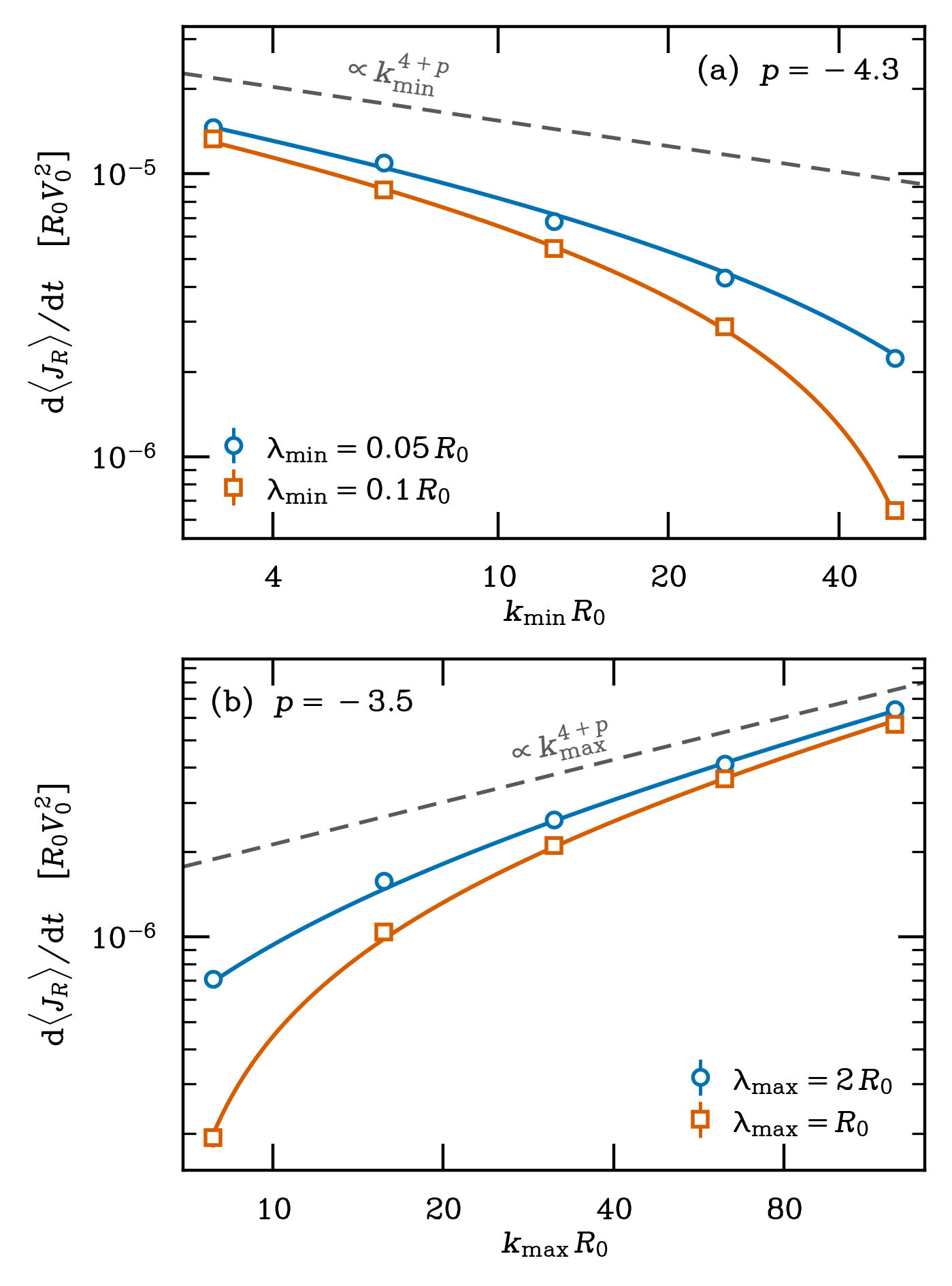}
    \caption{The heating rate $\md\langle J_R\rangle/\md t$ measured in the shearing sheet, as a function of one cutoff of the band-limited spectrum \eqref{eqn:GRF_Power_Spectrum}. In panel (a) the spectrum is steep, $p = {-4.3}$, and we vary $k_\mathrm{min}$. In panel (b) it is shallow, $p={-3.5}$, and we vary $k_\mathrm{max}$. Blue circles and vermilion squares are the measurements at the two values of the other cutoff given in each legend, with error bars from four equal blocks of the stellar population. Solid curves are the predictions that follow from \eqref{eqn:D_RR_k} and \eqref{eqn:D_phiphi_k}. The dashed grey line is the power law $\propto k^{4+p}$ that the predictions approach as the band widens. All runs have $\eta = 1.6\times10^{-9}$ and $k_\mathrm{ref}=2\pi/(0.1R_0)$.}
    \label{fig:scales}
\end{figure}

In Figure~\ref{fig:scales} we plot the heating rate $\md \langle J_R \rangle/\md t$ from these experiments and others like them, varying the band of wavelengths available to the fluctuations. In panel (a), which is for the steep spectrum $p=-4.3$, we show the result of varying $k_\mathrm{min}$ for two fixed values of $k_\mathrm{max}$; in panel (b), which is for the shallow spectrum $p=-3.5$, we vary $k_\mathrm{max}$ for two fixed $k_\mathrm{min}$. These results confirm that it is indeed the largest scales that dominate for $p<-4$ and the smallest for $p>-4$. Where the measured points fall furthest below the asymptotic power laws---at the largest $k_\mathrm{min}$ in panel (a) and the smallest $k_\mathrm{max}$ in panel (b)---the band has become too narrow for one cutoff to completely dominate the other.

\textit{Application to the Milky Way}.
Taking equation~\eqref{eqn:impulsive_ratio} and assuming a Solar-neighbourhood population heated to $\sigma = 40\,\mathrm{km\,s^{-1}}$ at the present day (so that $\langle J_R\rangle = 41\,\mathrm{kpc\,km\,s^{-1}}$ and $J_\varphi = 1760\,\mathrm{kpc\,km\,s^{-1}}$), we predict
\begin{equation}
    \frac{\mathrm{rms}\,\delta J_R}{\mathrm{rms}\,\delta J_\varphi} = 0.22,
    \label{eqn:impulsive_ratio_number}
\end{equation}
about twice as large as the observed ratio \eqref{eqn:ratio}. Said differently, an impulsive bath that supplied all of the observed heating \eqref{eqn:rmsJR} would supply only about $280\,\mathrm{kpc\,km\,s}^{-1}$ of migration, which is less than half of the observed amount \eqref{eqn:rmsJphi}. White-noise fields like FDM can therefore contribute to Galactic radial transport, but they cannot be the main contributor. Note that we are able to reach this conclusion without any detailed knowledge of the fluctuations' spatial structure.

For FDM, we can go further and use transport measurements alone to bound the particle mass. Putting $\eta_\mathrm{FDM}$ into \eqref{eqn:D_phiphi_k_log} and using the isotropy relation \eqref{eqn:D_RR_k} (i.e., treating FDM as an isotropic power law forcing with a cutoff), the heating rate of a disc immersed in such a halo is
\begin{align}
    \frac{\md \sigma^2}{\md t} &{= \frac{1+\gamma^2}{2}\,\pi\, \frac{\eta_\mathrm{FDM}V_\mathrm{ref}^3}{\bar\lambda_\mathrm{dB}}\,\ln\Lambda} \nn \\
    & {\simeq 3.9\,\mathrm{km^2\,s^{-2}\,Gyr^{-1}}\,
      \bigg(\frac{\mu}{10^{-22}\,\mathrm{eV}}\bigg)^{-3}} \nn \\
    & \quad\quad\quad\quad\quad\quad{\times\bigg(\frac{\sigma_\mathrm{halo}}{150\,\mathrm{km\,s^{-1}}}\bigg)^{-3} \left(\frac{\ln\Lambda}{4}\right),}
    \label{eqn:fdm_heating_rate}
\end{align}
where $\ln\Lambda = \ln(k_\mathrm{max}/k_\mathrm{min})$ is the logarithm of \eqref{eqn:D_phiphi_k_log}, with $k_\mathrm{max} = 1.24/\bar\lambda_\mathrm{dB}$, the effective upper limit that the cutoff $\mathcal{F}$ imposes on the integral, and $k_\mathrm{min}$ the inverse size of the region over which the halo is homogeneous; we take $\ln\Lambda = 4$, i.e.\ $k_\mathrm{min} \simeq (6\,\mathrm{kpc})^{-1}$.\footnote{A far cruder estimate gives nearly the same number. If we describe the bath as a population of `quasiparticles' of mass $\pi^{3/2}\rho_0\bar\lambda_\mathrm{dB}^3 = 1.2\times10^{5}M_\odot$ \citep{bar2019relaxation} and put this mass into the discrete-perturber coefficient \eqref{eqn:D_phiphi_subhalo}, we reproduce \eqref{eqn:fdm_heating_rate} to within $30$ per cent. However, \citet{zupancic2024fuzzy} find that this quasiparticle picture overpredicts the heating after many dynamical times.} Requiring that FDM produce at most a fraction $\chi \in (0, 1]$ of the dispersion $\sigma = 40\,\mathrm{km\,s^{-1}}$ observed in the Solar neighbourhood after $6\,$Gyr (and assuming that stars are born on perfectly cold orbits) implies
\begin{equation}
    \mu \gtrsim 4\times 10^{-23}\,\mathrm{eV}\,\left(\frac{\chi}{0.5}\right)^{-2/3}\bigg(\frac{\sigma_\mathrm{halo}}{150\,\mathrm{km\,s^{-1}}}\bigg)^{-1}\bigg(\frac{\ln\Lambda}{4}\bigg)^{1/3}.
    \label{eqn:fdm_bound}
\end{equation}
This constraint is comparable to, and entirely independent of, those obtained from the \textit{vertical} heating of discs \citep{church2019heating, chiang2023can, yang2024galactic}. Neither the radial nor the vertical heating constraint is competitive with the much stronger limits on $\mu$ from the Lyman-$\alpha$ forest \citep{rogers2021strong} and from the abundance of Milky Way satellites \citep{nadler2021constraints}; the advantage of the heating constraints is that they rely only on local disc kinematics.

\subsection{Subhaloes and compact clouds}
\label{sec:dm-substructures}

The fluctuations of \S\ref{sec:white_noise_examples} were specified as a field. Here, we specify them instead via a population of discrete spheroidal perturbers---either dark matter subhaloes or idealized, compact gas `clouds'. Since this is so closely related to classical literature \citep{spitzer1951,spitzer1953,lacey1985massive}, we keep the presentation here as concise as possible. We also refer the reader to \citet{penarrubia2018fluctuations, penarrubia2019stochastic} for a thorough statistical treatment.

\textit{Characterizing the fluctuations.}
Such a population is specified by a perturber mass $m_\mathrm{p}$, a number density $n_\mathrm{p}$ (equivalently a mass density $\rho_\mathrm{p} = n_\mathrm{p} m_\mathrm{p}$), and an isotropic Maxwellian velocity distribution of one-dimensional dispersion $\sigma_\mathrm{p}$. The coherence time is the duration of a flyby, $t_\mathrm{coh}\sim b/v_\mathrm{rel}$, where $b$ is the impact parameter and $v_\mathrm{rel} = \vert \bm{v} - \bm{v}_\mathrm{p}\vert$ is the star--perturber relative speed. $\Lambda$CDM subhaloes have $\sigma_\mathrm{p} = \sigma_\mathrm{halo} \simeq 150\,\mathrm{km\,s^{-1}} \gg \sigma$, so $v_\mathrm{rel}$ is essentially independent of the star's random velocity. By contrast, the classical `compact clouds' nearly corotate with the disc and have $\sigma_\mathrm{p}$ of a few $\mathrm{km\,s^{-1}} \ll \sigma$, so $v_\mathrm{rel} \sim v$, where $v$ is the star's own random speed.

\textit{Classifying the regime.}
For subhaloes, $t_\mathrm{coh}$ is shorter than both of the timescales that enter the definition \eqref{eqn:t_k} of $t_k$. Firstly, $t_\mathrm{coh}$ is shorter than $\pi/(k\sigma)$ by the factor $\sigma/\sigma_\mathrm{halo}$ at every wavelength. Secondly, it is shorter than the epicyclic timescale $\pi/\kappa$ for any structure smaller than $2\pi \sigma_\mathrm{halo}/\kappa \simeq 25$\,kpc, and all structures of interest are smaller than this. The condition \eqref{eqn:white_noise_def} is therefore satisfied automatically (hence the dot-dashed locus along which such populations are drawn in Figure~\ref{fig:timescale_diagram}). For cold clouds we find $t_\mathrm{coh}/t_k \sim (b/v)/(\pi/\kappa) \sim b/(\pi a)$.  Encounters closer than a few epicyclic amplitudes are impulsive, while more distant ones leave the actions adiabatically invariant and thus the transport they drive is negligible. A cold cloud population therefore supplies its own outer cutoff, $b_\mathrm{max}\sim a$.

\textit{Evaluating the coefficients.}
We will employ the classic Chandrasekhar result for the second moment of velocity kicks \citep{Binney2008-ou}:
\begin{equation}
    \frac{\langle \vert \Delta \bm{v}\vert^2\rangle_\mathrm{ens}}{\Delta t} = {8\pi G^2 m_\mathrm{p} \rho_\mathrm{p} \ln\Lambda}\,\big\langle v_\mathrm{rel}^{-1} \big\rangle_\mathrm{p},
    \label{eqn:chandrasekhar_second_moment}
\end{equation}
where $\ln \Lambda = \ln(b_\mathrm{max}/b_\mathrm{min})$ is the usual Coulomb logarithm and $\langle \cdots \rangle_\mathrm{p}$ is the average over the Maxwellian of perturber velocities at fixed stellar velocity $\bm{v}(\btheta, \bJ)$, namely
\begin{equation}
    \big\langle v_\mathrm{rel}^{-1} \big\rangle_\mathrm{p} = \frac{1}{v}\,\mathrm{erf}\bigg(\frac{v}{\sqrt{2}\,\sigma_\mathrm{p}}\bigg).
    \label{eqn:inverse_V}
\end{equation}
For subhaloes ($v \ll \sigma_\mathrm{p}$), equation~\eqref{eqn:inverse_V} gives $\langle v_\mathrm{rel}^{-1}\rangle_\mathrm{p} = \sqrt{2/\pi}/\sigma_\mathrm{p}$, the same for every star. The kicks are then isotropic in three dimensions, so each velocity component in \eqref{eqn:D_phiphi_Formal}--\eqref{eqn:D_phiR_Formal} receives one third of \eqref{eqn:chandrasekhar_second_moment}, and \eqref{eqn:D_phiphi_Formal} gives
\begin{equation}
    D_{\varphi\varphi} = \frac{8\pi}{3}\sqrt{\frac{2}{\pi}}\,\frac{G^2 m_\mathrm{p} \rho_\mathrm{p} \ln\Lambda}{\sigma_\mathrm{p}}\,\frac{J_\varphi}{\Omega},
    \label{eqn:D_phiphi_subhalo}
\end{equation}
with $D_{RR}$ and $D_{\varphi R}$ fixed by \eqref{eqn:D_RR_Formal}--\eqref{eqn:D_phiR_Formal}.
It follows that
\begin{equation}
    \alpha_\varphi = 0, \qquad \alpha_R = 1.
    \label{eqn:subhalo_indices}
\end{equation}
For compact clouds ($v \gg \sigma_\mathrm{p}$), on the other hand, \eqref{eqn:inverse_V} returns\footnote{We are cheating slightly here, because encounters with this cold distribution of compact clouds would not really be isotropic. However, accounting for this fact only complicates the algebra and modifies some prefactors, but does not affect any of the power-law scalings found here. The anisotropy does matter for the equilibrium shape of the velocity ellipsoid \citep{ida1993origin}.} $\langle v_\mathrm{rel}^{-1}\rangle_\mathrm{p} = 1/v$, and since a star of radial action $J_R$ has epicyclic speed $\sim \kappa a_R = (2\kappa J_R)^{1/2}$, the kick rate falls $\propto J_R^{-1/2}$: the coefficients are again power laws, but now with
\begin{equation}
    \alpha_\varphi = -\tfrac{1}{2}, \qquad \alpha_R = \tfrac{1}{2}.
    \label{eqn:cloud_indices}
\end{equation}

\textit{Reading off predictions.}
Given the indices \eqref{eqn:subhalo_indices} and \eqref{eqn:cloud_indices} we can read off the transport scalings from equations~\eqref{eqn:impulse_rmsdJR}--\eqref{eqn:impulse_rmsratio_cold}. In particular, we recover the two classical heating laws:
\begin{equation}
    \sigma \propto t^{1/2} \;\;(\text{subhaloes}), \quad
    \sigma \propto t^{1/3} \;\;(\text{cold clouds}).
    \label{eqn:cloud_heating_laws}
\end{equation}
Furthermore, since both limits have $\alpha_\varphi = \alpha_R - 1$, equations \eqref{eqn:heating_migration_ratio_approximate_n1} and \eqref{eqn:mean_JR_evolution_cold} give for the heating-to-migration ratio of a population born cold
\begin{equation}
    \frac{\mathrm{rms}\,\delta J_R}{\mathrm{rms}\,\delta J_\varphi} = \bigg(g_{\alpha_R}\,\frac{\gamma(1+\gamma^2)}{2}\, \frac{\langle J_R\rangle(t)}{J_\varphi}\bigg)^{1/2} ,
    \label{eqn:impulsive_ratio_general}
\end{equation}
where
\begin{equation}
    g_{\alpha_R} \equiv \frac{(2-\alpha_R)\,\Gamma\big(\frac{3}{2-\alpha_R}\big)\,\Gamma\big(\frac{1}{2-\alpha_R}\big)}{2\,\Gamma\big(\frac{2}{2-\alpha_R}\big)\,\Gamma\big(\frac{\alpha_R}{2-\alpha_R}\big)}
    \label{eqn:impulsive_ratio_factor}
\end{equation}
is a pure number, equal to $1$ for $\alpha_R = 1$ (which recovers \eqref{eqn:impulsive_ratio}) and
to $0.42$ for $\alpha_R = 1/2$.

\textit{Numerical verification.}
We consider the same shearing sheet as in \S\ref{sec:white_noise_examples}, but now we embed it in a homogeneous, isotropic three dimensional bath of Plummer spheres moving on straight lines with velocities drawn from a Maxwellian of dispersion $\sigma_\mathrm{p}$. For `subhaloes' we take a scale radius of $50$\,pc and truncate each perturber's force beyond a radius $r_\mathrm{cut} = 1$\,kpc. For `clouds' we take a scale radius of $4$\,pc and truncate at $r_\mathrm{cut} = 80$\,pc. In both cases the Coulomb logarithm is fixed by the geometry of the experiment. For further details, see Appendix~\ref{app:impulsive_check}.

\begin{figure}
    \centering
    \includegraphics[width=0.95\columnwidth]{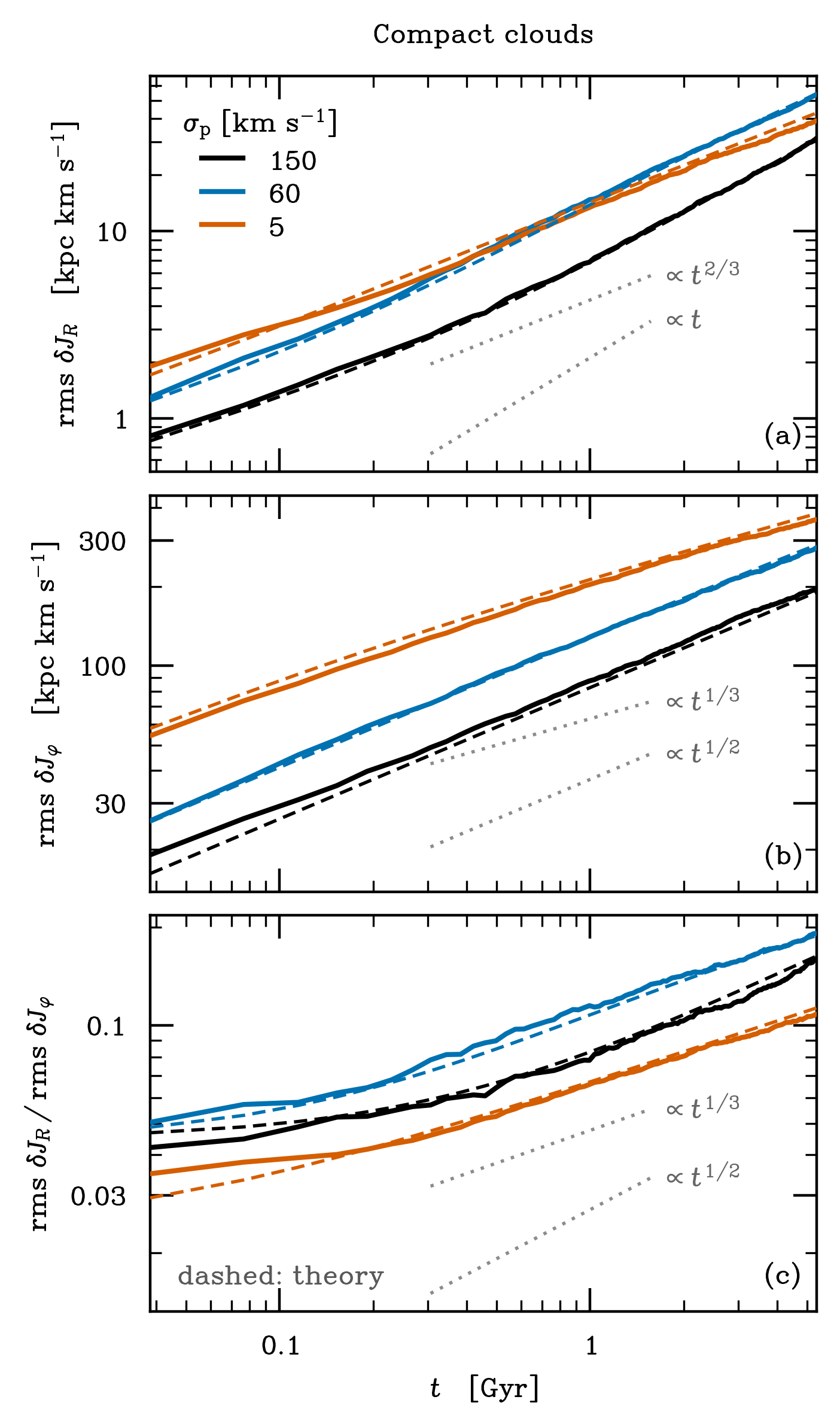}
    \caption{Heating and migration in shearing-sheet simulations with Plummer perturbers ($m_\mathrm{p} = 4.8\times 10^4 M_\odot$, scale radius $4$\,pc, force truncated beyond $80$\,pc, $\rho_\mathrm{p} = 1.3\,M_\odot\,\mathrm{pc}^{-3}$) and stars born with $\sigma = 8\,\mathrm{km\,s^{-1}}$. The runs differ only in the perturbers' velocity dispersion $\sigma_\mathrm{p}$, which is $150$, $60$ and $5\,\mathrm{km\,s^{-1}}$ in black, blue and vermilion respectively. Dashed lines of the same colour are the predictions of the diffusion equation~\eqref{eqn:diffusion_general}, with the diffusion tensor that we calculate from the Chandrasekhar coefficient \eqref{eqn:chandrasekhar_second_moment} and the Maxwellian average \eqref{eqn:inverse_V} (see text). Dotted grey lines show the asymptotic slopes that the two limits \eqref{eqn:impulse_rmsdJR}--\eqref{eqn:impulse_rmsratio} and \eqref{eqn:impulse_rmsdJR_cold}--\eqref{eqn:impulse_rmsratio_cold} predict for each panel.}
    \label{fig:clouds}
\end{figure}

In Figure~\ref{fig:clouds} we show the results of three simulations with the compact clouds as perturbers, for three choices of the velocity dispersion $\sigma_\mathrm{p}$. For illustrative purposes we set the perturber mass density far above the Galactic value for molecular gas ($\rho_\mathrm{p} = 1.3\,M_\odot\,\mathrm{pc}^{-3}$). With dotted grey lines we show the asymptotic slopes that the two limits \eqref{eqn:impulse_rmsdJR}--\eqref{eqn:impulse_rmsratio} and \eqref{eqn:impulse_rmsdJR_cold}--\eqref{eqn:impulse_rmsratio_cold} predict for each panel. We see the expected asymptotic laws emerging at late times: for instance in panel (a), between $2$\,Gyr and the end of the runs we measure rms\,$\delta J_R \propto t^{0.92}$ for the hottest bath (black line) and rms\,$\delta J_R \propto t^{0.63}$ for the coldest, against the $t^{1}$ and $t^{2/3}$ of \eqref{eqn:impulse_rmsdJR} and \eqref{eqn:impulse_rmsdJR_cold}. In panel (a) we also see that at early times every curve is shallower than its asymptotic law. The curves are shallower because the stars start with a velocity dispersion of $8\,\mathrm{km\,s^{-1}}$, and the asymptotic laws hold only once the perturbers have heated the stars to dispersions well above $8\,\mathrm{km\,s^{-1}}$ (\S\ref{sec:diffusion_approximation}). As a sanity check, with dashed lines in Figure~\ref{fig:clouds} we show the result of integrating the action-space diffusion equation~\eqref{eqn:diffusion_general} from the same initial distribution of stars. We calculated the diffusion tensor from the Chandrasekhar coefficient \eqref{eqn:chandrasekhar_second_moment}, using the Maxwellian average \eqref{eqn:inverse_V} and the associated split of the kicks between the directions along and transverse to $\bm{v}_\mathrm{rel}$, and we averaged the tensor over epicyclic phase. The agreement between dashed and solid lines is very good.

\begin{figure}
    \centering
    \includegraphics[width=0.95\columnwidth]{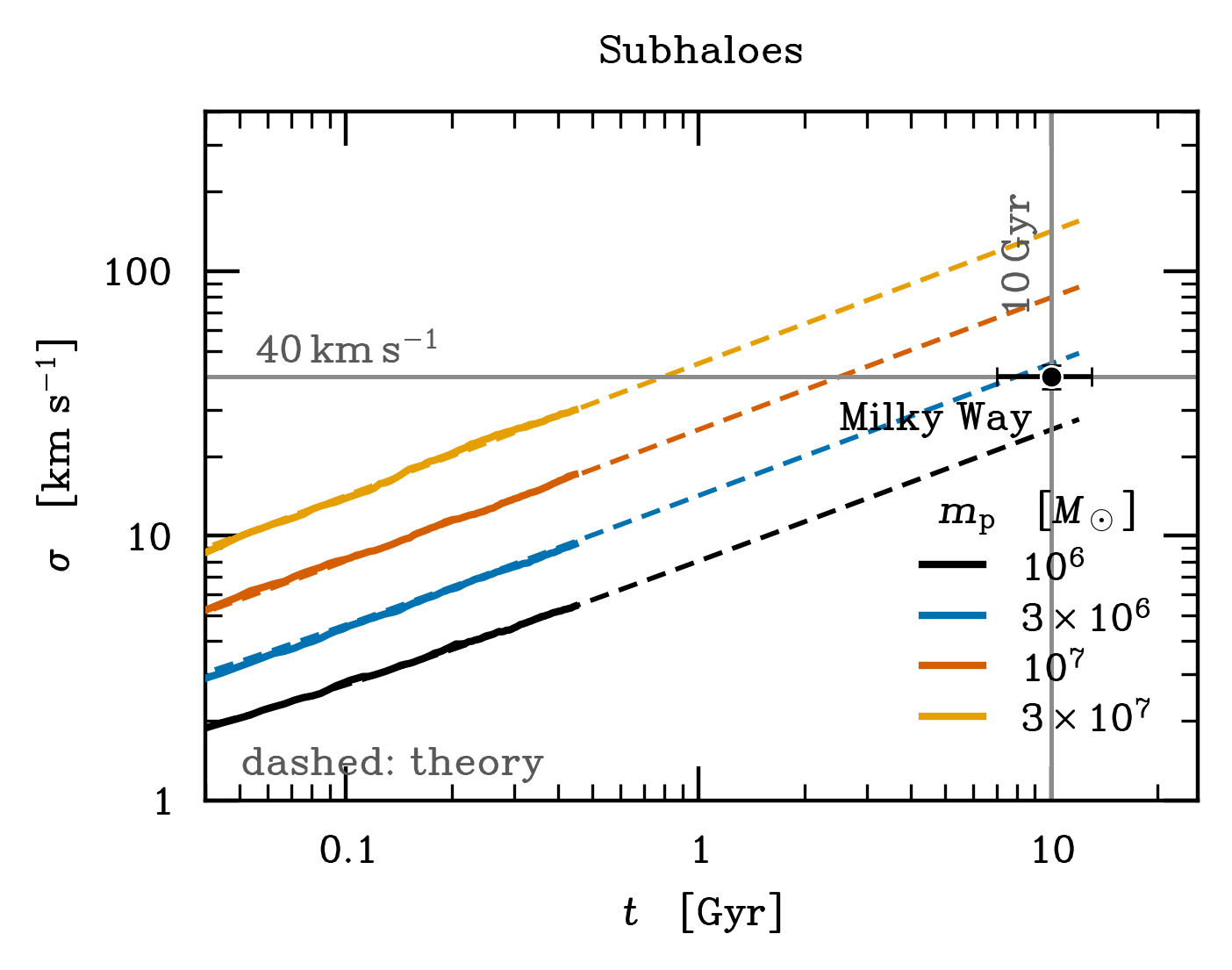}
    \caption{Radial heating of a shearing sheet by discrete perturbers. The perturbers are Plummer spheres of mass $m_\mathrm{p}$ (legend) and scale radius $50$\,pc, drawn from a Maxwellian of dispersion $\sigma_\mathrm{halo} = 150\,\mathrm{km\,s^{-1}}$, with their force truncated beyond $1$\,kpc. Every run has the dark matter density of the Solar neighbourhood, $\rho_\mathrm{p} = 0.01\,M_\odot\,\mathrm{pc}^{-3}$. Solid lines are the measured $\sigma(t)$ and dashed lines the prediction \eqref{eqn:impulsive_scalings_c} with \eqref{eqn:D_phiphi_subhalo}, continued to $12$\,Gyr. Grey lines mark $\sigma = 40\,\mathrm{km\,s^{-1}}$ and $t = 10$\,Gyr, and the black point where they cross has the error bars of \S\ref{sec:appyling_theory} ($30$ per cent in age, $10$ per cent in $\sigma$). In the numerical simulations the scale radius and the force truncation of the perturbers fix $\ln\Lambda = 2.01$ \eqref{eqn:app_lnLambda}; we have scaled every curve to the Galactic value $\ln\Lambda = 5$, using the fact that $\sigma^2$ is linear in $\ln\Lambda$.}
    \label{fig:subhalo}
\end{figure}

\textit{Application to the Milky Way}.
Following \citet{lacey1985massive}, we can use our results to ask how granular the dark matter halo is allowed to be. In Figure~\ref{fig:subhalo} we rerun the subhalo example with fixed $\rho_\mathrm{p} = 0.01\,M_\odot\,\mathrm{pc}^{-3}$ (that is, the perturbers make up the whole of the local dark matter density; \citealt{mcmillan2017mass}) and vary the choice of $m_\mathrm{p}$. The measured heating histories are shown against the prediction \eqref{eqn:impulsive_scalings_c} evaluated with \eqref{eqn:D_phiphi_subhalo}, and we mark the velocity dispersion of old thin-disc stars today with a grey horizontal line. From the Figure, we can read off the constraint $m_\mathrm{p} \lesssim {2.5}\times 10^{6}\,M_\odot$, or equivalently $\rho_\mathrm{p}m_\mathrm{p} \lesssim {2.5}\times10^{13}\,M_\odot^2\,\mathrm{kpc}^{-3}$, very close to what was originally found by \citet{lacey1985massive}. This can again be strengthened if we also use the ratio \eqref{eqn:impulsive_ratio_general}; since impulsive heating can only account for a fraction $0.10/0.22 \simeq 0.45$ of the total, and $\mathrm{rms}\,\delta J_R \propto \sigma^2 \propto m_\mathrm{p}$, the bound on $m_\mathrm{p}$ tightens by that same fraction, so that
\begin{align}
    m_\mathrm{p} \lesssim{}& {1.1}\times 10^{6}\,M_\odot\,\bigg(\frac{\sigma_\mathrm{p}}{150\,\mathrm{km\,s^{-1}}}\bigg) \nn \\
    &\times\bigg(\frac{\rho_\mathrm{p}}{0.01\,M_\odot\,\mathrm{pc^{-3}}}\bigg)^{-1}\bigg(\frac{\ln\Lambda}{5}\bigg)^{-1} .
    \label{eqn:subhalo_mass_bound_tightened}
\end{align}
This bound is still far above other modern constraints (e.g., \citealt{brandt2016constraints}); nonetheless, with the present formalism we have recovered and strengthened a classic result.

Before we leave the impulsive examples behind, we mention that the results of the last two subsections also apply to transport driven by noise in numerical simulations. For instance, an $N$-body disc or halo always carries far more discreteness noise than does a real disc or halo. In the most naive approximation, halo particles are a Poisson field ($p=-4$) streaming past the disc at halo speeds, so \eqref{eqn:D_phiphi_subhalo} applies to them with $m_\mathrm{p}$ the particle mass; \citet{Ludlow2021-wk} have shown that the resulting spurious heating is large enough to inflate the sizes and thicknesses of discs in current cosmological simulations. Discreteness noise will also cause spurious radial transport, which may be significant even if this noise is not the main source of gravitational fluctuations in the simulation (e.g., \citealt{hamilton2023galactic}). Note that softening does little to reduce this spurious transport. Softening removes only the smallest-scale fluctuations, so for $p=-4$ the softening length enters the transport only logarithmically.\footnote{Softening \textit{does} help with spurious \textit{vertical} heating, but for a different reason. Once the softening length exceeds the disc's scale height, a perturber's force no longer varies across the thickness of the disc, and the vertical heating is suppressed outright rather than logarithmically. In cosmological simulations, the softening length is routinely comparable to a thin disc's scale height, whereas it is always far smaller than the radial scales that matter here.} In fact, the true numerical noise distribution is likely steeper than this naive expectation of $p=-4$, because self-gravity will tend to amplify the larger-scale fluctuations, and the steeper the spectrum, the worse will softening be at suppressing numerical noise \citep{Weinberg2001-ok}.

\section{The quasilinear regime}
\label{sec:Quasilinear_Regime}

Next, we consider transport in the quasilinear regime \eqref{eqn:quasilinear_def}. The interactions in this regime are much more complex than mere velocity kicks, but torques can still be calculated \textit{as if} stars moved along their original, unperturbed orbits: $\bJ(t) = \bJ(0)$ and $\btheta(t) = \btheta(0) + \bOm(\bJ) t$; this is the sense in which the theory is `linear' (\S\ref{sec:demonstration}).\footnote{The `{quasi}' part refers to the fact that transport always involves second moments, which are strictly not linear, but we calculate them by multiplying two linear things together.}

To calculate the moments of the transition density $W(\Delta \bJ \vert \bJ)$ in this regime, we begin by considering a star's equation of motion $\dot{\bJ} = -\p \delta\phi/\p\btheta$. Expanding the potential fluctuation $\delta\phi$ as a Fourier series in angles and integrating over a time $\Delta t$ we get
\begin{equation}
    \Delta J_i = -i\sum_{\bn} n_i \,\me^{i\bn\cdot\btheta(0)}
    \int_0^{\Delta t}\!\!\md t\; \delta\phi_{\bn}(\bJ,t)\,
    \me^{i\bn\cdot\bOm t}.
    \label{eqn:QL_kick}
\end{equation}
It follows that
\begin{align}
    \langle \Delta J_i \Delta J_j\rangle_\mathrm{ens} &= \sum_{\bn} n_i n_j \,\bigg\langle \bigg\vert \int_0^{\Delta t}\!\!\md t\; \delta\phi_{\bn}(\bJ,t)\,\me^{i\bn\cdot\bOm t} \bigg\vert^{2}\bigg\rangle_\mathrm{ens} \nn \\
    & = \sum_{\bn} n_i n_j \int_{-\Delta t}^{\Delta t}\!\md s\; (\Delta t - \vert s\vert)\, C_{\bn}(s)\, \me^{i\bn\cdot\bOm s},
   \label{eqn:QL_double_integral}
\end{align}
where $C_{\bn}(s) \equiv \langle [\delta\phi_{\bn}(\bJ,t)]^*\,\delta\phi_{\bn}(\bJ,t-s)\rangle_\mathrm{ens}$ is the temporal correlation function of the action-space components of the fluctuations, and we used the stationarity property (Assumption 2 of \S\ref{sec:assumptions}). We know $C_{\bn}(s)$ decays on the coherence time $t_\mathrm{coh}$, so for $\Delta t \gg t_\mathrm{coh}$ the factor $\vert s\vert$ is negligible compared to $\Delta t$ and the integration limits may be replaced with $\pm \infty$.  What is left is $\Delta t$ times the Fourier transform of $C_{\bn}$ evaluated at the single frequency $\bn\cdot\bOm$, which is exactly the Wiener--Khinchin theorem (see, e.g., \S 6.1 of \citet{Van_Kampen1992-hq}). Physically, this result is telling us that a star absorbs power only at the frequencies that its own orbit can supply. Dividing by $\Delta t$ and using the definition \eqref{eqn:diffusion_tensor} we obtain \citep{Binney1988-zy,Carlberg1985-gf,Fouvry2018-gi,hamilton2024kinetic}:
\begin{equation}
    D_{ij} = \sum_{{\bn}} n_i n_j \, \widehat{c}_{\bn}(\bJ,\bn\cdot\bOm),
    \label{eqn:quasilinear_diffusion_tensor}
\end{equation}
where
\begin{equation}
    \widehat{c}_{\bn}(\bJ, \omega) \equiv \int_{-\infty}^\infty\md s \, \me^{i\omega s} \,{\langle [\delta \phi_{{\bn}}(\bJ, t)]^* \delta \phi_{{\bn}}(\bJ,t-s)\rangle}_\mathrm{ens}
    \label{eqn:power_spectrum}
\end{equation}
is the power spectrum of the potential coefficients.

The higher moments of $\Delta \bJ$ do not vanish identically here as they did in the impulsive limit (\S\ref{sec:White_Noise_Regime}), because we cannot take $\Delta t \to 0$ (since it must be larger than $t_\mathrm{coh}$, which is finite). However, the contribution of these higher moments to the Kramers--Moyal series \eqref{eqn:kramers_moyal} is small, because the fluctuations are weak. A star's actions change by much less than $\mathcal{J}_P$ over a coherence time, so we can choose a window $\Delta t \gg t_\mathrm{coh}$ for which the parameter $\beta$ of \eqref{eqn:KM_epsilon} is still small, and hence  employ the diffusion equation~\eqref{eqn:diffusion_general}, with the coefficients \eqref{eqn:quasilinear_diffusion_tensor}.\footnote{For a population born at a single action, $\mathcal{J}_P$ is the width of the Green function, which after $N \simeq t/t_\mathrm{coh}$ statistically independent kicks is $\sqrt{N}$ times the size of one kick, so $\beta$ is of order $N^{-1/2}$. For instance, the ISM of \S\ref{sec:ism} has $t_\mathrm{coh} \simeq 70\,$Myr, so stars of age $6\,$Gyr have received $N \simeq 86$ kicks and $\beta \simeq 0.11$. A window $\Delta t \gg t_\mathrm{coh}$ also contains many statistically independent kicks, so by the central limit theorem the transition density $W$ is close to a Gaussian, though not exactly one. Note that the diffusion equation does not \textit{rely} on $W$ being Gaussian;  in \S\ref{sec:Nonlinear_Regime} we meet a $W$ that is never Gaussian, and the transport there is still diffusive once $\beta$ is small.} To calculate these coefficients it is useful to expand potential fluctuations as we did in \citetalias{GK2}:
\begin{equation}
    \delta \phi(\br, t) = \sum_{\ell q} B^{\ell q}(t)\, u^q(R)\,\me^{i\ell\varphi},
    \label{eqn:QL_basis_expansion}
\end{equation}
where the $u^q(R)$ are radial (and generally complex) basis functions, and $B^{\ell q}$ are real coefficients. Equation \eqref{eqn:power_spectrum} then becomes
\begin{align}
    \widehat{c}_{\bn}(\bJ, \omega) = \sum_\ell \delta_{n_\varphi}^\ell\, \widehat{c}^\ell_{n_R}(\bJ, \omega),
    \label{eqn:power_spectrum_n}
\end{align}
where
\begin{equation}
    \widehat{c}^\ell_{n_R}(\bJ, \omega) \equiv \sum_{qq'}
    \widehat{c}^{\ell qq'}(\omega) [u^q_{\ell n_R}(\bJ)]^* u^{q'}_{\ell n_R}(\bJ),
    \label{eqn:power_spectrum_q}
\end{equation}
and
\begin{equation}
    \widehat{c}^{\ell qq'}(\omega) \equiv \int_{-\infty}^\infty
    \md s \, \me^{i\omega s} \langle [B^{\ell q}(t)]^* B^{\ell q'}(t-s) \rangle_\mathrm{ens}.
    \label{eqn:power_spectrum_qqprime}
\end{equation}

In summary, quasilinear transport is approximately diffusive, and knowing the associated diffusion tensor $D_{ij}$ amounts to knowing the power spectrum of potential coefficients \eqref{eqn:power_spectrum_qqprime} and then summing over all relevant basis functions $\ell$, $q$, $q'$. In general this is a difficult problem that must be attacked numerically (e.g., \citealt{Weinberg2001-ok,fouvry2015secular,Dootson2022-cu,petersen2024predicting}). However, further analytic progress can be made if we restrict ourselves to fluctuations in either the long or short wavelength regime, which we do in \S\ref{sec:QL_Stochastic_Long_Int} and \S\ref{sec:QL_Stochastic_Short_Int} respectively. In \S\ref{sec:ism}, we apply the short wavelength results to transport driven by the ISM.

\subsection{Long wavelength fluctuations}
\label{sec:QL_Stochastic_Long_Int}

At long wavelengths $ka \ll 1$, the star's epicycle is small compared with a wavecrest, and only the $n_R=0,\pm 1$ components of the potential fluctuations it feels are non-negligible \citepalias{hamilton2026galactokinetics}. Using equation~(C9) of \citetalias{GK2}, we can simplify \eqref{eqn:power_spectrum_q} to
\begin{align}
    \widehat{c}^\ell_{n_R}(\bJ, \omega) & \simeq \sum_{qq'} \widehat{c}^{\ell qq'}(\omega) [u^q(R_\mathrm{g})]^* u^{q'}(R_\mathrm{g}) \nn \\
    & \times \Big[\delta_{n_R}^0 + \xi_+^{\ell qq'}(\bJ)\, \delta_{n_R}^1 + \xi_-^{\ell qq'}(\bJ)\, \delta_{n_R}^{-1}\Big],
\end{align}
where the epicyclic weights $\xi^{\ell qq'}_{\pm}(\bJ)\propto J_R$ are defined in equation~(C11) of \citetalias{GK2}. Substituting into \eqref{eqn:power_spectrum_n} and then into \eqref{eqn:quasilinear_diffusion_tensor}, we obtain the diffusion tensor
\begin{equation}
    D_{ij} \simeq \frac{1}{2}  \sum_{\ell qq'}  [u^q(R_\mathrm{g})]^* u^{q'}(R_\mathrm{g})\, T_{ij}^{\ell qq'}(\bJ),
    \label{eqn:QL_D_long}
\end{equation}
whose components are
\begin{align}
    T^{\ell qq'}_{\varphi\varphi}(\bJ) &\equiv \ell^2\Big[ \widehat{c}^{\ell qq'}(\ell\Omega_\varphi)
          \nn \\
    &
     \,\,\,\,\,\,\,\, + \xi_+^{\ell q q'} \widehat{c}^{\ell qq'}(\ell\Omega_\varphi + \Omega_R)
 + \xi_-^{\ell q q'} \widehat{c}^{\ell qq'}(\ell\Omega_\varphi - \Omega_R)   \Big],
    \label{eqn:QL_tensor_long_phiphi}
    \\
    T^{\ell qq'}_{\varphi R}(\bJ) &\equiv \ell\Big[ \xi_+^{\ell q q'} \widehat{c}^{\ell qq'}(\ell\Omega_\varphi + \Omega_R) - \xi_-^{\ell q q'} \widehat{c}^{\ell qq'}(\ell\Omega_\varphi - \Omega_R)   \Big],
    \label{eqn:QL_tensor_long_phiR}
    \\
    T^{\ell qq'}_{RR}(\bJ) &\equiv \xi_+^{\ell q q'} \widehat{c}^{\ell qq'}(\ell\Omega_\varphi + \Omega_R)+ \xi_-^{\ell q q'} \widehat{c}^{\ell qq'}(\ell\Omega_\varphi - \Omega_R),
    \label{eqn:QL_tensor_long_RR}
\end{align}
where $T^{\ell qq'}_{R\varphi} = T^{\ell qq'}_{\varphi R}$.

The components \eqref{eqn:QL_tensor_long_phiphi}--\eqref{eqn:QL_tensor_long_RR} look complicated, but have simple physical content. The frequency arguments of the $\widehat{c}$ functions show that there are three resonances at play: corotation (CR; $\omega=\ell\Omega_\varphi$) and the inner/outer Lindblad resonances (ILR/OLR; $\omega=\ell\Omega_\varphi\pm \Omega_R$). All three of these contribute to radial migration, via $T_{\varphi\varphi}$ \eqref{eqn:QL_tensor_long_phiphi}, although the ILR/OLR contributions are often small. Only Lindblad resonances contribute to radial heating, via $T_{RR}$ \eqref{eqn:QL_tensor_long_RR}. Roughly speaking, heating and migration are correlated (i.e., we get a non-zero $T_{\varphi R}$ from \eqref{eqn:QL_tensor_long_phiR}) only to the extent that there is different power at ILR versus OLR (so the two terms in the square bracket don't cancel).

The frequencies $\Omega_\varphi$ and $\Omega_R$ here generally do have a non-negligible dependence on $J_R$ (\citealt{dehnen1999improving}; this was why we called our orbital approximation `nearly-epicyclic' above equation \eqref{eqn:epsilon_def}). To leading order, for instance, $\Omega_\varphi - \Omega = (\md \kappa/ \md J_\varphi)J_R$. This dependence on $J_R$ is often important because it can act to detune resonances, making transport weaker for hotter populations than cooler ones (\citetalias{hamilton2026galactokinetics} and \citetalias{GK2}). However, it can often be ignored in an approximate treatment, especially for a sufficiently short-lived interaction, and is zero by construction when we perform calculations in a local shearing sheet. In such cases the matrix $T^{\ell q q'}$ then depends on $J_R$ only through the factors $\xi_\pm^{\ell q q'}$, which are proportional to $J_R$. It follows that $D_{\varphi\varphi}$ is independent of $J_R$ to lowest order in $\epsilon$ (equation~\eqref{eqn:Dphiphi_power} with $\alpha_\varphi=0$), while $D_{RR}\propto J_R$ (equation~\eqref{eqn:DRR_power} with $\alpha_R=1$). Using the formulae of \S\ref{sec:diffusion_approximation}, we then find that long wavelength quasilinear fluctuations drive the transport with the following scalings:
\begin{align}
    \mathrm{rms}\,\delta J_R &\propto t, \label{eqn:QL_long_rmsdJR}\\
    \sigma &\propto t^{1/2},  \\
    \mathrm{rms}\,\delta J_\varphi &\propto t^{1/2}, \label{eqn:QL_long_rmsdJphi}\\
    \mathrm{rms}\,\delta J_R / \mathrm{rms}\,\delta J_\varphi &\propto t^{1/2}.
\end{align}
These are the same scalings as in the impulsive regime when the perturbers move much faster than the stars (equations~\eqref{eqn:impulse_rmsdJR}--\eqref{eqn:impulse_rmsratio}). The scalings are the same because the indices $\alpha_R = 1$ and $\alpha_\varphi = 0$ do not depend on the nature of the fluctuations; they depend only on how the two actions couple to a fluctuation that is smooth on the scale of an epicycle (or whatever fraction of an epicycle a star can cross on the coherence timescale). Under these smooth kicks, angular momentum always responds at leading order as $\Delta J_\varphi \simeq R_\mathrm{g}\Delta v_\varphi$, with no reference to $J_R$, so $D_{\varphi\varphi}$ carries no factor of $J_R$. Radial action responds as $\Delta J_R \sim a \times (\text{force})$, so $D_{RR}$ carries $a^2 \propto J_R$.  Whether the force is delivered in one impulse or accumulated along an orbit affects only the prefactor, which contains all the physics of the fluctuation. The two power-law indices are the same in both cases. However, these indices \textit{do} change if the fluctuations do vary substantially on the epicycle
scale, which is what we turn to next.

\subsection{Short wavelength fluctuations}
\label{sec:QL_Stochastic_Short_Int}

In the short-wavelength regime $ka\gg 1$, the epicyclic ellipse spans many wavecrests, so the torque a star feels can alternate several times within a fraction of a radial period. The power in $\delta \phi_{\bn}$ in this regime is now shared among $\sim k a \gg 1$ wavenumbers $n_R$, rather than just $n_R = 0, \pm 1$ as in the long wavelength regime.

We write the fluctuation locally as a superposition of plane waves $\propto\me^{i\bk\cdot\br}$, which means taking the radial basis functions of \eqref{eqn:QL_basis_expansion} to be sinusoids of slowly varying amplitude, $u^q(R) = u(k_R)\me^{ik_R R}$. A basis element is then labelled by its radial wavenumber rather than by $q$, and the expansion reads
\begin{align}
    \delta\phi(\br,t) = \sum_\ell \frac{L}{2\pi}\int\md k_R\; B^\ell(k_R,t)\, u(k_R)\,\me^{i(\ell\varphi + k_R R)} ,
    \label{eqn:QL_short_expansion}
\end{align}
with $u(k_R)$ generally complex and $L$ a reference length much larger than $\vert k_R\vert^{-1}$; the wavevector of such an element is $\bk = (\ell/R_\mathrm{g}, k_R)$. Note that nothing here assumes the fluctuations are tightly wound. We then simplify \eqref{eqn:power_spectrum_q} using equation~(C15) of \citetalias{GK2}. Plugging the result into \eqref{eqn:power_spectrum_n}, then plugging that into \eqref{eqn:quasilinear_diffusion_tensor}, we shortly arrive at
\begin{equation}
    D_{ij}(\bJ) \simeq \frac{1}{2}\sum_{\ell}\int \md k_R \int\md k_R' [u(k_R)]^* u(k_R') \, T^\ell,
    \label{eqn:QL_tensor_short}
\end{equation}
where
\begin{align}
    &T^\ell(k_R,k_R',\bJ) \equiv \me^{-i(k_R-k_R')R_\mathrm{g}}\sum_{n_R}
        \begin{pmatrix}
            \ell^2 & \ell n_R \\ \ell n_R & n_R^2
        \end{pmatrix}
    \me^{-in_R\theta_0} \nn \\
    & \quad\quad \times   J_{n_R}(Ka_R)\,J_{n_R}(K'a_R) \, \widehat{c}^\ell(k_R,k_R',\ell\Omega_{\varphi} + n_R\kappa),
    \label{eqn:QL_tensor_short_auxiliary}
\end{align}
and $K^2=k_R^2 + \gamma^2 \ell^2/R_\mathrm{g}^2$, while $\theta_0 \equiv \theta(k_R, k_R',0)$ is defined in equation~(C21) of \citetalias{GK2}. In general, fluctuations with different wavenumbers $k_R$ and $k_R'$ are correlated (for instance, if they arise from shearing waves), but we still expect most power to be concentrated along the diagonal $\vert k_R \vert  \simeq \vert k_R' \vert$.

Suppose the power spectrum $\widehat{c}^\ell(k_R, k_R', \omega)$ is dominated by fairly small frequencies $\vert \omega\vert \lesssim \Omega$. In that case, only small values of $\vert \ell \vert, \vert n_R \vert \sim 1$ tend to lead to significant values of $T^\ell$ (equation~\eqref{eqn:QL_tensor_short_auxiliary}). The physical content of this result is that a star can only exchange energy and angular momentum with a fluctuation at the frequencies its own orbit supplies, which are $\ell\Omega_\varphi + n_R\kappa$. Then since $Ka_R \gg 1$ at short wavelengths, we can employ the large-argument expansion of the Bessel function,
\begin{equation}
    J_{n_R}(Ka_R) \simeq \sqrt\frac{2}{\pi Ka_R}  \cos\left( Ka_R - \frac{n_R\pi}{2}-\frac{\pi}{4}\right),
    \label{eqn:bessel_large_argument}
\end{equation}
valid for $Ka_R \gg \vert n_R\vert$, to show that $T^\ell \propto a_R^{-1} \propto J_R^{-1/2}$ for all relevant $\ell$. It is then easy to read off the $J_R$ dependence of the diffusion coefficients from \eqref{eqn:QL_tensor_short}: we find $D_{\varphi\varphi} \propto D_{RR} \propto J_R^{-1/2}$, i.e., we have \eqref{eqn:DRR_power} with $\alpha_R = -1/2$ and \eqref{eqn:Dphiphi_power} with $\alpha_\varphi = -1/2$. Following \S\ref{sec:diffusion_approximation}, these power laws lead to the scalings
\begin{align}
    \mathrm{rms}\,\delta J_R & \propto t^{2/5}, \\
    {\sigma} & \propto t^{1/5}, \label{eqn:QL_heating_short}\\
    \mathrm{rms}\,\delta J_\varphi & \propto t^{2/5},
\end{align}
which tell us that heating is drastically suppressed by moving to short wavelengths (cf.\ \eqref{eqn:QL_long_rmsdJR}), while migration is only weakly suppressed (cf.\ \eqref{eqn:QL_long_rmsdJphi}). Moreover, equation~\eqref{eqn:heating_migration_ratio_approximate_n1} returns the remarkable result that the heating to migration ratio is a constant:
\begin{equation}
    \label{eq:heating_migration_ratio_short}
    \frac{\mathrm{rms} \,\delta J_R}{\mathrm{rms} \,\delta J_\varphi} = \left(\frac{d_{RR}}{2d_{\varphi\varphi}}\right)^{1/2} = \left(\frac{D_{RR}}{2D_{\varphi\varphi}}\right)^{1/2} \sim \frac{\vert n_R \vert}{\sqrt{2}\,m},
\end{equation}
where in the final estimate we assumed the dominant fluctuations have azimuthal wavenumbers $\vert n_\varphi \vert \sim m$, and $\vert n_R \vert$ stands for the typical radial harmonic among those that carry the power, which is $\mathcal{O}(1)$ as argued above. It follows that larger-$m$ structures lead to lower heating-to-migration ratios, i.e., \textit{cooler} transport, \textit{provided} their power is concentrated at orbital frequencies and below. We will see this explicitly in \S\ref{sec:ism}.

On the other hand, consider the limit in which the spectrum $\widehat{c}^\ell(k_R, k_R', \omega)$ is flat (i.e., white noise) across some range of frequencies $\vert \omega\vert < \omega_\mathrm{cut}$ and is zero outside of this range. We anticipated at the end of \S\mbox{\ref{sec:demonstration}} that we should recover the results of the impulsive regime in this limit for sufficiently large $\omega_\mathrm{cut}$. To see that this is true, let us assume different wavenumbers are uncorrelated, $\widehat{c}^\ell(k_R,k_R',\omega) = \delta(k_R - k_R')\,\widehat{c}^\ell(k_R,\omega)$. Then $K' = K$ and $\theta_0 = 0$, and \eqref{eqn:QL_tensor_short} collapses to
\begin{align}
    D_{ij} \simeq \frac{1}{2}\sum_\ell\int\md k_R\,\vert u(k_R)\vert^2 \sum_{n_R} n_i n_j\, J_{n_R}^2(Ka_R) \nn\\
    \qquad\qquad\times\,\widehat{c}^\ell(k_R,\ell\Omega_\varphi + n_R\kappa) .
    \label{eqn:QL_short_diagonal}
\end{align}
Next, note that a flat $\widehat{c}^\ell$ does not vary when we change $n_R$, i.e., over frequency intervals of size $\kappa$. Intuitively, the harmonics $\ell\Omega_\varphi + n_R\kappa$ encode Doppler shifts: a star whose epicyclic velocity is $\bm{v}_\mathrm{epi}$ sees a wave of wavevector $\bk = (\ell/R_\mathrm{g}, k_R)$ at the frequency $\omega_\mathrm{D} \equiv \bk\cdot\bm{v}_\mathrm{epi} = -Ka_R\kappa\sin[\theta_R+\arctan(\gamma k_\varphi/k_R)]$. Using Graf's addition theorem (equation~(C17) of \citetalias{GK2}), we can then turn sums over $n_R$ into averages over radial angle:
\begin{equation}
    \sum_{n_R} n_R^p\,J_{n_R}^2(Ka_R)\,g(n_R\kappa) \simeq \Big\langle \Big(\frac{\omega_\mathrm{D}}{\kappa}\Big)^{p} g(\omega_\mathrm{D})\Big\rangle_{\theta_R},
    \label{eqn:graf_average}
\end{equation}
for $p = 0$, $1$, $2$ and any function $g$ that is smooth on the scale $\kappa$. Since $\ell\Omega_\varphi = \bk\cdot\bm{v}_\mathrm{g}$, with $\bm{v}_\mathrm{g}$ the guiding-centre velocity, the spectrum is then sampled at $\bk\cdot\bm{v}$, the Doppler frequency of the star's full velocity $\bm{v} = \bm{v}_\mathrm{g} + \bm{v}_\mathrm{epi}$. Thus, we can evaluate the sum in equation~\eqref{eqn:QL_short_diagonal} to find
\begin{equation}
    D_{ij} \simeq \Big\langle \int\md\bk\; n_i n_j\, S(\bk,\bk\cdot\bm{v}) \Big\rangle_{\theta_R},\qquad \bn = \Big(\ell,\, \frac{\bk\cdot\bm{v}_\mathrm{epi}}{\kappa}\Big),
    \label{eqn:QL_doppler}
\end{equation}
where we have written $\sum_\ell = R_\mathrm{g}\int\md k_\varphi$ and identified the spatio-temporal power spectrum of $\delta\phi$ as $S(\bk,\omega) \equiv (1/2)R_\mathrm{g}\vert u(k_R)\vert^2\,\widehat{c}^\ell(k_R,\omega)$. Note that this is exactly the impulsive tensor of \S\ref{sec:impulsive_coefficients}. A star moving at velocity $\bm{v}$ through the field receives velocity kicks whose correlation is, by the same Wiener--Khinchin step as \eqref{eqn:QL_double_integral}, the spectrum sampled at the Doppler frequency,
\begin{align}
    \frac{\langle \Delta v_i \Delta v_j\rangle_\mathrm{ens}}{\Delta t}
    = \int \md \bk \; k_i k_j \, S(\bk,\, \bk\cdot \bm{v}) .
    \label{eqn:impulsive_doppler}
\end{align}
Which of the two impulsive laws follows then depends on how fast the fluctuations evolve compared with the stars. If $S$ is flat across the whole band of Doppler frequencies $\vert\omega\vert \lesssim kv$, then the right-hand side of \eqref{eqn:impulsive_doppler} does not depend on $\bm{v}$. The perturbers then kick every star at the same rate, and we recover $(\alpha_\varphi,\alpha_R) = (0,1)$ and $\sigma\propto t^{1/2}$. These are the scalings \eqref{eqn:impulse_rmsdJR}--\eqref{eqn:impulse_rmsratio} that we found in \S\ref{sec:impulsive_coefficients} for perturbers that move much faster than the stars. If instead the power is confined to $\vert\omega\vert \lesssim k\sigma_\mathrm{p} \ll kv$, as for perturbers much slower than the stars, then only wavevectors nearly perpendicular to $\bm{v}$ contribute. These wavevectors are a fraction $\sim\sigma_\mathrm{p}/v$ of the total, and each has a spectral density $\sim 1/(k\sigma_\mathrm{p})$. The kick rate therefore falls as $1/(kv) \propto J_R^{-1/2}$, and we recover $(\alpha_\varphi,\alpha_R) = (-1/2, 1/2)$ and $\sigma \propto t^{1/3}$.\footnote{This cold limit holds only if the perturbers cross a wavelength within an epicyclic period, $k\sigma_\mathrm{p}\gtrsim\kappa$. A potential that does not change in the frame of a star's guiding centre conserves the Jacobi integral of the star in that frame, and so barely heats the star over many orbits. The coldest perturbers of Figure~\ref{fig:clouds} ($k\sigma_\mathrm{p}\simeq 1.6\kappa$) are close to this limit (\S\ref{sec:dm-substructures}).}

\subsection{Interstellar medium}
\label{sec:ism}

\textit{Characterizing the fluctuations.}
The ISM is a multi-scale medium with structure governed by a complex interplay between gravity, magnetohydrodynamic turbulence, and stellar feedback processes, which is not well-described as a collection of spherical clouds as was assumed by \citet{spitzer1953}. However, the spatiotemporal power spectrum of local ISM potential fluctuations has been extracted from the TIGRESS-NCR \citep{Kim2023} suite of high-resolution magnetohydrodynamical shearing-box simulations by \citet{modak2025characterizing}, and radial transport through these fluctuations was analysed by the same authors in \citet{modak2026interstellar}. The details need not concern us here; for our purposes all we need to know is that this spectrum is, very roughly, isotropic in space with index $p\simeq -4.3$ (see equation \eqref{eqn:GRF_Power_Spectrum}) from wavelengths of $\sim 600$\,pc down to the $\sim$ few pc resolution scale of the simulations. At wavelengths above $600$\,pc the spectrum flattens considerably (towards an index much shallower than $-4$). The characteristic scale of $600\,$pc is believed to be the maximum scale over which supernova feedback events are correlated. The same flattening scale appears in larger TIGRESS-NCR boxes, so it reflects the correlation length of the feedback rather than the size of the box (E. C. Ostriker \& C.-G. Kim, private communication).

Thus, following the intuition we gained in \S\ref{sec:white_noise_examples}---especially equation~\eqref{eqn:D_phiphi_k} and Figure~\ref{fig:scales}---we expect the transport to be dominated by fluctuations with $\lambda_* \simeq 600$\,pc ($k_* = 10.5\,\mathrm{kpc^{-1}}$); this corresponds roughly to an azimuthal harmonic $m \sim k_* R_\mathrm{g}/\sqrt{2} \sim 60$. At these dominant spatial scales, the frequency spectrum measured by \citet{modak2025characterizing} (in the guiding centre frame of the shearing box as it moves around the Galaxy) is nearly flat like white noise at low frequencies, followed by a sharp cutoff at a few $\times \kappa$. The coherence time of the fluctuations at scale $\lambda_*$ is measured to be $t_\mathrm{coh} \simeq 70$\,Myr, and the bulk motion of the gas is roughly corotating with the disc. The fluctuation amplitudes are at most $\sim (6\,\mathrm{km\,s^{-1}})^2$, a dimensionless amplitude $\eta \simeq 1.5\times 10^{-3}$.

\textit{Classifying the regime.}
At the Solar radius, equation~\eqref{eqn:t_k} returns $t_k = \pi/\kappa \simeq 79$\,Myr $\sim t_\mathrm{coh}$ for the coolest orbits (those with $\sigma \lesssim 4\,\mathrm{km\,s^{-1}}$), and $t_k$ becomes significantly shorter than this for warmer orbits (e.g., $t_k = 17$\,Myr $\ll t_\mathrm{coh}$ at $\sigma = 17\,\mathrm{km\,s^{-1}}$). Interestingly, the na\"ive trapping time is also rather short for the strongest ISM fluctuations; equation~\eqref{eqn:t_lib_CR} gives $t_\mathrm{trap} \simeq {69}$\,Myr $\sim t_\mathrm{coh}$. However, that estimate is not self-consistent, because it assumes that each resonance is isolated. In fact there are very many corotating substructures, and their corotation islands (half-width up to $\sqrt{2\eta}\,R \simeq 0.4$\,kpc) are correspondingly densely packed and overlapping. Overlapping resonances make the motion stochastic \citep{Chirikov1979-fj}, destroying trapping (effectively setting $t_\mathrm{trap}\to\infty$). We conclude that ISM-driven transport falls within the quasilinear regime.

\textit{Evaluating the coefficients.}
In principle we could use the measured spatio-temporal power spectrum from \citet{modak2025characterizing} to calculate the diffusion coefficients $D_{ij}$ directly from \eqref{eqn:quasilinear_diffusion_tensor}. However, it is simpler to use the fact that we already know their functional forms. For sufficiently local perturbations as in the shearing box of \citet{modak2026interstellar}, we may ignore background $J_\varphi$ gradients and thus the off diagonal component $D_{\varphi R}$ vanishes by symmetry. The curvature of the orbits makes it nonzero (and negative, at least in the impulsive limit---see equation~\eqref{eqn:D_phiR_exact}), but then it is at most comparable to $D_{RR}$, and it has little effect on the heating and migration of a population that is narrow in $J_\varphi$ (\S\S\ref{sec:radial_heating_theory}--\ref{sec:radial_migration_theory}; see also \citealt{modak2026interstellar}). Meanwhile, the diagonal  coefficients $D_{\varphi\varphi}$ and $D_{RR}$ will take either the long wavelength ($\alpha_\varphi = 0$, $\alpha_R = 1$) or short wavelength ($\alpha_\varphi=\alpha_R = -1/2$) power-law forms depending on whether the stars' velocity dispersion is cold or hot. \citet{modak2026interstellar} actually used their transport results to \textit{measure} the prefactors in front of these scalings directly, by fitting the self-similar solutions \eqref{eqn:rms_deltaJR_approx} and \eqref{eqn:rms_deltaJphi_approx} of each regime to the early and late parts of their simulated curves.

In the Solar neighbourhood, they found
\begin{align}
  D_{\varphi\varphi}^{\odot} &= \begin{cases}
    6900, & J_R < J_\times^\varphi,\\[2pt]
    5900\, J_R^{-1/2}, & J_R > J_\times^\varphi,
  \end{cases}
  \label{eqn:ism_Dpp}
  \\[4pt]
  D_{RR}^{\odot} &= \begin{cases}
    9.3\, J_R, & J_R < J_\times^R,\\[2pt]
    35\, J_R^{-1/2}, & J_R > J_\times^R,
  \end{cases}
  \label{eqn:ism_DRR}
\end{align}
in units of $(\mathrm{kpc\,km\,s^{-1}})^2\,\mathrm{Gyr}^{-1}$ with $J_R$ in $\mathrm{kpc\,km\,s^{-1}}$. The two branches of each coefficient are joined where they cross, at
\begin{equation}
   J_\times^\varphi = 0.73\,\mathrm{kpc\,km\,s^{-1}}, \qquad
   J_\times^R = 2.4\,\mathrm{kpc\,km\,s^{-1}} ,
   \label{eqn:ism_break}
\end{equation}
corresponding, by \eqref{eqn:epicycle}, to $k_* a \simeq 2.0$ and $3.7$ respectively. We will use these measurements for the rest of this subsection.

\textit{Reading off predictions.}
A population that begins at $k_* a \ll 1$ and ends at $k_* a \gg 1$ occupies both quasilinear sub-cases (long and short wavelength) in turn, and so its transport scalings change en route. Substituting into the results of \S\S\ref{sec:QL_Stochastic_Long_Int}--\ref{sec:QL_Stochastic_Short_Int}, and using the fact that the power spectrum is dominated by low frequencies, we predict the following scalings for the long- $\to$ short-wavelength regimes:
\begin{align}
    \mathrm{rms}\,\delta J_R &\propto t \to t^{2/5},
    \label{eqn:ism_scalings_a}
    \\
    \sigma &\propto t^{1/2} \to t^{1/5}
    \\
    \mathrm{rms}\,\delta J_\varphi &\propto t^{1/2} \to t^{2/5},
    \label{eqn:ism_scalings_b}
    \\
    \frac{\mathrm{rms}\,\delta J_R}{\mathrm{rms}\,\delta J_\varphi}
      &\propto t^{1/2} \to \mathrm{constant},
    \label{eqn:ism_scalings_c}
\end{align}
Of course, since we have the explicit diffusion coefficients we can do better than scalings. The coefficients \eqref{eqn:ism_Dpp}--\eqref{eqn:ism_DRR} are broken power laws rather than single ones, so we integrate the one-dimensional diffusion equation~\eqref{eqn:fR_diffusion} for the distribution of radial actions numerically,\footnote{We use finite volumes on a logarithmic grid in $J_R$ and implicit steps in time, as did \citet{wintergranic2026stochastic}, and start at $t = 10^{-5}$\,Gyr from the exact solution \eqref{eqn:fR_selfsimilar} of the long-wavelength branch.} for a population born at $J_R = 0$, and find $\mathrm{rms}\,\delta J_R$ from its second moment \eqref{eqn:rms_deltaJR_cold}. For radial migration we use the fact that the variance of the Green function obeys $\md[\mathrm{rms}\,\delta J_\varphi]^2/\md t = \langle D_{\varphi\varphi}\rangle$ (\S\ref{sec:radial_migration_theory}), so that
\begin{equation}
    \mathrm{rms}\,\delta J_\varphi(t)
    = \left[\int_0^t \md t'\; \big\langle D_{\varphi\varphi}\big\rangle\right]^{1/2},
    \label{eqn:ism_migration_quadrature}
\end{equation}
where the average \eqref{eqn:D_definition} is taken over the evolving distribution of radial actions.

\begin{figure}
    \centering
    \includegraphics[width=\columnwidth]{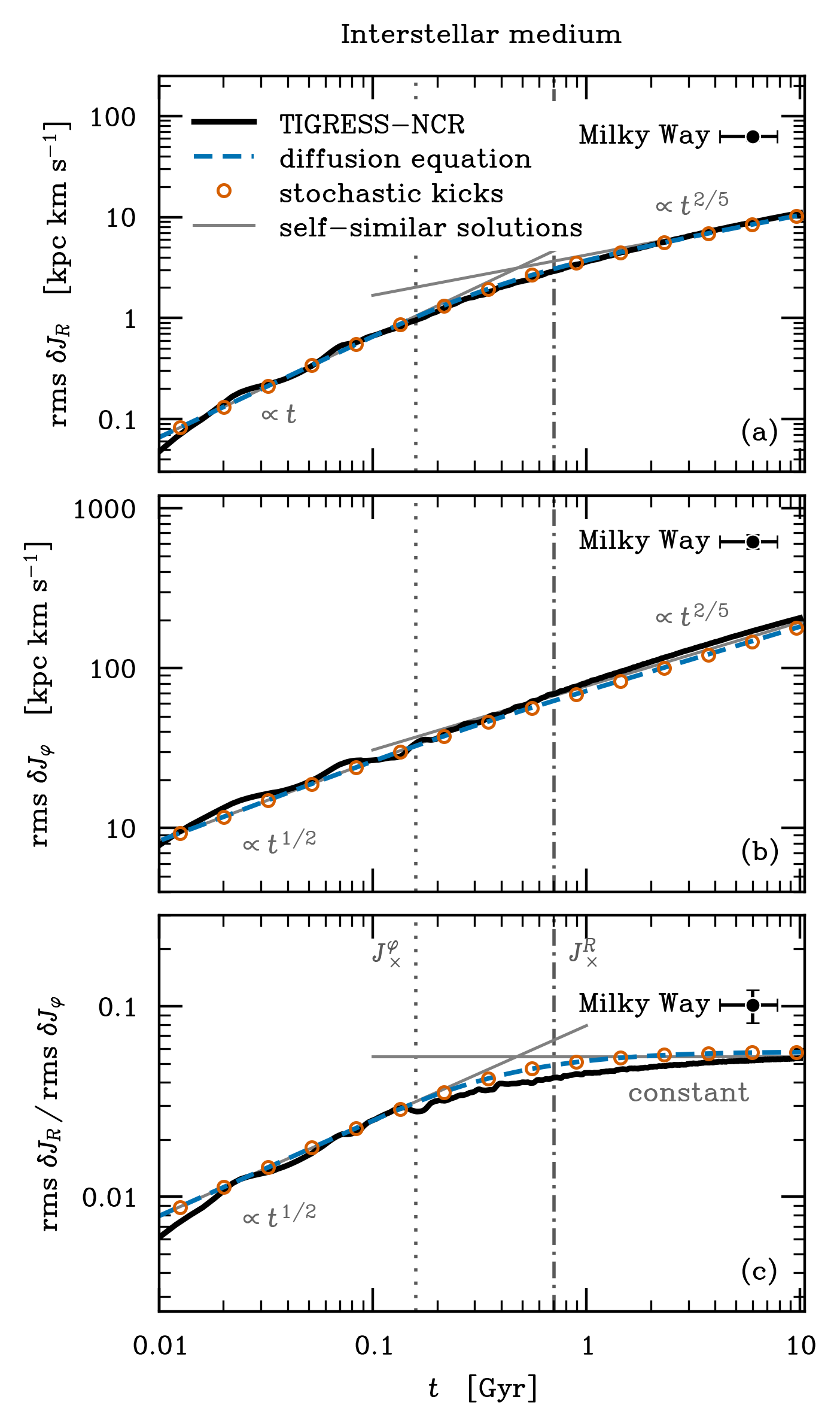}
    \caption{Heating and migration driven by ISM fluctuations, for a stellar population born cold. Solid black lines are the orbit integrations of \citet{modak2026interstellar} through the TIGRESS-NCR fluctuations. Dashed blue lines are the quasilinear prediction, from the diffusion equation~\eqref{eqn:fR_diffusion} and the quadrature \eqref{eqn:ism_migration_quadrature} with the measured coefficients \eqref{eqn:ism_Dpp}--\eqref{eqn:ism_DRR}. Open circles are the results of \citet{wintergranic2026stochastic}, who kicked $5\times 10^4$ stars at random with the same coefficients translated to position-velocity space in a shearing box. Solid grey lines are the self-similar solutions \eqref{eqn:rms_deltaJR_approx} and \eqref{eqn:rms_deltaJphi_approx} for the long-wavelength coefficients alone (up to $1$\,Gyr) and for the short-wavelength coefficients alone (from $0.1$\,Gyr), labelled by their slopes \eqref{eqn:ism_scalings_a}--\eqref{eqn:ism_scalings_c}. Black points are the Milky Way values \eqref{eqn:rmsJphi}--\eqref{eqn:ratio} for stars of age $6$\,Gyr, with the errors of \S\ref{sec:appyling_theory}. Dotted and dot-dashed vertical lines mark the epochs at which the mean radial action reaches the two breaks \eqref{eqn:ism_break}, $k_*a = 2.0$ and $k_*a = 3.7$.}
    \label{fig:ism_prediction}
\end{figure}

\textit{Numerical verification.}
In Figure~\ref{fig:ism_prediction}, we compare this quasilinear prediction with the transport that \citet{modak2026interstellar} measured by integrating orbits through the TIGRESS-NCR gravitational potential fields. The prediction agrees very well with the simulation in both asymptotic regimes and across the break between them. The solid grey lines in the figure are the self-similar solutions of \S\ref{sec:diffusion_approximation} for the long-wavelength coefficients alone and for the short-wavelength coefficients alone. They are two separate power laws that cross near the breaks, and the transport follows the lower of the two on either side. The coefficients themselves were measured rather than calculated, so this comparison is not an independent test of their amplitudes. However, the comparison does demonstrate that the transport is diffusive from the earliest times and follows the quasilinear scalings \eqref{eqn:ism_scalings_a}--\eqref{eqn:ism_scalings_c} throughout. We take this agreement as good evidence that quasilinear theory describes ISM-driven transport well.

\citet{wintergranic2026stochastic} tested these coefficients in another way: they gave the stars of a local shearing box stochastic kicks whose variance is set by \eqref{eqn:ism_Dpp}--\eqref{eqn:ism_DRR}, together with the drift \eqref{eqn:drift_diffusion_relation} that those coefficients imply. The stars kicked according to their recipe for translating action-space kicks to position-velocity space (open circles in Figure~\ref{fig:ism_prediction}) reproduce our solution of the diffusion equation to within $1$ per cent at all times. They also reproduce the diffusion of the stars' orbital \textit{angles} measured in the TIGRESS-NCR orbits to within about $10$ per cent, even though no information about the angles was put in to the recipe other than an assumption that the statistical properties of the fluctuations were angle-independent. This is the sense in which we believe Simplification 4 of \S\ref{sec:assumptions} is not very restrictive, so our (formally phase-mixed) theory can be applied to arbitrary (non-phase mixed) disc populations with some confidence.

\textit{Application to the Milky Way}.
The ISM is a strikingly \emph{cool} driver of transport. In Figure~\ref{fig:ism_prediction}(c) we see that at late times the heating-to-migration ratio of the ISM levels off at $\simeq 0.054$, and stays there as the heating grows. For comparison, impulsive kicks that heat the disc to $40\,\mathrm{km\,s^{-1}}$ give a ratio of $0.22$ (equation~\eqref{eqn:impulsive_ratio_number}), and the observed ratio is $0.10$ (equation~\eqref{eqn:ratio}).

Mathematically, ISM transport is so cool because the action change delivered by a fluctuation $\delta \phi_{\bn}$ is directed along the direction $\bn = (n_\varphi, n_R)$ in action space. For the ISM the dominant $\vert n_\varphi \vert = m\sim 60$ is large.  The radial harmonics that dominate are modest ($\vert n_R\vert \sim$ a few), because the power spectrum is weak at frequencies beyond a few $\kappa$. Indeed, we argued around equation~\eqref{eq:heating_migration_ratio_short} that, in the short wavelength regime, the heating to migration ratio in these circumstances must be (very roughly) of order $\vert n_R\vert/(\sqrt{2}\,m) = 0.012\,\vert n_R \vert$. Physically we can think of ISM transport as being driven by a lot of fairly short-lived, high-$m$ corotation resonances, each of which nudges a star's angular momentum but doesn't heat it much. In short, the ISM provides probably the \textit{coolest} transport of any possible quasilinear mechanism.\footnote{Very long lived spirals doing SB02-style trapping (which is not quasilinear) can also drive extremely cool transport. On the other hand there is a limit to how many of these the Galaxy can accommodate in its lifetime---for more details, see \S\S\ref{sec:Nonlinear_Regime}--\ref{sec:MW_anchor}.}

However, from the Milky Way points in Figure~\ref{fig:ism_prediction} we see that the ISM cannot account for all transport in the Galaxy. After $6$\,Gyr the present-day ISM has delivered about a quarter of the observed migration \eqref{eqn:rmsJphi} and a seventh of the observed heating \eqref{eqn:rmsJR}. On the other hand, the gas density in the galaxy was higher in the past, so these numbers are likely a lower bound; for instance, gas with twice the surface density but the same fractional fluctuations would give diffusion coefficients four times as large. Nevertheless, the heating to migration ratio would not change from $0.054$ under these circumstances. Note that these are just theoretical predictions: we have not tested in detail the transport driven by a much stronger early ISM (but see \citealt{bland2025turbulent}).

\section{The trapping regime}
\label{sec:Nonlinear_Regime}

The last of the three transport regimes is the one in which fluctuations live long enough to rearrange stars' orbits topologically---the `trapping' regime \eqref{eqn:nonlinear_def}. In \S\ref{sec:trapping_kernel} we formulate a simple theory of resonant trapping and release, and arrive at a transition density $W$ that is strongly non-Gaussian. In \S\ref{sec:spiral_structure} we apply these statistics to transport driven by transient spiral structure.

\subsection{Trapping and release}
\label{sec:trapping_kernel}

In the quasilinear regime of \S\ref{sec:Quasilinear_Regime}, we could evaluate the torques a star felt by integrating along its unperturbed orbit, because the fluctuations were weak. What is more, the details of the fluctuations were not so important---most of the information about them washed out, and all that remained were the diffusion coefficients. This was because each fluctuation changed a star's actions by only a small amount, so that the diffusion approximation (\S\ref{sec:diffusion_approximation}) held and only the first two moments of the transition density $W$ mattered.

Things are not so simple in the trapping regime. Here, the dynamics are genuinely nonlinear --- indeed, the regime is \textit{defined} by the fact that we cannot evaluate the torques that a star feels along its unperturbed orbit.\footnote{This definition is slightly more general than saying a star has to be formally `trapped' in the sense of being confined to a librating island in phase space. For instance, there exist orbits at inner Lindblad resonances in flat rotation curves that are clearly nonlinearly perturbed, but are not actually librating (M. Winter-Granic \& C. Hamilton, in prep.). This subtlety is unimportant for developing the argument of this paper so we cease to mention it hereafter.} Relatedly, a single fluctuation can change a star's actions by a large amount, and the transition density $W$ is not Gaussian in general. Instead, the outcome of a star's interaction with a perturbation depends on the details of that interaction. This makes it hard to write down very general expressions for the transport in this regime.

However, there is a simple and important limit in which we can make significant progress, and illustrate the physics of the trapping regime. This is when a trapping perturbation grows and decays very slowly, and the dynamics of near-resonant stars at peak perturbation amplitude are well described by the pendulum approximation. We already encountered such a perturbation in Figure~\ref{fig:one_spiral_torque}, at the corotation resonance of a fairly open spiral transient with Gaussian temporal envelope. In panel (c) of Figure~\ref{fig:one_spiral_torque}, star A is trapped, carried across corotation, then released on the other side, with the result that its guiding radius is `reflected' across the resonance. This was one of two possibilities: it was also equally likely that the star would be released at its \textit{original} guiding radius (the actual outcome is highly dependent on the orbital angle at which the star and spiral encounter each other). We also see from Figure~\ref{fig:one_spiral_torque} that radial actions are adiabatically invariant in the trapping regime at corotation. In this section we will formalize and generalize these findings to an ensemble of stars undergoing trapping at an arbitrary {pendulum-like} resonance \citep{Sellwood2002-lv, Binney2008-ou, hamilton2024kinetic}. This includes the corotation resonance and some orbits at Lindblad resonances, but will break down quantitatively for nearly-circular orbits at Lindblad resonances where the pendulum model does not apply \citetext{\citealp{HenrardLemaitre1983, collett1997capture, binney2020angle, polyachenko2020lynden}; M. Winter-Granic \& C. Hamilton, in prep.}. The analysis below must be modified if non-pendulum-like resonances are important, but the qualitative picture of trapping and release should be unchanged.

\subsubsection{Fast and slow variables}

In general, trapping by a fluctuation with pattern speed $\pattern$ occurs near resonant action-space locations $\bJ_\mathrm{res}$ such that $\bm{N}\cdot \bm{\Omega}(\bJ_\mathrm{res}) = N_\varphi \pattern$ for some vector of integers $\bm{N}=(N_\varphi, N_R)$ \citep{hamilton2024kinetic}. Associated with each such resonance there is a fast and slow action $(J_\mathrm{f}, J_\mathrm{s})$ and corresponding fast and slow angles $(\theta_\mathrm{f}, \theta_\mathrm{s})$. The key idea is that in the absence of perturbations $\dot\theta_\mathrm{s} = \bm{N}\cdot\bm{\Omega} - N_\varphi\pattern$, i.e., the slow angle stands still exactly on resonance, whereas the fast angle $\theta_\mathrm{f}$ evolves on a dynamical timescale $t_\mathrm{dyn} \ll t_\mathrm{trap}$. Under certain assumptions---most importantly, that the fluctuation is of intermediate or long wavelength $ka\lesssim 1$ (see A. Cheng \& C. Hamilton, in prep.)---we can average the dynamics of a star near resonance over $\theta_\mathrm{f}$, which makes $J_\mathrm{f}$ an adiabatic invariant. Writing the star's distance from resonance in slow action as $j_\mathrm{s} = J_\mathrm{s} - J_\mathrm{s,res}$,  the remaining resonant dynamics occur in the `slow plane' $(\theta_\mathrm{s}, j_\mathrm{s})$.

\subsubsection{Pendulum approximation}

The simplest description of the dynamics in the slow plane is the pendulum approximation \citep[\S IV.F of][]{hamilton2024kinetic}, which we obtain in three steps. Firstly, we expand the fluctuating potential as a Fourier series in angles, as in equation~\eqref{eqn:QL_kick}. An $m$-armed spiral contains only the azimuthal harmonics $\pm m$, so each term of this series has a wavevector $\bn = \pm(m, n_R)$ for some integer $n_R$, and we write the resonance vector as $\bN = (m, N_R)$. Averaging over $\theta_\mathrm{f}$ removes every term except the two with $\bn = \pm\bN$, which depend on the angles only through $\theta_\mathrm{s}$. Because the potential is real, these two terms are complex conjugates of one another, and together they make a single cosine of $\theta_\mathrm{s}$. The averaged Hamiltonian is therefore
\begin{equation}
    \mathcal{H}(\theta_\mathrm{s}, J_\mathrm{s}) = H_0(J_\mathrm{f}, J_\mathrm{s}) - m\pattern J_\mathrm{s} + 2\,\vert\delta\phi_{\bN}\vert \cos(\theta_\mathrm{s} + \psi).
    \label{eqn:averaged_hamiltonian}
\end{equation}
Here $H_0$ is the Hamiltonian of the unperturbed, axisymmetric potential, the term $-m\pattern J_\mathrm{s}$ appears because $\theta_\mathrm{s}$ contains $-m\pattern t$, and $\vert\delta\phi_{\bN}\vert$ and $\psi$ are the amplitude and phase of the term with $\bn = \bN$.

Secondly, we expand equation~\eqref{eqn:averaged_hamiltonian} about the resonance. We keep $H_0 - m\pattern J_\mathrm{s}$ to second order in $j_\mathrm{s}$ and drop the constant term (the first-order term vanishes because $\dot\theta_\mathrm{s} = 0$ on resonance), and we evaluate $\vert\delta\phi_{\bN}\vert$ at the resonance. We neglect terms of higher order in $j_\mathrm{s}$ or in the amplitude of the fluctuation, which are small if the island of trapped orbits is narrow compared with the range of $j_\mathrm{s}$ over which $\p^2 H_0/\p J_\mathrm{s}^2$ and $\vert\delta\phi_{\bN}\vert$ change. Finally, we measure $\theta_\mathrm{s}$ from the centre of the island, which removes the phase $\psi$.

The result is the pendulum Hamiltonian
\begin{equation}
    \mathcal{H}(\theta_\mathrm{s},j_\mathrm{s}) \simeq \frac{1}{2}G j_\mathrm{s}^2 -  F\cos\theta_\mathrm{s},
    \label{eqn:pendulum}
\end{equation}
where $G \equiv \p^2 H_0/\p J_\mathrm{s}^2$ depends on the unperturbed potential and $\vert F\vert = 2\vert\delta\phi_{\bN}\vert$ depends on the perturbation, both evaluated at the resonance. Because we measure $\theta_\mathrm{s}$ from the centre of the island, $F$ has the same sign as $G$. At the peak amplitude of the fluctuation (maximum $\vert F\vert$), trapped stars librate about $\theta_\mathrm{s} = 0$ with a period $2\pi/\sqrt{FG} \simeq 2\,t_\mathrm{trap}$ for small librations (equation~\eqref{eqn:t_lib_CR}), inside an island bounded by the separatrix
\begin{equation}
    j_\mathrm{s,sep} \equiv \pm\, I_\mathrm{h}\, \cos\frac{\theta_\mathrm{s}}{2},
    \label{eqn:separatrix}
\end{equation}
where $I_\mathrm{h} = 2\sqrt{F/G}$ is the half-width of the island in slow action.

At corotation $\bN = (m, 0)$, and the slow angle is $\theta_\mathrm{s} = m(\theta_\varphi - \pattern t)$ plus the shift that puts the centre of the island at $\theta_\mathrm{s} = 0$. The slow angle is therefore $m$ times the azimuthal angle of the star in the frame that rotates with the pattern, measured from the centre of the island. Similarly, the slow action $J_\mathrm{s} = J_\varphi/m$ is proportional to the angular momentum of the star. We calculated the grey regions in the top row of Figure~\ref{fig:one_spiral_torque}(c) with exactly this pendulum approximation.

\subsubsection{Calculating the transition density}

We now take the \textit{adiabatic limit}, in which the fluctuation grows and decays slowly compared with the trapping time, $\tau \gg t_\mathrm{trap}$. In this limit, the area that the orbit of a star sweeps out in the slow plane is an adiabatic invariant \citep{henrard1982capture}, and we can use this invariance to work out what happens to every star. A star far from the resonance circulates at constant $j_\mathrm{s}$, and the area between its orbit and the line $j_\mathrm{s} = 0$ is $2\pi\vert j_\mathrm{s}\vert$. As the amplitude of the fluctuation grows, the island grows with it. When the amplitude peaks, the area between one branch of the separatrix \eqref{eqn:separatrix} and the line $j_\mathrm{s} = 0$ is $4I_\mathrm{h}$. Equating these two, we find that the growing island must trap every star with
\begin{equation}
    \vert j_\mathrm{s}\vert < I_\mathrm{trap} \equiv \frac{2}{\pi}\,I_\mathrm{h}.
    \label{eqn:I_trap}
\end{equation}
We call $I_\mathrm{trap}$ the \textit{trapping half-width}.

As the island shrinks again it releases each trapped star at its original distance $\vert j_\mathrm{s}\vert$ from the resonance, on \textit{either side} with equal probability because the island is symmetric about the resonance. A star that the island releases on its original side has not changed its slow action, $\Delta J_\mathrm{s} = 0$. A star that the island releases on the other side has crossed the resonance, and its slow action has jumped by
\begin{equation}
    \Delta J_\mathrm{s} = -2\,j_\mathrm{s},
    \label{eqn:jump1}
\end{equation}
which is often called a `horseshoe' jump, after the shape such an orbit traces out around corotation, in the frame rotating with the pattern. Note these jumps are not small---typically they are of order the island width, which at corotation is typically $\gtrsim 1$\,kpc in guiding radius.

Of course, real fluctuations grow and decay in a finite time, but in \S\ref{sec:spiral_structure} we demonstrate that the results of the adiabatic limit still hold approximately for fluctuations that live for longer than about one trapping time. A. Cheng \& C. Hamilton (in prep.) study how a finite lifetime changes these results in more realistic cases, and what conditions a fluctuation must meet for the results to hold.

Now consider a star drifting through a disc which hosts a succession of transient perturbations, launched at a constant Poisson rate $\mathcal{R}$. Since these have different pattern speeds, the resonance location $J_\mathrm{s,res}$ shifts randomly from one event to the next; for simplicity we assume it does so uniformly over some range of size $\mathcal{J} \gg I_\mathrm{h}$ and that $I_\mathrm{h}$ is the same for every transient. Our star therefore arrives at each new event with a distance from resonance $j_\mathrm{s}$ that is uniformly distributed with probability density $1/\mathcal{J}$. The star therefore lies within $I_\mathrm{trap}$ of the resonance with probability $2I_\mathrm{trap}/\mathcal{J}$. A transient carries only half of the stars within $I_\mathrm{trap}$ across its resonance, so the probability that a \textit{given} transient carries a \textit{given} star across its resonance is
\begin{equation}
    p = \frac{I_\mathrm{trap}}{\mathcal{J}}.
    \label{eqn:capture_probability}
\end{equation}
The jumps \eqref{eqn:jump1} of the stars that a transient carries across its resonance take every value between $-2I_\mathrm{trap}$ and $2I_\mathrm{trap}$ with equal probability. The probability density of the change $\Delta J_\mathrm{s}$ that a single transient gives a star, which we call the \textit{single-transient density} $W_1$, is therefore
\begin{equation}
    W_1(\Delta J_\mathrm{s} \vert J_\mathrm{s}) = \begin{cases}
    (1-p)\,\delta(\Delta J_\mathrm{s}) + \frac{p}{4 I_\mathrm{trap}}, & \vert \Delta J_\mathrm{s}\vert \leq 2I_\mathrm{trap},\\[4pt]
    \delta(\Delta J_\mathrm{s}), & \mathrm{otherwise}.
    \end{cases}
    \label{eqn:kernel_trapping_square}
\end{equation}

The delta functions represent stars that the transient leaves where they were, and the flat plateau $p/(4I_\mathrm{trap})$ represents those that it carries across the resonance. The single-transient density is not the transition density $W$ of \S\ref{sec:Kinetic_theory}, which describes the change in a star's actions over a time $\Delta t$. In a time $\Delta t$ short enough that at most one transient occurs, the probability that a transient occurs is $\mathcal{R}\Delta t$, so the two are related by
\begin{equation}
    W(\Delta J_\mathrm{s} \vert J_\mathrm{s})
    = (1-\mathcal{R}\Delta t)\,\delta(\Delta J_\mathrm{s})
    + \mathcal{R}\Delta t\,W_1(\Delta J_\mathrm{s} \vert J_\mathrm{s}).
    \label{eqn:W_from_W1}
\end{equation}
With this $W$, the master equation~\eqref{eqn:master_equation} reads
\begin{equation}
    \frac{\p P(J_\mathrm{s},t)}{\p t}
    = \frac{p\mathcal{R}}{4I_\mathrm{trap}}
       \int_{-2I_\mathrm{trap}}^{2I_\mathrm{trap}} \!\md (\Delta J_\mathrm{s})\,
       \big[ P(J_\mathrm{s} - \Delta J_\mathrm{s}, t) - P(J_\mathrm{s}, t) \big];
    \label{eqn:master_eq_simplified}
\end{equation}
equations \eqref{eqn:kernel_trapping_square} and \eqref{eqn:master_eq_simplified} now fully specify our transport problem.

\subsubsection{Transport properties}

We see immediately from \eqref{eqn:kernel_trapping_square} that $W_1$ is not Gaussian, and its form is not dictated by its width alone. The same is true of the transition density $W$ \eqref{eqn:W_from_W1}. To describe the transport we need the total change $\delta J_\mathrm{s}(t)$ in a star's slow action after a time $t$, which is the sum of the jumps $\Delta J_\mathrm{s}$ caused by all the transients that the star has encountered. For stars born at one slow action, the distribution of $\delta J_\mathrm{s}$ is the Green function of \S\ref{sec:Kinetic_theory}. Here, we will illustrate this distribution using three numbers. The first is its width $\mathrm{rms}\,\delta J_\mathrm{s}$, which is our standard measure of radial migration. The second is its excess kurtosis,
\begin{equation}
    \mathrm{Kurt} \equiv \frac{\langle \delta J_\mathrm{s}^4\rangle}{\langle \delta J_\mathrm{s}^2\rangle^2} - 3,
    \label{eqn:kurtosis_definition}
\end{equation}
where angle brackets without a subscript are averages over the stars, as in \S\ref{sec:Kinetic_theory} (equation~\eqref{eqn:brackets}), and $\langle \delta J_\mathrm{s}\rangle = 0$ because $W_1$ is even. For reference, the excess kurtosis vanishes for a Gaussian and is positive for a distribution with a sharper peak and heavier tails. The third is the fraction $f_\mathrm{core}$ of stars that no transient has yet carried across its resonance. All three of these quantities may be derived for this model after making the assumption that successive encounters are independent (Assumption 3 of \S\ref{sec:assumptions}).

We first need the moments of the single-transient density \eqref{eqn:kernel_trapping_square}, which we write as $\langle \Delta J_\mathrm{s}^n\rangle_1 \equiv \int \md (\Delta J_\mathrm{s})\,\Delta J_\mathrm{s}^n\,W_1(\Delta J_\mathrm{s} \vert J_\mathrm{s})$. From equation~\eqref{eqn:W_from_W1}, the moments \eqref{eqn:KM_moments} of the transition density $W$ are $\mathcal{R}\Delta t$ times as large, $\langle \Delta J_\mathrm{s}^n\rangle_\mathrm{ens} = \mathcal{R}\Delta t\,\langle \Delta J_\mathrm{s}^n\rangle_1$. The odd moments vanish because $W_1$ is even, and the second and fourth are
\begin{equation}
    \langle \Delta J_\mathrm{s}^2\rangle_1 = \frac{4}{3}\,p\,I_\mathrm{trap}^2,
    \qquad
    \langle \Delta J_\mathrm{s}^4\rangle_1 = \frac{16}{5}\,p\,I_\mathrm{trap}^4.
    \label{eqn:kernel_moments}
\end{equation}
In a time $t$ the number of transients that occur follows a Poisson distribution with mean $\mathcal{R}t$, and each transient gives the star an independent jump drawn from $W_1$. For such a sum of jumps, the variance and the fourth cumulant are each the mean number of jumps multiplied by the corresponding moment of a single jump:
\begin{align}
    \langle \delta J_\mathrm{s}^2\rangle
        &= \mathcal{R}t\,\langle \Delta J_\mathrm{s}^2\rangle_1,
    \label{eqn:compound_poisson_variance} \\
    \langle \delta J_\mathrm{s}^4\rangle - 3\langle \delta J_\mathrm{s}^2\rangle^2
        &= \mathcal{R}t\,\langle \Delta J_\mathrm{s}^4\rangle_1.
    \label{eqn:compound_poisson}
\end{align}
Substituting \eqref{eqn:kernel_moments} into \eqref{eqn:compound_poisson_variance} and \eqref{eqn:compound_poisson} and using the definition \eqref{eqn:kurtosis_definition}, we find
\begin{align}
    \mathrm{rms}\,\delta J_\mathrm{s} &= 2I_\mathrm{trap}\sqrt{\frac{1}{3}\,p\mathcal{R} t},
    \label{eqn:trapping_rms}
    \\
    \mathrm{Kurt} &= \frac{9}{5}\,\frac{1}{p\mathcal{R} t}.
    \label{eqn:trapping_kurtosis}
\end{align}
Finally, a given transient carries a given star across its resonance with probability $p$. The number of such crossings that a star has made after a time $t$ is therefore Poisson-distributed with mean $p\mathcal{R}t$, so that
\begin{equation}
    f_\mathrm{core} = \me^{-p\mathcal{R} t}.
    \label{eqn:trapping_core}
\end{equation}
Physically, each jump is of order the trapping half-width $I_\mathrm{trap} = (2/\pi)I_\mathrm{h}$, which grows as the square root of the fluctuation's amplitude ($I_\mathrm{h} = 2\sqrt{F/G}$). This half-width fixes the \textit{scale} of the transport, as measured by $\mathrm{rms}\,\delta J_\mathrm{s}$, whereas the mean number of jumps across resonance $p\mathcal{R}t$ is what fixes the \textit{shape} of the Green function, as measured by Kurt and $f_\mathrm{core}$ (both of which vanish for a Gaussian). The diffusion coefficient \eqref{eqn:diffusion_tensor} follows from the same second moment:
\begin{equation}
    D = \frac{\langle \Delta J_\mathrm{s}^2\rangle_\mathrm{ens}}{\Delta t}
      = \mathcal{R}\,\langle \Delta J_\mathrm{s}^2\rangle_1
      = \frac{4}{3}\,p\,\mathcal{R}\,I_\mathrm{trap}^2,
    \label{eqn:D_exact_trapping}
\end{equation}
and \eqref{eqn:trapping_rms} is $[\mathrm{rms}\,\delta J_\mathrm{s}]^2 = Dt$, which is the diffusive relation between the variance and the diffusion coefficient (cf.\ equation~\eqref{eqn:ism_migration_quadrature}). The variance therefore grows exactly as it would under diffusion at all times, even though the transport is not diffusive.

\begin{figure*}
    \centering
    \includegraphics[width=0.99\textwidth]{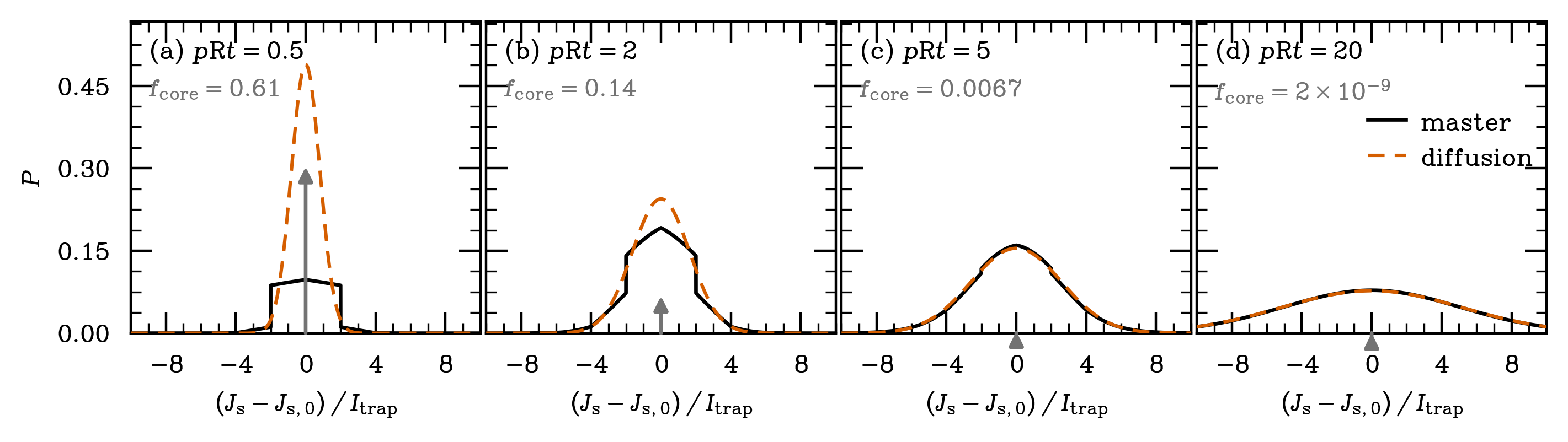}
    \caption{Convergence of the trapping master equation \eqref{eqn:master_eq_simplified} to its diffusion limit, for a cohort of stars born at a single slow action $J_\mathrm{s,0}$. The label of each panel gives $p\mathcal{R}t$, the mean number of times that a transient has carried a star across its resonance. Solid black lines show the continuous part of the solution of the master equation \eqref{eqn:master_eq_simplified}, and dashed vermilion lines the Gaussian of the same variance, i.e., the solution of the diffusion equation with the coefficient \eqref{eqn:D_exact_trapping}. The grey arrow marks a delta function of weight $f_\mathrm{core} = \me^{-p\mathcal{R} t}$ \eqref{eqn:trapping_core}, and the height of the arrow is proportional to that weight.}
    \label{fig:FP_ME_Convergence}
\end{figure*}

In Figure~\ref{fig:FP_ME_Convergence} we show the numerical solution to \eqref{eqn:master_eq_simplified} for a cohort of stars born at a single slow action, $J_{\mathrm{s},0}$, alongside the solution of the corresponding one-dimensional diffusion equation with diffusion coefficient $D$. When trapping is rare ($p\mathcal{R} t \lesssim 1$) the population consists of a sharp unkicked core and distinct, localized wings, and the diffusion approximation fails completely: $P$ changes over a range smaller than a single jump, so that the Kramers--Moyal parameter $\beta$ of \eqref{eqn:KM_epsilon} is large. When crossings are many ($p\mathcal{R} t \gg 1$) the width of $P$ grows beyond $2I_\mathrm{trap}$, $\beta$ becomes small, and the two solutions converge. The solution $P$, which here is the Green function, then becomes Gaussian by the central limit theorem, even though the transition density $W$ \eqref{eqn:W_from_W1} does not change with time and stays far from Gaussian. The diffusion approximation and the Gaussian shape arrive together here only because $D$ is the same at every $J_\mathrm{s}$. Where $D$ changes across the Green function, the diffusion approximation can hold while the Green function is not Gaussian (\S\ref{sec:diffusion_approximation}).

We emphasize that even when $p\mathcal{R} t \gg 1$ and the solution to the master equation closely matches the diffusive result, the dynamics determining the jumps are still fundamentally nonlinear (as opposed to quasilinear). The diffusive limit is simply recovered as a long-time coarse-graining effect, with the coefficient scaling as $D \propto p\,I_\mathrm{trap}^2 \propto \eta^{3/2}$ at a fixed rate of transients (since $p \propto I_\mathrm{trap} \propto \eta^{1/2}$; we check this scaling numerically in Appendix~\ref{app:selfaveraging}). This long-time limit is \textit{different} from the reduction of the trapping regime to the quasilinear regime that we mentioned in \S\ref{sec:Quasilinear_Regime}. In the latter case, decoherence---resonance overlap, or rapid small-scale scattering---stops the star completing a libration, so that the jump \eqref{eqn:jump1} is never realized, and the resulting transport is effectively quasilinear, with diffusion coefficients $D_{ij} \propto \eta^2$.

\subsubsection{Drift}

The single-transient density \eqref{eqn:kernel_trapping_square} is even, so the mean slow action of a cohort of stars does not change, $\langle \Delta J_\mathrm{s}\rangle_1 = 0$. However, that result relied on the assumption that every transient shared the same trapping half-width $I_\mathrm{trap}$. If $I_\mathrm{trap}$ instead depends on the location $J_\mathrm{s,res}$ of the resonance---as it does, for instance, if the strength of a spiral perturbation is correlated with its corotation radius---then transients may carry stars outwards more often than inwards or vice versa, causing a net drift $\langle \Delta J_\mathrm{s}\rangle_1 \neq 0$.

To calculate the drift, consider a star at slow action $J_\mathrm{s}$ and a transient whose resonance lies at $J_\mathrm{s} - j_\mathrm{s}$, so that $j_\mathrm{s}$ is again the distance of the star from the resonance. The island of this transient is symmetric about its own resonance, and it traps the star if $\vert j_\mathrm{s}\vert$ is less than the trapping half-width $I_\mathrm{trap}(J_\mathrm{s} - j_\mathrm{s})$ of the transient. Expanding this half-width to first order about $J_\mathrm{s}$, we find that the transients that trap the star are those with $-I_\mathrm{trap}(1 + I_\mathrm{trap}') < j_\mathrm{s} < I_\mathrm{trap}(1 - I_\mathrm{trap}')$, where $I_\mathrm{trap}' \equiv \md I_\mathrm{trap}/\md J_\mathrm{s}$. If $I_\mathrm{trap}' > 0$ this range reaches further on the side $j_\mathrm{s} < 0$, because the resonances on the `outside' of the star's location have wider trapping islands than those `inside' it. A trapped star crosses the resonance with probability one half, and its slow action then jumps by $-2j_\mathrm{s}$ \eqref{eqn:jump1}. Since $j_\mathrm{s}$ is uniformly distributed over transients with probability density $1/\mathcal{J}$, the mean jump is
\begin{align}
    \langle \Delta J_\mathrm{s}\rangle_1
    &= -\frac{1}{\mathcal{J}}
      \int_{-I_\mathrm{trap}(1 + I_\mathrm{trap}')}^{I_\mathrm{trap}(1 - I_\mathrm{trap}')}
      \md j_\mathrm{s}\, j_\mathrm{s} \nn \\
    &= \frac{2I_\mathrm{trap}^2}{\mathcal{J}}\,\frac{\md I_\mathrm{trap}}{\md J_\mathrm{s}}
    = \frac{1}{2}\,\frac{\md \langle \Delta J_\mathrm{s}^2\rangle_1}{\md J_\mathrm{s}},
    \label{eqn:trapping_drift}
\end{align}
where in the last step we used the result $\langle \Delta J_\mathrm{s}^2\rangle_1 = 4I_\mathrm{trap}^3/(3\mathcal{J})$ (equation~\eqref{eqn:kernel_moments}). Multiplying equation~\eqref{eqn:trapping_drift} by the rate $\mathcal{R}$ gives $A = (1/2)\,\md D/\md J_\mathrm{s}$, which is simply the relation \eqref{eqn:drift_diffusion_relation} between the drift and the diffusion coefficient.

In \S\ref{sec:diffusion_approximation} we derived the relation \eqref{eqn:drift_diffusion_relation} in the diffusion approximation, from the fact that Hamiltonian forces leave a uniform phase-space density unchanged. Each transient in our model reflects stars across its resonance, so it too leaves a population of stars that is uniform in $J_\mathrm{s}$ unchanged. The calculation above shows that the relation holds even when the jumps are not small, i.e., even when the transport is not diffusive, provided that $I_\mathrm{trap}$ changes by only a small fraction of itself over one jump. We return to the drift calculation in \S\ref{sec:MW_numerical}.

\subsection{Spiral structure}
\label{sec:spiral_structure}

\textit{Characterizing the fluctuations.}
We employ the flat rotation curve of \S\ref{sec:assumptions} ($V_0 = 220$\,km\,s$^{-1}$, $R_0 = 1$\,kpc), and perturb it with transient spirals that we specify by their surface density: a logarithmic spiral confined to a Gaussian patch about its own corotation radius. Thus a spiral whose amplitude peaked at $t=0$ would have surface density
\begin{equation}
    \delta\Sigma = \Sigma_\mathrm{s}\,\me^{-t^2/2\tau^2}\Big(\frac{R}{R_\mathrm{CR}}\Big)^{-3/2}\exp\!\bigg[-\frac{(R-R_\mathrm{CR})^2}{2R_\zeta^2}\bigg]\cos\Theta,
    \label{eqn:spiral_density}
\end{equation}
where $\Theta = m(\varphi-\varphi_0-\pattern t) + m\cot\alpha\,\ln(R/R_\mathrm{CR})$ and $R_\zeta = \zeta\sqrt{2}R_\mathrm{CR}/m$, with $\zeta = 0.5$: the patch is half as wide as the distance from corotation to the Lindblad resonances. Real spiral transients are localized in this way, although the exact width and peak location can vary (see, e.g., \citealt{Sellwood2002-lv} and Figure~\ref{fig:sb02_envelope}c). We treat the disc as razor-thin, obtain the potential of this surface density from Poisson's equation \citep[\S2.6 of][]{Binney2008-ou}, and normalize it so that $\eta$ is still the dimensionless amplitude at corotation:
\begin{equation}
    \delta\phi = -\eta\,\frac{V^2}{2}\,\me^{-t^2/2\tau^2}\,\mathrm{Re}\big[S(R)\,\me^{i\Theta}\big] ,
    \quad S(R_\mathrm{CR}) = 1,
    \label{eqn:spiral_envelope}
\end{equation}
where $S$ is a complicated (but smooth) function that we need not write out here. The island half-width is still \eqref{eqn:island_half_width}, and the trapping time is still \eqref{eqn:t_lib_CR} and everything in \S\ref{sec:trapping_kernel} is unchanged. Our fiducial spiral has $m=2$, $\alpha = 25^\circ$ and $\eta = 0.01$, and where a single corotation radius is needed we fix $R_\mathrm{CR} = 8$\,kpc. For these parameters, $\vert S\vert$ is $0.18$ at the inner Lindblad resonance and $0.21$ at the outer one, so the perturbation there is about five times weaker than at corotation. Writing $S = \vert S\vert\me^{i\psi}$, the local wavevector $\bk$ of \eqref{eqn:spiral_envelope} has squared magnitude
\begin{equation}
    \vert\bk\vert^2 = \bigg(\frac{m\cot\alpha}{R} + \frac{\md\psi}{\md R}\bigg)^2 + \frac{m^2}{R^2}
      + \bigg(\frac{\md\ln\vert S\vert}{\md R}\bigg)^2.
    \label{eqn:spiral_k}
\end{equation}
For our fiducial parameters, $k = 0.47\,\mathrm{kpc^{-1}}$ at corotation.

We let the transients arrive at a Poisson rate $\mathcal{R}$, and draw the corotation radius of each one at random over the range $5.5$--$10.5$\,kpc. Each transient spiral grows and decays over a lifetime $\tau$. The coherence time then depends on which resonance is operating and on how far the star sits from it:
\begin{equation}
    t_\mathrm{coh} = \min\bigg\{\tau,\; \frac{\pi}{\vert m\Omega + n_R \kappa - m\pattern\vert}\bigg\}.
    \label{eqn:spiral_tcoh}
\end{equation}
For simplicity we will focus on stars near enough to corotation that the $n_R = 0$ entry of \eqref{eqn:spiral_tcoh} is long, so $t_\mathrm{coh} = \tau$.

\textit{Classifying the regime.}
We draw our stars' orbits from a Schwarzschild distribution \eqref{eqn:Schwarzchild} with $\langle J_R\rangle = 0.01\,R_0V_0$, which corresponds to an initial radial dispersion of $9\,\mathrm{km\,s^{-1}}$; their guiding radii are specified below. For this population $ka \simeq 0.16$. Equation \eqref{eqn:t_k} gives $t_k = \pi/\kappa = 79$\,Myr, while \eqref{eqn:t_lib_CR} gives $t_\mathrm{trap} \simeq {790}$\,Myr, and we take $\tau$ large enough that we are in the trapping regime. For reference, the trapping island half-width $R_\mathrm{h}= \sqrt{2\eta}R_\mathrm{CR}$ is $1.13$\,kpc for our fiducial parameters.

Note we are implicitly assuming that each spiral's corotation island is isolated. But trapping can be destroyed, and chaos induced, if the corotation island overlaps either with the spiral's own ultraharmonic resonances (UHR) \citep{daniel2019} or with a major resonance of another pattern \citep{Minchev2012-ml}. The most important UHR is the one where $m(\Omega - \pattern) = \pm\kappa/2$ (the 4:1 resonance for a two-armed spiral). On a flat rotation curve it lies a distance $\sqrt{2}R_\mathrm{CR}/(2m)$ from corotation, so the corotation island, of half-width $\sqrt{2\eta}R_\mathrm{CR}$, stays clear of it only if
\begin{equation}
    4m^2\eta \lesssim 1 .
    \label{eqn:UHR_overlap}
\end{equation}
Meanwhile, consider two $m$-armed patterns of amplitude $\eta$ (two spirals, or a spiral and a bar) with resonances at radii $R_1$ and $R_2$. The islands of these resonances have half-widths $\sqrt{2\eta}R_1$ and $\sqrt{2\eta}R_2$, so the two islands stay apart only if
\begin{equation}
    \vert R_1 - R_2 \vert \gtrsim \sqrt{2\eta}\,(R_1 + R_2) ,
    \label{eqn:pattern_overlap}
\end{equation}
which for $\eta = 0.01$ at $8$\,kpc means the resonance radii must lie $\gtrsim 2.3$\,kpc apart.\footnote{Note for bar-spiral overlap, the relevant bar resonance is usually the OLR.} If either criterion fails, the star will move stochastically in the web of overlapping resonances \citep{Chirikov1979-fj}, and we expect to approach the quasilinear theory of \S\ref{sec:Quasilinear_Regime}, with diffusion tensors of coexisting patterns simply adding up---the standard behaviour of strongly overlapped wave--particle resonances in plasmas \citep{besse2011validity}. In our own (highly artificial) experiment described below, we have chosen parameter values to satisfy both of these criteria in order to clearly demonstrate trapping-driven transport, but more realistic spiral models are unlikely to do so---see the discussion in \S\ref{sec:MW_analytic_arguments}.

\textit{Evaluating the transition density.}
The single-transient density $W_1$ is given by \eqref{eqn:kernel_trapping_square}. The slow action at the corotation resonance is proportional to the angular momentum, $J_\mathrm{s} = J_\varphi/m$, so we work directly with angular momenta throughout. We write $j_\varphi \equiv J_\varphi - J_\mathrm{CR} = m\,j_\mathrm{s}$ for a star's distance from corotation, $J_\mathrm{h} \equiv m\,I_\mathrm{h}$ for the island half-width \eqref{eqn:island_half_width}, and $\mathcal{J}_\varphi \equiv m\,\mathcal{J}$ for the range over which the transients' corotation resonances fall. For the trapping half-width we take the value \eqref{eqn:I_trap} of \S\ref{sec:trapping_kernel}, $J_\mathrm{trap} \equiv m\,I_\mathrm{trap} = (2/\pi)J_\mathrm{h}$. The probability of transport from a given transient is then $p = I_\mathrm{trap}/\mathcal{J} = J_\mathrm{trap}/\mathcal{J}_\varphi$. Our range of corotation radii leads to $\mathcal{J}_\varphi = 1100\,\mathrm{kpc\,km\,s^{-1}}$, which is $4.4\,J_\mathrm{h}$ for a transient corotating at $8$\,kpc, so $p = 0.144$ per transient.

\textit{Reading off predictions.}
The predictions are just equations \eqref{eqn:trapping_rms}--\eqref{eqn:trapping_core}, written in angular momentum space (i.e., using $J_\varphi = m J_\mathrm{s}$). The rms change in angular momentum is
\begin{equation}
    \mathrm{rms}\,\delta J_\varphi = 2J_\mathrm{trap} \sqrt{\frac{1}{3}\,p\mathcal{R}t},
    \label{eqn:spiral_rms}
\end{equation}
while the excess kurtosis \eqref{eqn:trapping_kurtosis} and the core fraction
\eqref{eqn:trapping_core} are dimensionless and keep their form. These predictions contain no fitted number. The trapping half-width $J_\mathrm{trap}$ follows from adiabatic invariance, and the range $\mathcal{J}_\varphi$ follows from our choice of corotation radii, so we know both before we integrate any star.\footnote{Strictly, these results are defined with respect to a fixed $J_\mathrm{h}$, and in principle we should allow $J_\mathrm{h}$ to vary from one corotation resonance location to the next. However, in our experiment, the corotation resonances are close enough together that this does not significantly affect the results, so we fix $J_\mathrm{h}$ at 8\,kpc for simplicity.}

\begin{figure*}
    \centering
    \includegraphics[width=0.99\textwidth]{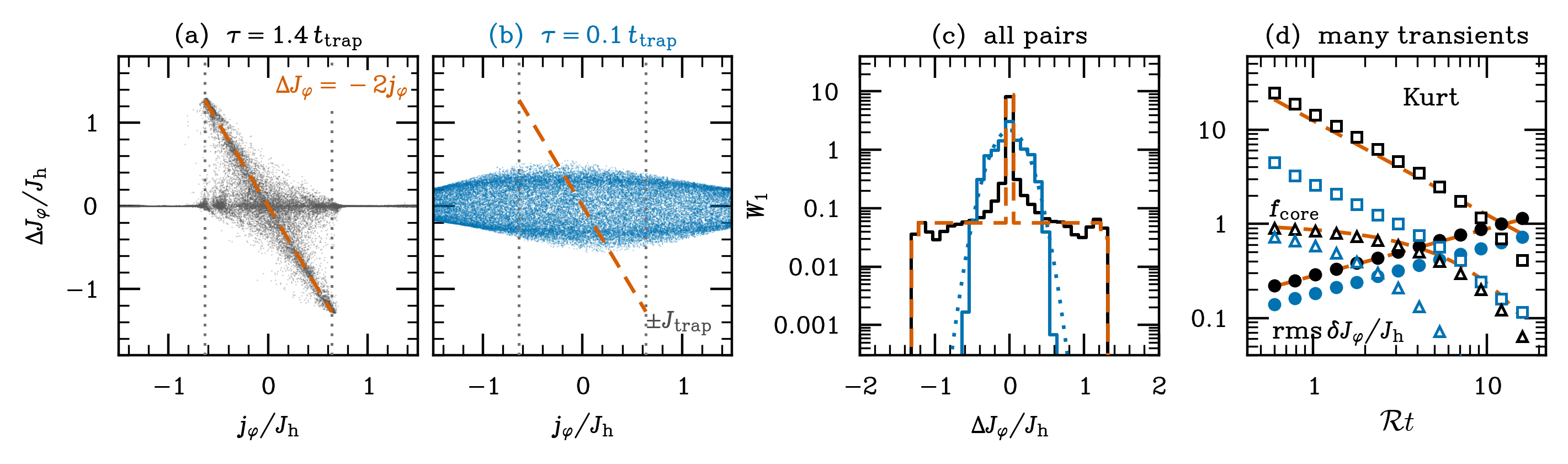}
    \caption{Transport of $80\,000$ stars by forty isolated transient spirals, with $\tau = 1.4\,t_\mathrm{trap}$ (black and grey) or $\tau = 0.1\,t_\mathrm{trap}$ (blue). In panels (a) and (b) we plot, for $6\times 10^4$ randomly-chosen star-transient pairs, the change $\Delta J_\varphi$ in the angular momentum of the star as a function of its distance $j_\varphi$ from corotation, both in units of the island half-width $J_\mathrm{h}$ of the transient. The vermilion dashed line denotes the `reflection' across resonance \eqref{eqn:jump1}, while vertical dotted lines mark $j_\varphi = \pm J_\mathrm{trap}$. In panel (c) we plot histograms of $\Delta J_\varphi/J_\mathrm{h}$ for all $3.2$ million pairs, with the prediction \eqref{eqn:kernel_trapping_square} (vermilion dashed) and a Gaussian of the same variance as the blue histogram (blue dotted). In panel (d) we plot the rms $\delta J_\varphi$ at $8$\,kpc in units of $J_\mathrm{h}$, the excess kurtosis Kurt and the core fraction $f_\mathrm{core}$ as functions of the mean number $\mathcal{R}t$ of transients per star, with the predictions \eqref{eqn:spiral_rms}, \eqref{eqn:trapping_kurtosis} and \eqref{eqn:trapping_core} for $\tau = 1.4\,t_\mathrm{trap}$ (vermilion dashed).}
    \label{fig:spiral_kernel}
\end{figure*}

\textit{Numerical verification.}
To test these predictions we integrated $N = 80\,000$ test stars through a sequence of forty transient spirals. The stars start with guiding radii spread uniformly between $6$ and $10$\,kpc, random azimuthal and epicyclic angles, and the Schwarzschild distribution of $J_R$ given in \eqref{eqn:Schwarzchild} with $\langle J_R \rangle = 0.01\,R_0 V_0$ as above. Each transient has $\tau = 1.4\,t_\mathrm{trap} = 1120$\,Myr, a random azimuthal phase and a corotation radius that we chose at random between $5.5$ and $10.5$\,kpc. We integrated the stars through each transient for seven lifetimes, centred on the peak of the transient, before the next transient began. Every transient is therefore isolated, as we assumed in \S\ref{sec:trapping_kernel}, but note that the sequence of forty transients then lasts far longer than the age of the Universe. We chose forty transients in this way only to gather enough statistics, and this number is not in any way an estimate for the Milky Way. For comparison we also repeated the experiment with transients that live for only a tenth of a trapping time, $\tau = 0.1\,t_\mathrm{trap}$.

With $80\,000$ stars and forty transients there are $3.2$ million pairs of a star and a transient. For each pair we recorded the distance $j_\varphi$ of the star from the corotation of the transient before the transient grew, and the change $\Delta J_\varphi$ in the angular momentum of the star after the transient had decayed. In Figure~\ref{fig:spiral_kernel}(a) we plot $\Delta J_\varphi$ as a function of $j_\varphi$ for $6\times 10^4$ pairs that we chose randomly from the $3.2$ million. We divide $\Delta J_\varphi$ and $j_\varphi$ by the island half-width $J_\mathrm{h}$ of each transient. In panel (a) we see that most stars lie on the horizontal line $\Delta J_\varphi = 0$, which means that the transient left them where they were. The other stars lie along the diagonal $\Delta J_\varphi = -2 j_\varphi$, which is the reflection \eqref{eqn:jump1}. This diagonal ends at $\vert j_\varphi\vert = 0.64\,J_\mathrm{h}$, which is the trapping half-width $J_\mathrm{trap} = (2/\pi)J_\mathrm{h}$ \eqref{eqn:I_trap}. Of the stars that start within $J_\mathrm{trap}$ of corotation, $49$ per cent end on the other side of corotation, compared with the predicted $50$ per cent. In panel (b) we see no such diagonal for the short-lived transients.

In panel (c) we plot the histogram of $\Delta J_\varphi/J_\mathrm{h}$ for all $3.2$ million pairs, which is our estimate of the single-transient density $W_1$. For the long-lived transients the histogram has the two parts that equation~\eqref{eqn:kernel_trapping_square} predicts. There is a narrow spike of stars that the transient left where they were, and a plateau of stars that the transient carried across corotation, which ends at $\pm 2J_\mathrm{trap}$. Unlike the prediction \eqref{eqn:kernel_trapping_square}, the measured plateau rises towards the spike, because the transient releases some trapped stars close to their starting angular momentum but not exactly at it. For the short-lived transients we see that the histogram is instead close to a Gaussian.

In panel (d) we follow both experiments as the number of transients grows. The horizontal axis is the mean number $\mathcal{R}t$ of transients that a star has encountered, which grows in proportion to time. For each value of $\mathcal{R}t$ we gave every star a number of consecutive transients from the sequence, drawn from a Poisson distribution with mean $\mathcal{R}t$ and starting at a transient that we chose at random. We then added up the changes in the angular momentum of the star that those transients caused. We see that the measured rms $\delta J_\varphi$ (black circles), excess kurtosis (black squares) and core fraction\footnote{We counted a star as moved by a transient if the angular momentum of the star changed by more than $0.1\,J_\mathrm{h}$.} (black triangles) agree rather well with the theoretical predictions (vermilion dashed lines). For the short-lived transients (blue symbols) the rms is $0.63$ times that of the long-lived transients at every $\mathcal{R}t$, the excess kurtosis is about a fifth as large, and the core fraction of the short-lived transients decays much faster with time.

In short, an isolated transient that lives for longer than a trapping time moves stars as we calculated in \S\ref{sec:trapping_kernel}. Such a transient carries half of the stars within $J_\mathrm{trap}$ of its corotation across the resonance, and leaves the other stars where they were. The migration that builds up over many transients has the predicted rms, and the distribution of $\delta J_\varphi$ remains far from Gaussian until the stars have encountered about ten transients.

We also repeated the experiment with transients that live for $0.25$, $0.5$, $0.85$ and $3.5$ trapping times (not shown). Transients that live for $0.85\,t_\mathrm{trap}$ or longer move the stars as in Figure~\ref{fig:spiral_kernel}(a). At $\tau = 0.5\,t_\mathrm{trap}$ the diagonal of panel (a) is still clear and still ends at $J_\mathrm{trap}$, but at $\tau = 0.25\,t_\mathrm{trap}$ only about half as many stars lie on it, and it ends at $0.75\,J_\mathrm{trap}$. The crossover between the trapping and the quasilinear regimes therefore lies between a quarter and a half of a trapping time. A. Cheng \& C. Hamilton (in prep.) follow a single transient through this crossover in more detail, and at larger amplitudes.

\textit{Application to the Milky Way}.
This experiment suggests two things about trapping-regime transport in the Milky Way. Firstly, it is possible for trapping at corotation to produce a lot of migration while driving almost no heating. Almost all of the heating in the experiment happens at the outer Lindblad resonances of the transients that corotate inside $7$\,kpc: a transient whose Lindblad resonances lie outside the band of stars may change the angular momenta of the stars by about $100\,\mathrm{kpc\,km\,s^{-1}}$ rms, but changes their radial actions by only a few tenths of $1\,\mathrm{kpc\,km\,s^{-1}}$. Over the whole sequence of forty transients in our experiment, $\mathrm{rms}\,\delta J_R$ never exceeded $6$ per cent of $\mathrm{rms}\,\delta J_\varphi$, a heating-to-migration ratio comparable to that driven by the ISM (\S\ref{sec:ism}). Secondly, however, this pristine trapping-driven transport proceeds very slowly. To see why, suppose we set $\mathrm{rms}\,\delta J_\varphi$ equal to the observed $620\,\mathrm{kpc\,km\,s^{-1}}$ in equation~\eqref{eqn:spiral_rms}, with $J_\mathrm{trap} = 158\,\mathrm{kpc\,km\,s^{-1}}$. Then we find that transients must carry each star across their corotation resonances $p\mathcal{R}t \simeq 11$ times. With $p = 0.14$, as in this experiment, eleven crossings require about eighty transients. Each of these transients must live for longer than a trapping time of $790$\,Myr, and no two of them may overlap. Eighty such transients cannot fit into the $6$\,Gyr over which the observed migration built up. Isolated trapping by spirals of this amplitude ($\eta = 0.01$) therefore cannot supply the observed migration. However, the number of transients needed falls steeply with amplitude, as $\eta^{-3/2}$, so stronger spirals might supply the observed migration. We discuss this further in  \S\ref{sec:MW_anchor}.

\section{The Milky Way}
\label{sec:MW_anchor}

Measurements of orbital heating have been used to constrain the perturbation history of the Galactic disc for decades. Radial migration measurements, only made possible in recent years thanks to surveys like Gaia and APOGEE, are increasingly being used for the same purpose. It turns out that the \textit{combination} of radial heating and migration measurements tends to strengthen constraints on transport mechanisms---particularly because together they raise the question of `\textit{why is the Galactic disc so cool?}' given that it has undergone so much migration (equation~\eqref{eqn:ratio}). Each application in \S\S\ref{sec:White_Noise_Regime}--\ref{sec:Nonlinear_Regime} was compared with the Milky Way on its own terms as we went along, and we collect some of those important results in Table~\ref{tab:mechanisms}. Here, we put the different scenarios side by side, and see what we can learn from them about our Galaxy's dynamical history.

\begin{table*}
    \caption{Summary of the results of \S\S\ref{sec:White_Noise_Regime}--\ref{sec:Nonlinear_Regime}. The indices $(\alpha_\varphi,\alpha_R)$ are those of the diffusion coefficients \eqref{eqn:Dphiphi_power} and \eqref{eqn:DRR_power}. The laws $\mathrm{rms}\,\delta J_\varphi(t)$ and $\sigma(t)$ are \eqref{eqn:rms_deltaJphi_approx} and \eqref{eqn:sigma_power}, or \eqref{eqn:spiral_rms} for isolated spirals. The impulsive ratios are \eqref{eqn:impulsive_ratio_general} at $\sigma = 40\,\mathrm{km\,s^{-1}}$, and the ISM ratio is the saturated value of \S\ref{sec:ism}. For isolated spirals the ratio is the largest value that we measured in the experiment of \S\ref{sec:spiral_structure}. For populations of spirals we give the range of ratios that we found in \S\ref{sec:MW_numerical} for the populations that produce the observed migration.}
    \label{tab:mechanisms}

        \small
        \begin{tabular}{lccccc} \hline
            Perturbation & Regime & $(\alpha_\varphi,\alpha_R)$ & $\mathrm{rms}\,\delta J_\varphi(t)$ & $\sigma(t)$ & $\mathrm{rms}\,\delta J_R / \mathrm{rms}\,\delta J_\varphi$ \\
            \hline
            Fuzzy dark matter (\S\ref{sec:white_noise_examples}) & impulsive & $(0,1)$ & $t^{1/2}$ & $t^{1/2}$ & $0.22$ \\
            Subhaloes (\S\ref{sec:dm-substructures}) & impulsive & $(0,1)$ & $t^{1/2}$ & $t^{1/2}$ & $0.22$ \\
            Compact clouds (\S\ref{sec:dm-substructures}) & impulsive & $(-\tfrac12,\tfrac12)$ & $t^{1/3}$ & $t^{1/3}$ & $0.15$ \\
            Interstellar medium (\S\ref{sec:ism}) & quasilinear & $(0,1)\to(-\tfrac12,-\tfrac12)$ & $t^{1/2}\to t^{2/5}$ & $t^{1/2}\to t^{1/5}$ & $0.054$ \\
            Transient spirals, isolated, $\tau \gtrsim t_\mathrm{trap}$ (\S\ref{sec:spiral_structure}) & trapping & --- & $t^{1/2}$ & --- & $\leq 0.06$ \\
            Transient spirals, populations (\S\ref{sec:MW_numerical}) & all three & --- & --- & --- & $0.05$--$0.18$ \\ \hline
        \end{tabular}
\end{table*}

\subsection{Analytic arguments}
\label{sec:MW_analytic_arguments}

First of all, impulsive kicks on their own drive transport that is too warm compared with observations. In \S\ref{sec:White_Noise_Regime} we showed that impulsive kicks with no preferred direction drive heating and migration in a ratio that depends only on the velocity dispersion of the stars, whatever the perturbers that deliver the kicks (equation~\eqref{eqn:impulsive_ratio}). For stars with a velocity dispersion $\sigma = 40\,\mathrm{km\,s^{-1}}$ at the Solar radius the ratio is $\mathrm{rms}\,\delta J_R / \mathrm{rms}\,\delta J_\varphi = 0.22$ \eqref{eqn:impulsive_ratio_number}, about twice the observed ratio \eqref{eqn:ratio}. Compact clouds that move slowly compared with the stars give a ratio of $0.15$ (equation~\eqref{eqn:impulsive_ratio_general} with $\alpha_R = 1/2$), which is still half as large again as the observed ratio. Anisotropy does not rescue this situation; even perturbers that kicked stars only in the azimuthal direction would give $0.18$ at the same $\sigma$. To see this, set $k_R = 0$ in equation~\eqref{eqn:D_RR_impulsive}: in a flat rotation curve the azimuthal kicks already supply a fraction $\gamma^2/(1+\gamma^2) = 2/3$ of the heating, so the ratio \eqref{eqn:impulsive_ratio} falls only by a factor $\sqrt{2/3}$. Such perturbers can therefore be a contributor to Galactic transport, but \textit{cannot dominate} the migration.

Next, ISM fluctuations are unique in that we genuinely do have a good idea of their statistics \citep{modak2025characterizing}. They drive cool transport (likely the coolest of any realistic fluctuation, undershooting the observed ratio \eqref{eqn:ratio} by $\sim 50$ per cent), but cannot be the whole story, since we found in Figure~\ref{fig:ism_prediction} that a present-day ISM is capable of driving only a quarter of the observed migration and a seventh of the heating.

Let us take the ISM results as given and ask what the other transport mechanisms must supply, under the idealized assumption that they are completely uncorrelated with the ISM. The changes in angular momentum that two unrelated mechanisms give a star are independent and have zero mean, so they add in quadrature:
\begin{equation}
  [\mathrm{rms} \, \delta J_\varphi]^2_\mathrm{observed} = [\mathrm{rms} \, \delta J_\varphi]^2_\mathrm{ISM} + [\mathrm{rms} \, \delta J_\varphi]^2_\mathrm{other}.
  \label{eqn:quadrature_Jphi}
\end{equation}
Using the observed migration \eqref{eqn:rmsJphi} and the $171\,\mathrm{kpc\,km\,s^{-1}}$ that the present-day ISM drives in $6$\,Gyr, we find
\begin{equation}
    [\mathrm{rms}\,\delta J_\varphi]_\mathrm{other} \simeq 596\,\mathrm{kpc\,km\,s}^{-1}.
    \label{eqn:rms_dJphi_other}
\end{equation}
The changes in radial action do not add in quadrature. At most they add linearly (i.e., the velocity dispersions add in quadrature):
\begin{equation}
  [\mathrm{rms} \, \delta J_R]_\mathrm{observed} \lesssim [\mathrm{rms} \, \delta J_R]_\mathrm{ISM} + [\mathrm{rms} \, \delta J_R]_\mathrm{other}.    \label{eqn:rms_dJR_add}
\end{equation}
The sum is an upper limit because the ISM heats stars more slowly once another mechanism has already heated them \eqref{eqn:ism_DRR}. Using the $9\,\mathrm{kpc\,km\,s^{-1}}$ that the ISM drives on its own, we get
\begin{equation}
   [\mathrm{rms}\,\delta J_R]_\mathrm{other} \gtrsim 54\, \mathrm{kpc\,km\,s}^{-1}.
    \label{eqn:rms_dJR_other}
\end{equation}
Thus, even accounting for the ISM we require other mechanisms to dominate the transport and to drive a ratio of $[\mathrm{rms}\,\delta J_R / \mathrm{rms}\,\delta J_\varphi]_\mathrm{other} \simeq 0.1$. We just argued that impulsive kicks from subhaloes or the like cannot achieve this; the most obvious remaining candidates are the Galactic bar and spiral structure.

We excluded the bar in \S\ref{sec:assumptions} by assumption rather than by argument. However, it is still possible to estimate its contribution to radial transport. A decelerating bar sweeps its corotation resonance outwards and drags trapped stars with it at nearly fixed $J_R$ \citep{Chiba2021-cc}. The angular momentum a dragged star gains is set not by the island half-width but by how far the resonance moved: for a sweep of corotation from $\sim5$ to $\sim7$\,kpc that is $\Delta J_\varphi \simeq \Delta R_\mathrm{CR}V \simeq 440\,\mathrm{kpc\,km\,s^{-1}}$, comparable to the whole of the observed migration \eqref{eqn:rmsJphi}. The problem is that this transport is limited to those stars that get trapped in the bar's resonance---taking a trapped fraction near the Sun of a few per cent to $\sim10$ per cent \citep{Chiba2021-cc,Chiba2022-qt}, the bar would change the population rms $\delta J_\varphi$ at the level of $\sim 100\,\mathrm{kpc\,km\,s^{-1}}$, much less than the observed number.

Let us finally turn, then, to spiral structure. We know that spirals can drive cold transport: corotation trapping by a single, long-lived spiral moves stars in $J_\varphi$ at nearly fixed $J_R$ (\S\ref{sec:spiral_structure}). However, clean, cold trapping behaviour is only possible for spirals that are sufficiently open ($ka\lesssim 1$), and that have corotation islands that do not overlap with either their own ultraharmonic resonances (UHR) or any resonances of other rotating patterns in the Galaxy. This puts strong constraints on how effective trapping can actually be when applied to real galactic discs over a finite time.

For instance, equation~\eqref{eqn:UHR_overlap} tells us that UHR overlap is only avoided if $\eta \lesssim 1/(4m^2)$, which bounds the corotation island half-width \eqref{eqn:island_half_width} at $J_\mathrm{h} \lesssim (\sqrt{2}/2m)\,J_\mathrm{CR}$. If the mean number of times a star is carried across a resonance is $N = p\mathcal{R}t$, then equation \eqref{eqn:spiral_rms} tells us that trapping by such spirals can drive rms\,$\delta J_\varphi = 2J_\mathrm{trap}(N/3)^{1/2}$. Putting these two pieces of information together, and using $J_\mathrm{trap} = (2/\pi)J_\mathrm{h}$ (\S\ref{sec:trapping_kernel}), we find that for spiral trapping to produce the observed migration \eqref{eqn:rmsJphi} at the Solar circle (or even the non-ISM part of it, \eqref{eqn:rms_dJphi_other}), each star needs $N \gtrsim N_\mathrm{min} \simeq 0.45\,m^2$ crossings even at the largest allowed amplitude---at least two for a two-armed pattern, and seven for a four-armed one. Furthermore, this needs to happen across a large part of the disc (say $\sim 8$\,kpc) in $6$\,Gyr. Whether the spirals can deliver so many crossings without overlapping one another depends sharply on $m$. Drawing corotation radii uniformly over $4$--$12$\,kpc and peak epochs uniformly over the $6$\,Gyr, we find that a two-armed population at the largest allowed amplitude needs only eight transients, of which $0.8$ are alive (within a trapping time of their peak) at any moment, and that their islands overlap \eqref{eqn:pattern_overlap} during only $\sim 20$ per cent of the run, leaving overlap-free stretches of $\sim 3$\,Gyr. A four-armed population at its own largest allowed amplitude needs sixty-five transients, keeps seven alive at once, and has overlapping islands $\sim 98$ per cent of the time. Weaker spirals (lower $\eta$) make matters worse in either case, because the number of them that need to be alive at once grows as $\eta^{-2}$ whereas their island widths only change weakly, like $\eta^{1/2}$: by $\eta = 0.02$ the two-armed islands overlap essentially all of the time.

Isolated corotation trapping can therefore supply all of the observed migration, but only in a narrow corner of parameter space: it likely requires two-armed spirals that are close to the largest amplitude allowed by the criterion of no ultraharmonic overlap. Away from that corner some overlap-driven heating is unavoidable, though this is not necessarily a problem for reproducing the observations, since the data allow for some amount of heating. Also, this constraint does not apply to transients that live for much less than a trapping time. Such transients may overlap, because each of them disappears before the stars that it moves can complete a libration.

To summarize, what spirals do to the disc depends on which of the three regimes of \S\ref{sec:demonstration} their transients fall into. For a star near corotation the coherence time of a transient is its lifetime $\tau$ \eqref{eqn:spiral_tcoh}. A transient with $\tau \lesssim t_k = \pi/\kappa$ therefore kicks such a star impulsively, and by the first argument of this section we expect transport that is too warm. A transient with $\tau \gtrsim t_\mathrm{trap}$ can migrate stars at almost no cost in heating, but only if it stays isolated, which we have just seen is difficult to arrange. A transient of intermediate lifetime is in the quasilinear regime. It migrates stars near its corotation radius but heats them only near its Lindblad resonances (\S\ref{sec:Quasilinear_Regime}), so the heating that accompanies the migration depends on how strong the arms are at their Lindblad resonances compared with corotation. We know neither this radial shape nor the lifetimes of the spirals in the Galaxy, so we now turn to numerical experiments.

\subsection{Numerical experiments}
\label{sec:MW_numerical}

Here, we measure the heating and migration driven by spiral structure in numerical experiments with transients from each of the three regimes. Our aim is modest: we know too little about the spirals that the Galaxy has hosted to claim that we can model them accurately, so we ask only whether any sensible population of spirals produces the observed migration and the observed heating
together.

\subsubsection{Populations of transient spirals}
\label{sec:MW_setup}

In each experiment we integrated the orbits of $4000$ test stars in the plane of the disc for $6$\,Gyr. We spread their guiding radii uniformly between $4$ and $12$\,kpc, so that every transient has stars near its corotation radius, and gave them the Schwarzschild distribution of radial actions of \S\ref{sec:spiral_structure}, which has a radial velocity dispersion of $9\,\mathrm{km\,s^{-1}}$ at $8$\,kpc. We perturbed these stars with a population of $N_\mathrm{sp}$ transient spirals of the form \eqref{eqn:spiral_density}, each with a pitch angle of $25^\circ$, the radial width $\zeta = 0.5$ and a random phase. We chose the corotation radius of each transient at random between $4$ and $12$\,kpc. The amplitude of a transient rises and falls as $\exp[-(t-t_\mathrm{pk})^2/2\tau^2]$, where $\tau$ is its lifetime and $t_\mathrm{pk}$ is the time of its peak. We chose the peak times at random over the $6$\,Gyr of the experiment, extended at each end by three times the longest lifetime in the population. All the transients of a population have arms of the same overdensity, which we measure relative to a disc whose surface density is $45\,M_\odot\,\mathrm{pc^{-2}}$ at $8$\,kpc and falls as $R^{-3/2}$, as the arms \eqref{eqn:spiral_density} do apart from their Gaussian patch. For example, an overdensity of $31$ per cent corresponds to an amplitude $\eta = 0.03$ \eqref{eqn:spiral_envelope} for a two-armed transient that corotates at $8$\,kpc, and to half of that amplitude for a four-armed transient. We ran every population ten times, each time with a new random choice of transients and stars, and we call each of these runs a \textit{realization} of the population.

The populations differ in the number of arms, in the overdensity of the arms and above all in the lifetime $\tau$. For a star near corotation, the coherence time of a transient is its lifetime \eqref{eqn:spiral_tcoh}, so we chose three lifetimes, one for each regime of \S\ref{sec:demonstration}. Firstly, we consider \textit{short-lived} transients with $\tau = \tau_0/4$, where $\tau_0 \equiv 2\pi/\pattern$ is the rotation period at the corotation radius of the transient. This lifetime is $0.7\,t_k$ \eqref{eqn:t_k}, so the short-lived transients lie just inside the impulsive regime \eqref{eqn:white_noise_def}. A swing-amplified wave lasts about this long \citep{hamilton2026radial}. Secondly, we consider transients of \textit{intermediate} lifetime, $\tau = t_\mathrm{trap}/2$, where $t_\mathrm{trap}$ is the trapping time \eqref{eqn:t_lib_CR} of the transient itself. This lifetime is between $0.4$ and $1.6$ rotation periods for the overdensities that we consider, which places these transients in the quasilinear regime \eqref{eqn:quasilinear_def}, close to its boundary with the trapping regime. The groove mode of Appendix~\ref{sec:SB02} lasts for a similar fraction of its own trapping time (Figure~\ref{fig:sb02_envelope}b). Finally, we consider \textit{long-lived} transients with $\tau = 2\,t_\mathrm{trap}$, which is between about $2$ and $8$ rotation periods. These transients are in the trapping regime \eqref{eqn:nonlinear_def}. We use $N_\mathrm{sp} = 32$ transients for the two longer lifetimes and $N_\mathrm{sp} = 128$ for the short-lived transients, because each short-lived transient is present for much less time.

After $6$\,Gyr, we measure the rms changes in the angular momentum and in the radial action of the stars that start with guiding radii between $7$ and $9$\,kpc. Because the stars are test particles (Simplification 2), the stars outside this range do not affect these results. Before we measure either quantity we average the actions of each star over $335$\,Myr, because the actions of a star oscillate while a transient is present. We compare the results with the observed migration \eqref{eqn:rmsJphi} and the observed heating \eqref{eqn:rmsJR}. We note that this comparison is a crude one, as we have made no attempt to account for the complex selection effects that underlie the observations, whereas a proper comparison would forward-model the observed sample from the simulated stars. Unless we say otherwise, the experiments below contain no ISM contribution.

\begin{figure*}
    \centering
    \includegraphics[width=0.99\textwidth]{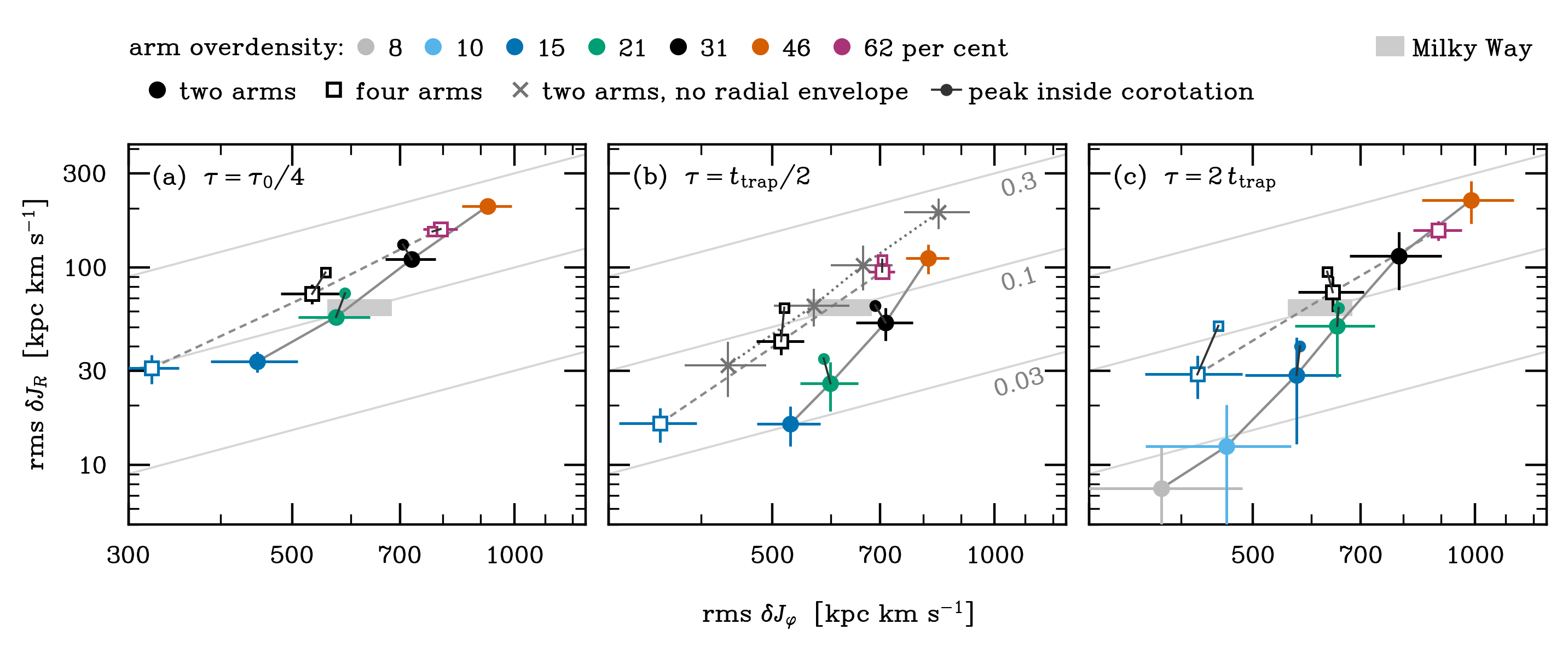}
    \caption{Heating as a function of migration after $6$\,Gyr driven by populations of transient spirals. In the panel labels, $\tau$ is the lifetime of the transients, $\tau_0$ is the rotation period at corotation and $t_\mathrm{trap}$ is the trapping time \eqref{eqn:t_lib_CR}. The horizontal axis is the rms $\delta J_\varphi$ and the vertical axis is the rms $\delta J_R$ of the stars that start with guiding radii between $7$ and $9$\,kpc. Each large symbol and its bars are the mean and standard deviation of ten realizations. Colours give the perturbation strength (measured as the peak overdensity of the spiral) and lines join the results of populations that differ only via this overdensity. Grey crosses show the result of dropping the radial envelope, with arms of $12$, $18$, $23$ and $35$ per cent overdensity from left to right. Small symbols without bars show what happens when we replace the envelope centred on corotation with a more realistic one that peaks inside corotation; each is the mean of five realizations. Grey diagonal lines mark the constant ratios $\mathrm{rms}\,\delta J_R/\mathrm{rms}\,\delta J_\varphi = 0.03$, $0.1$ and $0.3$, and the grey box is the Milky Way measurement \eqref{eqn:rmsJphi}--\eqref{eqn:rmsJR}.}
    \label{fig:spiral_tracks}
\end{figure*}

\subsubsection{Heating and migration}
\label{sec:MW_results}

In Figure~\ref{fig:spiral_tracks} we plot the heating and migration achieved after $6$\,Gyr in these experiments, with one panel for each lifetime and one symbol for each population. The Milky Way observations are shown with a grey box. In every panel, we see that stronger arms migrate the stars further and heat them much more. Each line therefore crosses the observed migration \eqref{eqn:rmsJphi} at one overdensity. This overdensity is about $20$ per cent for two-armed transients and $30$--$45$ per cent for four-armed transients, whatever the lifetime. In both cases the corresponding dimensionless amplitude is $\eta \simeq 0.02$.

The amount of heating that accompanies this migration depends on the lifetime and on the number of arms. At the observed migration it ranges from about half of the observed heating \eqref{eqn:rmsJR}, for two-armed transients of intermediate lifetime, to about one and a half times the observed heating, for four-armed short-lived transients. The observed heating therefore lies within the range that these populations span. Moreover, with our Gaussian patch at least one of the two lines passes through the grey box at each lifetime; in \S\ref{sec:MW_conclusions} we show that this depends on the radial shape of the arms. From panel (a) we see that two-armed short-lived transients can produce the observed migration and the observed heating together, and from panels (b) and (c) we see that four-armed transients of intermediate or long lifetime can do the same.

The differences between the results for various lifetimes $\tau$ agree with the arguments of \S\ref{sec:MW_analytic_arguments}. Namely, for a fixed number of arms, the short-lived transients heat the stars more at the observed migration than the transients of either longer lifetime do, by a factor of between $1.4$ and $2.3$. The short-lived transients are nearly impulsive, and at every overdensity, their ratio of heating to migration is about half of the impulsive ratio \eqref{eqn:impulsive_ratio}, evaluated at the mean radial action that the stars have reached. (We do not expect the full impulsive ratio, because the lifetime of these transients is not \textit{much} shorter than $t_k$.)

A transient that lives for longer than $t_k$ heats stars mainly near its Lindblad resonances (\S\S\ref{sec:Quasilinear_Regime} and \ref{sec:spiral_structure}), where the arms of our transients are about five times weaker than at corotation. As we anticipated in \S\ref{sec:MW_analytic_arguments}, the heating at a given migration should therefore depend on how far the arms extend from corotation. To test this idea we replaced the two-armed transients of intermediate lifetime by spirals that have no radial envelope at all (grey crosses in Figure~\ref{fig:spiral_tracks}(b)). These spirals produce the observed migration with arms of nearly the same overdensity, but they heat the stars nearly three times as much.

The number of arms matters for a related reason. At a given amplitude $\eta$ the corotation island of a four-armed transient is as wide as that of a two-armed transient, but its ultraharmonic and Lindblad resonances lie half as far from corotation. With $\eta \simeq 0.02$ the island of a two-armed transient stays clear of its ultraharmonic resonances, since $4m^2\eta \simeq 0.3$ in the criterion \eqref{eqn:UHR_overlap}, whereas the island of a four-armed transient reaches them ($4m^2\eta \simeq 1.3$). We suspect that this overlap is why four-armed transients of intermediate or long lifetime heat the stars about twice as much as two-armed transients do at the same level of migration, but we have not tested this explanation.

\begin{figure*}
    \centering
    \includegraphics[width=0.99\textwidth]{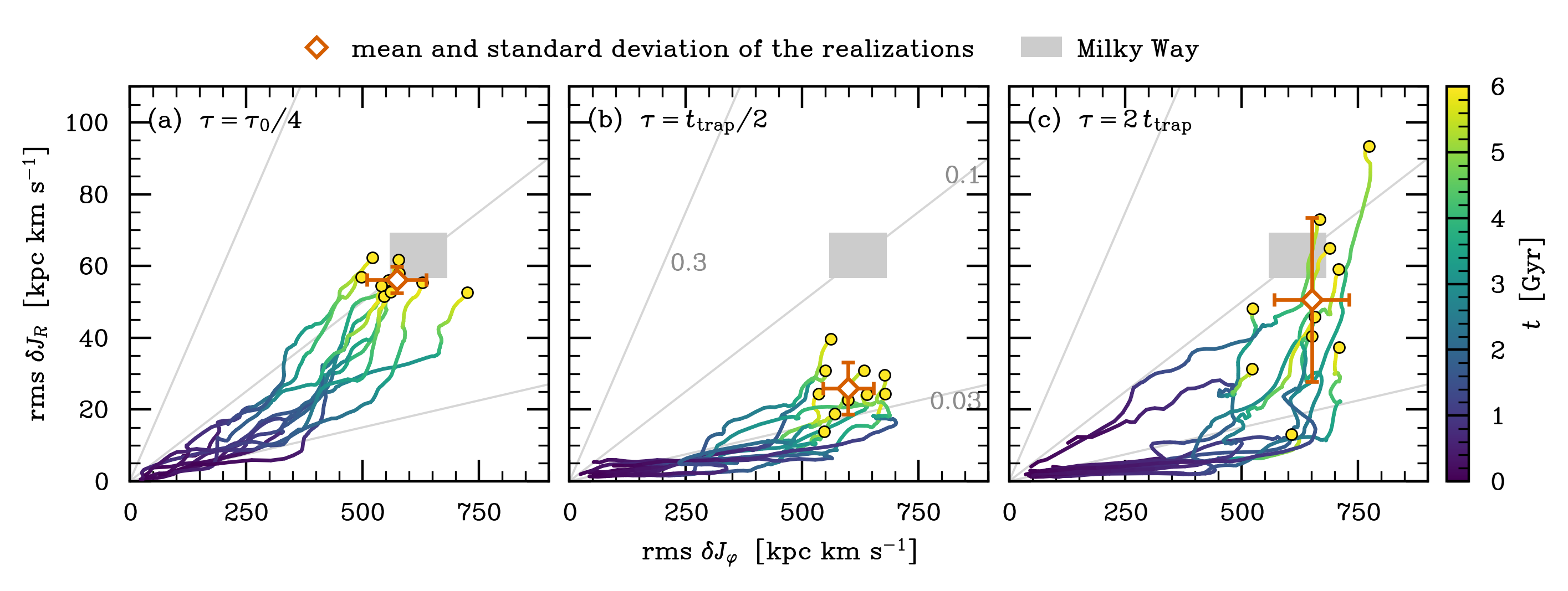}
    \caption{Histories of the ten individual realizations for three populations taken from Figure~\ref{fig:spiral_tracks}. These are all with two arms of $21$ per cent overdensity but differ in their lifetimes $\tau$. The axes are the same as those of Figure~\ref{fig:spiral_tracks} but on a linear scale. Each line shows one realization evolving from $t = 0$ to $6$\,Gyr, coloured by time, and circles mark the result at $6$\,Gyr. The vermilion diamond and its bars are the mean and the standard deviation of the ten circles.}
    \label{fig:spiral_realizations}
\end{figure*}

These results are averages over ten realizations, whereas individual realizations may exhibit significant scatter about this average. To illustrate this, in Figure~\ref{fig:spiral_realizations} we plot the history of every realization of three populations, one of each lifetime, all with two arms and $21$ per cent overdensities. Strikingly, in  panel (c) we see that the realizations of long-lived spirals end with anything between a fifth of the observed heating and one and a half times it. A given realization involves only about ten long-lived transients, so the outcome depends on where and when those few transients happen to fall. This is a humbling reminder that our (ensemble-averaged) theory may be ill-equipped to describe what happened in the single realization that is the Milky Way's last $6$\,Gyr, if long-lived spirals are responsible (see also \citealt{roule2025long}).

\begin{figure*}
    \centering
    \includegraphics[width=0.99\textwidth]{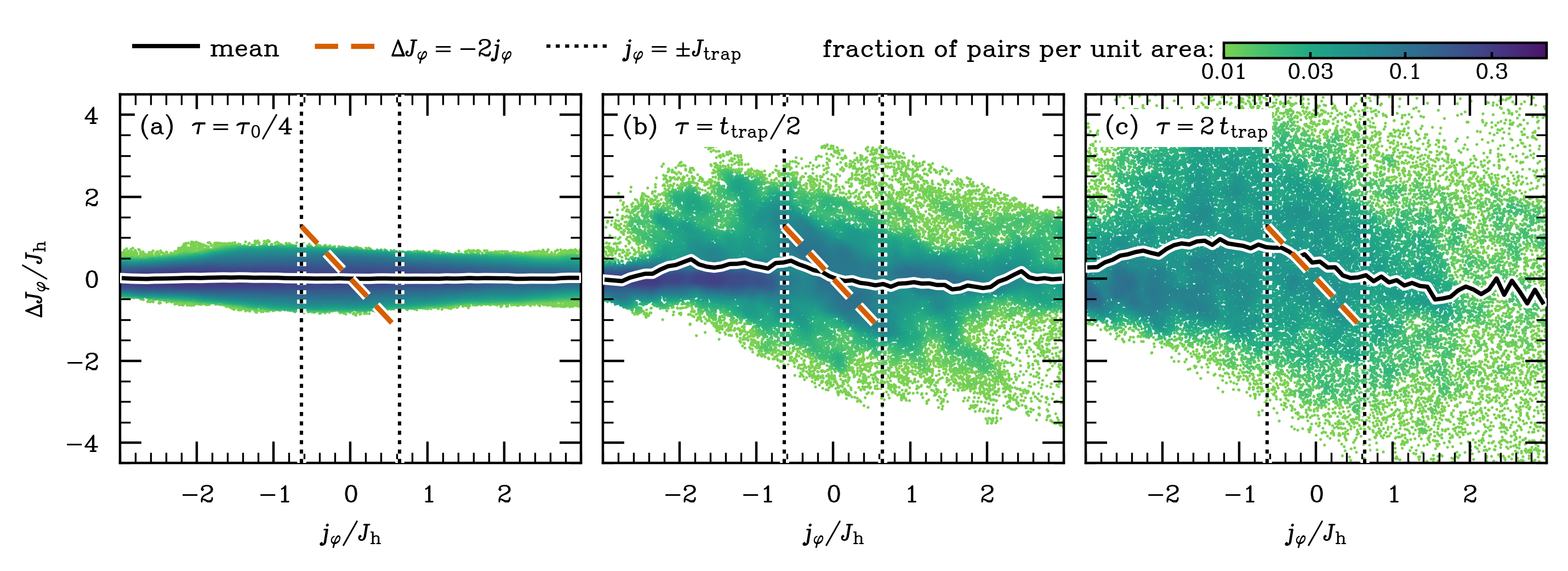}
    \caption{As in Figure \ref{fig:spiral_kernel}(a), except analysing the simulations of Figure~\ref{fig:spiral_realizations} (focusing on just one realization from each panel of that figure). Each point corresponds to one star-transient pair during that realization. We plot the change $\Delta J_\varphi$ in the angular momentum of the star between $1.5\tau$ before and $1.5\tau$ after the peak of the transient, as a function of the distance $j_\varphi = J_\varphi - J_\mathrm{CR}$ of the star from corotation at the earlier time. The colour of a point gives the fraction of the pairs in its panel per unit area of this plane. The black line is the mean of $\Delta J_\varphi$ in bins $0.1\,J_\mathrm{h}$ wide.}
    \label{fig:mw_trapping}
\end{figure*}

Finally, it is interesting to ask whether any of these transients actually trapped stars as the isolated transients of \S\ref{sec:spiral_structure} did. In Figure~\ref{fig:mw_trapping} we repeat the measurement of Figure~\ref{fig:spiral_kernel}(a) and (b) for one realization of each population from Figure~\ref{fig:spiral_realizations}. From panel (a) we see that a short-lived transient changes the angular momentum of a star by a small amount that does not depend on how far the star is from corotation, as in Figure~\ref{fig:spiral_kernel}(b). From panel (b) we see that a transient of intermediate lifetime carries some stars across its corotation resonance, since these stars lie along the dashed line, but that it leaves many others far from that line, and that many $\Delta J_\varphi$ measurements far exceed $J_\mathrm{h}$ in magnitude. These trends are exacerbated further in panel (c), even though these transients live for two trapping times. The reason is that these longer-lived transients are not isolated: in the example of panel (c), about five of them exist (within $\sim \tau$ of their own peaks) at any given time during the simulation, and several of them tend to have overlapping corotation islands \eqref{eqn:pattern_overlap}. The stars then move among overlapping resonances, as we anticipated in \S\ref{sec:spiral_structure}, and both heating and migration can be rather violent.

Our experiments here are far from exhaustive, but none of our populations lies in the `narrow corner' of parameter space described in \S\ref{sec:MW_analytic_arguments}, where isolated trapping could supply all of the observed migration.

\subsubsection{The interstellar medium}
\label{sec:MW_limitations}

So far the experiments have contained no ISM. To add it, we repeated five realizations of five populations of intermediate lifetime with the random kicks of the present-day ISM \citep{wintergranic2026stochastic}. For these kicks we used the coefficients \eqref{eqn:ism_Dpp}--\eqref{eqn:ism_DRR} at the guiding radius of each star \citep{modak2026interstellar, mcmillan2017mass}. We then doubled the density fluctuations of the ISM and repeated the same realizations. At the observed total migration the present-day ISM raises the heating by about $4\,\mathrm{kpc\,km\,s^{-1}}$ and the stronger ISM raises it by about $5\,\mathrm{kpc\,km\,s^{-1}}$, whether the transients have two arms or four. Both amounts are smaller than the heating that the same ISM drives on its own, as we expected from \eqref{eqn:rms_dJR_add}, and both are small compared with the differences between the populations. The simple contributions from the ISM that we have modelled therefore change none of the results above.

\subsubsection{Conclusions}
\label{sec:MW_conclusions}

We conclude two things from these experiments, and both are qualitative. Firstly, transient spirals can produce the observed migration and the observed heating together. Populations whose arms have overdensities of $20$--$45$ per cent produce the observed migration in $6$\,Gyr, and they heat the stars by between half and nearly twice the observed amount. Secondly, the experiments do not tell us which of these populations, if any, resembles the spirals of the Galaxy. The heating at a given migration depends on the lifetime of the transients, on their number of arms and on the radial shape of their arms. We know none of these properties well, and the heating also differs by tens of per cent between realizations of one population. The populations that match both observed values are therefore examples, not a model of the Galaxy.

On the other hand, our experiments have four limitations, each of which could move the populations of Figure~\ref{fig:spiral_tracks} relative to the grey box. Firstly, the corotation radii of the transients lie only between $4$ and $12$\,kpc, so the migration grows more slowly than it would if the transients covered a wider range of radii. Secondly, real transients need not be strongest at their corotation radii. The groove mode of Appendix~\ref{sec:SB02}, for example, is strongest near its inner ultraharmonic resonance (Figure~\ref{fig:sb02_envelope}c). We therefore repeated our experiments with a radial envelope that peaks there, which fits unstable spiral modes in $N$-body discs (C. Hamilton, in prep.), and gave it the same amplitude at corotation as our Gaussian patch. The migration did not change, but the heating at the observed migration rose by between a tenth and a half (small symbols in Figure~\ref{fig:spiral_tracks}), so that short-lived transients with either two or four arms heat the stars more than observed. Thirdly, the stars drift. With our Gaussian patch the mean angular momentum of the stars that start between $7$ and $9$\,kpc rises by between $80$ and $250\,\mathrm{kpc\,km\,s^{-1}}$ at the observed migration, and this drift is part of the rms change that we compare with the observed migration. The drift depends on how the strength of the transients varies with radius \eqref{eqn:drift_diffusion_relation}, which we do not know. Finally, our short-lived transients rotate rigidly, whereas a swing-amplified wave shears as it grows and decays.

In summary, we believe that transient spirals that are concentrated about their own corotation radii are the most likely explanation of much of the observed transport in the Milky Way, perhaps with some help from an interstellar medium that was more vigorous at earlier epochs than it is today.
\section{Discussion}
\label{sec:Discussion}

So far in this paper, we have built a radial transport theory (\S\ref{sec:formalism}), developed and applied it in three dynamical regimes (\S\S\ref{sec:White_Noise_Regime}--\ref{sec:Nonlinear_Regime}), and proposed an explanation of the measured radial transport in the Milky Way (\S\ref{sec:MW_anchor}). In this section, we put our results into their broader context. We begin in \S\ref{sec:limitations} by discussing our theory's key limitations. Then in \S\ref{sec:methodology} we comment on the ways in which transport measurements can be inferred from Milky Way data, before relating our work to prior theoretical literature in \S\ref{sec:Literature}.

\subsection{Limitations}
\label{sec:limitations}

Our theory takes a prescribed, statistical description of the fluctuating potential and returns the transport of a stellar population through it. It does not predict the fluctuations themselves: for instance, it cannot say how strong spiral structure ought to be in a given galaxy, nor how long individual patterns ought to live. This is not necessarily a problem: diffusion proceeds in the same way for test particles as for self-gravitating ones, provided the correct `dressed' spectrum of potential fluctuations is supplied (see Simplification 2 in \S\ref{sec:assumptions}, and also Appendix~\ref{app:friction}). However, calculating that dressed spectrum from first principles is not at all trivial \citep{laval1983breakdown,Toomre1991-spiral,fouvry2015secular}.

A second important limitation of our theory is more elementary. Our framework presumes that a star's history can be described statistically, as a sequence of events drawn from a transition density. There are scenarios where this is clearly not true. Probably the most important for understanding the Milky Way is transport due to the Galactic bar. A decelerating bar traps stars in its resonances and then \textit{drags} them through action space \citep{Chiba2021-cc, Chiba2020-th, Chiba2022-qt}. Our theory does not account for this coherent dragging. On the other hand, this does not mean our theory is useless when bars and other very long-lived patterns (e.g., quasi-stationary grand-design spirals) are present. If two such patterns coexist---a bar and a spiral, or spirals with different pattern speeds---and their resonances overlap, the trapped orbits become chaotic, the coherent dragging is destroyed \citep{Minchev2010-la}, and transport can be treated statistically once more.

Our theory also presumes that successive fluctuations are statistically independent, as does every diffusive treatment of disc evolution (e.g., BL88). The clearest counterexample is the Sellwood--Carlberg groove instability cycle, in which each transient spiral scars the distribution function at its own resonances, and those scars seed the next instability at related locations and frequencies \citep{sellwood2014transient, Sellwood2019-gb, Sellwood2020-ao}. The mechanisms that we have studied separately may also affect one another. For example, the spiral arms of a real disc galaxy often organize its ISM, whereas the ISM that \citet{modak2026interstellar,modak2025characterizing} simulated lived in a galaxy with no stellar spiral. Subhalo impacts (and the stronger satellite impacts that we have neglected) could also excite transient spirals. We have not studied transport by fluctuations that depend on one another in these ways.

Our theory predicts averages over an ensemble of realizations of the fluctuating potential, whereas we wish to apply it to one galaxy, namely our own. The ensemble average describes a single galaxy only if the galaxy is `self-averaging,' which means that an average over the stars of the galaxy equals the average over the ensemble. Every kinetic theory of stellar systems that we know of assumes self-averaging \citep{chandrasekhar1941statistical, Binney1988-zy, hamilton2024kinetic}. To our knowledge no theory predicts from first principles how well a given system self-averages.\footnote{Large-deviation theory supplies a formalism for handling the non-self-averaging case \citep{feliachi2024dynamical}. Practical schemes for computing the fluctuations about the ensemble average have so far been tested against $N$-body simulations of homogeneous systems without collective effects \citep{elrhirhayi2026deterministic, elrhirhayi2026landau}.} On the one hand, the evolution of an isolated globular cluster can be extremely well described by its ensemble average \citep{tep2025krios}; on the other, isolated $N$-body discs that are only weakly stable can exhibit very large differences between realizations as the discs approach marginal stability (see Figure 9 of \citealt{roule2025long}). We do not know how important this issue is in real galaxies, the Milky Way in particular. Until a theory can predict how well a galaxy self-averages, the best approach seems to be to compare one's predictions with numerical simulations, as we have done throughout this paper. Clearly though, a system whose transport is dominated by a small number of strong kicks (e.g., from infalling satellites) is not a self-averaging one, which is why we excluded it from our theory in \S\ref{sec:assumptions}.

Next, we have developed our kinetic theory in action space, having assumed the populations of interest to be phase-mixed in angles, so our theory has nothing to say about angle-space structure (Simplification 4 in \S\ref{sec:assumptions}). This matters because a great deal of what Gaia has revealed lives in angle space: moving groups, ridges in the $(R, v_\varphi)$ plane, the $(z,v_z)$ phase spiral, etc. \citep{hunt2025milky}. Some of these features are generated by the very perturbations we have been discussing---for instance, a transient spiral leaves stars bunched in libration phase around its corotation resonance, not merely displaced in $J_\varphi$---and our framework averages that information away. Our predictions should therefore be compared only with quantities marginalized over angle, since comparing them with an unmixed sample risks attributing to transport what is really incomplete phase mixing.

There are also some smaller simplifications we have made that we believe could be worked around in the future. Most important is our neglect of vertical structure. As noted in \S\ref{sec:assumptions}, vertical motion can often be absorbed into a scalar suppression factor $\xi$ multiplying the diffusion tensor, and for the ISM fluctuations studied by \citet{modak2026interstellar} it is reasonable to take $\xi$ as multiplying every component equally. In that case, the inclusion of vertical structure rescales the transport without touching its action dependence, so that every scaling in this paper survives with a smaller prefactor. What breaks the argument is a $\xi$ that depends on the very dispersion that the transport is evolving \citep{lacey1984influence}. However, we believe a properly three-dimensional theory could be developed that would not suffer this shortcoming.

\subsection{Measuring transport from observations/simulations}
\label{sec:methodology}

We believe that whenever possible, it is better to use transport metrics like \eqref{eqn:rmsJphi} and \eqref{eqn:rmsJR} \textit{instead of} trying to `measure' diffusion coefficients like $D_{\varphi\varphi}$ and compare these to theory \citep{zhang2026enhanced}. One reason is that a transport calculation in the diffusive regime is always a convolution of the diffusion coefficients themselves with the distribution function, and other orbital quantities, each of which may have action- and time-dependence. To `read off' a diffusion coefficient from a transport measurement therefore requires a model for this action- and time-dependence (e.g., assuming $D_{\varphi\varphi}$ is constant and time-independent, or that $D_{RR}$ is proportional to $J_R$). As we have seen, these dependencies can be complicated and can change when we cross dynamical regimes (compare, for instance, the long and short wavelength results in \S\ref{sec:Quasilinear_Regime}). Another reason is that the transport may not be diffusive at all (\S\ref{sec:Nonlinear_Regime}). Disentangling data from models in this way is unarguably difficult when analysing observations, but is trivial when analysing simulations.

Observational studies of radial migration usually interpret their data via a one-dimensional Fokker--Planck equation in angular momentum alone. This approach was introduced by \citet{sanders2015extended} and has since been used by, e.g., \citet{Frankel2020-vy} and \citet{2025arXiv251209987Z}. In all these cases the authors write down an equation of the general form
\begin{equation}
    \frac{\p F_0}{\p t} = -\frac{\p}{\p J_\varphi}\bigg[A\,F_0
    - \frac{1}{2}\frac{\p}{\p J_\varphi}\big(D\,F_0\big)\bigg],
    \label{eqn:fokker_planck_1D_generic}
\end{equation}
where $F_0(J_\varphi, t) = 2\pi\int \md J_R\, f_0$ is the angular-momentum distribution, marginalized over radial action, and $A(J_\varphi)$ and $D(J_\varphi)$ are a drift and a diffusion coefficient. These authors then fit to the data the Green function of equation~\eqref{eqn:fokker_planck_1D_generic}, which is the probability that a star born at one guiding radius now lies at another guiding radius, and they assume that this Green function is Gaussian. We have two reservations about this procedure.

Our first reservation is that the diffusion approximation underlying an equation like \eqref{eqn:fokker_planck_1D_generic} need not be valid in the first place. For instance, if the migration results from SB02-style trapping at the corotation resonances of isolated, long-lived spirals (\S\ref{sec:spiral_structure}), the diffusion approximation becomes valid only after transients have carried each star across their resonances several times (Figure~\ref{fig:FP_ME_Convergence}). Until then the excess kurtosis of the Green function (that is, of the change $\delta J_\varphi$ in the angular momentum of stars of a single age) is of order unity. This excess kurtosis falls in inverse proportion to the age of the stars \eqref{eqn:trapping_kurtosis}. Measuring how the kurtosis of $\delta J_\varphi$ changes with age is therefore, in principle, a test of the idea of SB02. But equation~\eqref{eqn:fokker_planck_1D_generic} is clearly not valid for the younger cohorts of stars if such trapping is the main cause of migration. (In fact, even when equation~\eqref{eqn:fokker_planck_1D_generic} is valid, a Gaussian Green function solution to it is still only correct if the coefficients change little across its width (see equation~\eqref{eqn:green_function_pure_diffusion}), but this seems a minor concern in practice \citep{zhang2026enhanced}.)

Nevertheless, let us assume the diffusion approximation is valid---either because we look at older cohorts of stars, or we focus on non-trapping transport mechanisms. Then even in this case, we have a second reservation, concerning the calculation of the drift $A$. Following \citet{sanders2015extended}, the above authors simplify equation~\eqref{eqn:fokker_planck_1D_generic} by requiring that an exponential disc of scale length $R_\mathrm{d}$ stay unchanged, and therefore conserve its total angular momentum. For a diffusion coefficient $D$ that is independent of $J_\varphi$, this requirement gives the drift $A = -D/(2VR_\mathrm{d})$, where $V$ is the circular speed. We do think that $A$ and $D$ are related, but not in the way these authors have argued, as we now explain.

A real disc is not isolated, and therefore the angular momentum associated with $F_0$ is not conserved. The ISM, satellite galaxies, dark matter substructure and the Galactic bar are all `external' perturbations from the point of view of $F_0$, and the transport they drive far outstrips that due to the finite-$N$ noise of the disc alone (Appendix~\ref{app:friction}). Therefore we should start by modelling it with the diffusion equation in two action-space dimensions, \eqref{eqn:FP_general}, whose coefficients $A_i$ and $D_{ij}$ are related by \eqref{eqn:drift_diffusion_relation}. If we marginalize that equation over radial action we do indeed get an equation of the form \eqref{eqn:fokker_planck_1D_generic} for $F_0$, namely
\begin{equation}
    \frac{\p F_0}{\p t} = -\frac{\p}{\p J_\varphi}\bigg[\langle A_\varphi\rangle\,F_0
    - \frac{1}{2}\frac{\p}{\p J_\varphi}\big(\langle D_{\varphi\varphi}\rangle\,F_0\big)\bigg],
    \label{eqn:fokker_planck_1D}
\end{equation}
with
\begin{equation}
    \langle A_\varphi \rangle = \frac{1}{2}\bigg[\bigg\langle \frac{\p D_{\varphi\varphi}}{\p J_\varphi}\bigg\rangle + \bigg\langle \frac{\p D_{\varphi R}}{\p J_R}\bigg\rangle\bigg],
    \label{eqn:fokker_planck_1D_drift}
\end{equation}
where $\langle X \rangle(J_\varphi, t)$ is the phase space average \eqref{eqn:brackets} of a quantity $X$ over a narrow range of $J_\varphi$, as in \eqref{eqn:D_definition}, which is $2\pi\int \md J_R\, X f_0/F_0$, and $A_\varphi$ is the drift \eqref{eqn:drift_diffusion_relation}. But the angular momentum of this disc is \textit{not} conserved, and the coefficients are \textit{not} related in the way assumed by the authors above. What is more, the transport is inherently two-dimensional, not one-dimensional: although \eqref{eqn:fokker_planck_1D} is an equation for $F_0$ alone, its coefficients depend on the two-dimensional distribution $f_0$ through the averages $\langle\cdots\rangle$.\footnote{Nothing here depends on whether the stellar disc is significantly self-gravitating or not.} The first term in \eqref{eqn:fokker_planck_1D_drift} reduces to $(1/2)\,\p\langle D_{\varphi\varphi}\rangle/\p J_\varphi$ whenever $D_{\varphi\varphi}$ depends only weakly on $J_R$, which is the drift that \eqref{eqn:drift_diffusion_relation} demands in one dimension, while the second is nonzero whenever the fluctuations have power at the Lindblad resonances. So the drift is set not only by the fluctuations, through the gradient of the diffusion coefficient and the coupling between heating and migration, but also by the population itself, through the averages over $J_R$.

The stars in the experiments of \S\ref{sec:MW_numerical} do not conserve their total angular momentum, which rises by 5--7 per cent over 6\,Gyr in the three populations of Figure~\ref{fig:spiral_realizations}. More importantly, even if the stars conserved their total angular momentum exactly, only the mean change in angular momentum of all the stars together would be zero; the stars at any one radius could still drift inwards or outwards. For instance, two-armed transients of intermediate or long lifetime that are strongest inside their corotation radii (\S\ref{sec:MW_conclusions}) change the total angular momentum by less than one per cent. Yet the stars that start at 7--9\,kpc drift outwards by about $150\,\mathrm{kpc\,km\,s^{-1}}$. The drift depends instead on how $\langle D_{\varphi\varphi}\rangle$ changes with radius. In our experiments $\langle D_{\varphi\varphi}\rangle$ grows with radius out to about 10\,kpc, so the stars that start at 7--9\,kpc drift outwards. When we solved equation~\eqref{eqn:fokker_planck_1D} with only the first term of equation~\eqref{eqn:fokker_planck_1D_drift} and the measured $\langle D_{\varphi\varphi}\rangle$, we recovered between a half and three quarters of the outward drift of these stars. The drift $A = -D/(2VR_\mathrm{d})$ of the authors above agrees with this first term only if $D$ falls off exponentially with radius on the same scale length as the disc.

One might be willing to argue that the angular-momentum-conserving approach taken by the above authors should still be valid in the case of a genuinely isolated disc, even if it is not the disc of the Milky Way. If so, one still has to ask where the fluctuations come from. One possibility is a stable disc whose fluctuations are finite-$N$ discreteness noise, dressed by self-gravity \citep{fouvry2015secular}. Such discs are extremely unrealistic astrophysically, but they do exist in numerical simulations. As discussed in Appendix~\ref{app:sheet} and \S\ref{sec:Literature}, such a disc cannot be modelled by our formalism, because friction is not negligible. While it would follow an equation of the form \eqref{eqn:fokker_planck_1D_generic}, derivable from the Balescu--Lenard equation, the coefficients $A$ and $D$ would depend on $f_0$ in a highly nontrivial way. The only other possibility we can imagine is an isolated disc possessing a cycle of spiral instabilities, as envisioned by \citet{sellwood2014transient,Sellwood2019-gb}. In this case the transport can be treated in the test particle paradigm (see Appendix~\ref{sec:SB02}), and the disc genuinely would conserve its angular momentum, as the authors above assumed. But \textit{even here} there are significant caveats. Successive modes in the groove cycle are not independent, because each carves at its inner Lindblad resonance the groove that seeds the next, so Assumption 3 of \S\ref{sec:assumptions} fails, and it is not clear that a Fokker--Planck approach, which assumes this statistical closure, is valid at all. Similarly, as \citet{sellwood1984spiral} showed, the groove cycle only continues unabated over many Gyr if the disc is continually cooled dynamically by the formation of new stars on near-circular orbits; otherwise it overheats.  But if new stars are formed, the original set of disc stars described by $F_0$ is no longer isolated, and we are back to the problem of angular momentum not being conserved. In short, we cannot think of a realistic scenario in which the angular-momentum-conserving Fokker--Planck equation of \citet{sanders2015extended,Frankel2020-vy,2025arXiv251209987Z} is consistent with the assumptions used to derive it.

In practice, our physical reservations may be unimportant when it comes to fitting models to data. What the above authors ultimately do is write down a Gaussian ansatz for the migration Green function, and then fit its coefficients across space and time, and they find that the fitted Green function matches the data well. What we are arguing against is the \textit{interpretation} of that Green function as a solution of a Fokker--Planck equation with physically meaningful coefficients. The Green function is simply a convenient parameterization of the data---but its parameters are not (directly) the diffusion coefficients we have spent this paper calculating, and should not be interpreted as though they were.

\subsection{Relation to previous literature}
\label{sec:Literature}

Heating and migration of stellar orbits in galactic discs is a problem with a long and historic literature. Much of what we have derived here has been derived before in one regime or another; what we claim is not novelty of the individual results so much as that they now follow from a single calculation, and that the relations between them are clear. In this subsection we say where our work sits in that literature and where in this paper each older result is to be found. It is far from an exhaustive review.

\textit{Scattering by clouds and compact perturbers.}
The oldest strand of the literature begins with \citet{spitzer1951, spitzer1953}, whose calculation is the cold-cloud limit of \S\ref{sec:dm-substructures}: the clouds are dynamically cold, so the relative speed in \eqref{eqn:chandrasekhar_second_moment} is the star's own random speed, $\alpha_R = 1/2$, and \eqref{eqn:sigma_power} returns the classic $\sigma\propto t^{1/3}$. Recent studies have revived this picture in $N$-body and hydrodynamical discs, in which stars scatter off massive clumps. Global, 3D simulations by \citet{Aumer2016-pr} of a disc interacting with giant molecular clouds with masses from $10^5$--$10^7\,M_{\odot}$ and finite lifetimes of $50\,$Myr yielded typical radial heating rates of $\sigma \propto t^{0.29}$, suggesting that the idealized estimates of \citet{spitzer1953} generalize fairly well to more realistic compact cloud populations. \citet{wu2020stellar,wu2022orbits} follow stars through populations of $10^6$--$10^7\,M_\odot$ clumps, finding typical radial heating rates of $\sigma\propto t^{0.28}$ and kicks to angular momentum arising predominantly from slow, close encounters with the clumps (separations $\lesssim 0.5\,$kpc, comparable with the clump's Jacobi radius), also in line with classical expectations \citep{julian1967effect}.

\citet{lacey1984influence} (see also \citealt{ida1993origin}) calculated the heating by clouds in three dimensions and obtained $\alpha_R = 0$, that is $\sigma\propto t^{1/4}$. This result arises because the clouds lie in a layer much thinner than the layer of stars, and a star that the clouds have heated vertically spends only a fraction $\sim h\nu/\sigma_z$ of its time inside the layer of clouds, where $h$ is the thickness of that layer and $\nu$ is the vertical frequency of the star. This is the one physical setup mentioned in this section that our 2D framework genuinely cannot reach. The criterion is simple to state: a 2D treatment is safe (up to some overall renormalization as in \citealt{modak2026interstellar})  when the perturbers fill a layer at least as thick as the stellar one, and unsafe when they are confined well within it. Later \citet{hanninen2002simulations} integrated stars in a local patch of the disc through cloud populations confined to near-circular orbits in the midplane and measured $\sigma\propto t^{0.21}$, in line with Lacey's estimate, concluding that such a vertically-confined population of clouds cannot produce the observed AVR even at several times their present-day abundance.

We have argued here (see also \citealt{modak2026interstellar}) that the real ISM is not a collection of compact clouds, and that this matters greatly for orbital transport. In particular, the real ISM does not act impulsively on any but the coolest stars (\S\ref{sec:ism}). \citet{wintergranic2026stochastic} proved explicitly that no stochastic kick recipe based on temporally uncorrelated velocity kicks can reproduce the short wavelength results of \S\ref{sec:QL_Stochastic_Short_Int}.

\textit{Spiral structure.}
\citet{barbanis1967orbits} first computed the heating of stars by spiral waves, and \citet{Lynden-Bell1972-vp} showed that a steady spiral exchanges angular momentum with the stars only at its resonances. \citet{Carlberg1985-gf} and BL88 developed the quasilinear theory of spiral heating and showed that transient spirals heat the stars far more than steady ones do. In the terms of \S\ref{sec:demonstration}, a steady spiral gives a coherent torque only to the stars that lie exactly at a resonance. A transient of lifetime $\tau$ gives such a torque to every star with $\vert m(\Omega - \pattern) + n_R\kappa \vert \lesssim 1/\tau$ for some integer $n_R$, which is a finite fraction of the disc. \citet{jenkins1990spiral, jenkins1992heating} pointed out that the ratio of two diffusion coefficients tells one kind of perturber from another far better than either coefficient alone; our ratio of heating to migration (Table~\ref{tab:mechanisms}) applies their idea to the actions. \citet{S_De_Simone2004-gr} superposed many transient spirals and found clumps in the distribution of stellar velocities as well as heating. Investigating this would require extending our treatment to angle space, which is an interesting direction for the future.

A decisive contribution was SB02 \citep{Sellwood2002-lv}, who showed that stars near the corotation resonance of a transient spiral are moved in angular momentum at essentially fixed radial action. Everything in \S\ref{sec:spiral_structure} builds on that result, and we have added three things. Firstly, we have placed trapping at corotation in one classification with the impulsive and quasilinear regimes (Table~\ref{tab:mechanisms}). Secondly, we have derived the condition \eqref{eqn:UHR_overlap} under which trapping stops being cold, which makes the warnings of \citet{daniel2019} and \citet{Minchev2010-la} quantitative. Finally, we have treated the jumps in action that a star receives from successive transients as a compound Poisson process (random jumps at random times), and so predicted the shape of the Green function (\S\ref{sec:Nonlinear_Regime}). A study like that of \citet{daniel2026spiral}, who examined how migration depends on the pitch angle and pattern speed of a spiral, would let us improve our crude estimate \eqref{eqn:capture_probability} of the trapping probability $p$ (A. Cheng \& C. Hamilton, in prep.). Many authors have found with $N$-body simulations that spirals drive efficient migration in realistic discs \citep{Roskar2008, rovskar2012radial, grand2014orbits, Aumer2016-pr}. We suspect that the island half-width \eqref{eqn:island_half_width} sets the saturation of the migration efficiency reported there, and that the ultraharmonic overlap condition \eqref{eqn:UHR_overlap} sets how the migration depends on the number of coexisting patterns, but we have not tested this.

\textit{Satellites and subhaloes.}
A third strand concerns perturbations imposed from outside the disc. \citet{toth1992galactic} argued that the thinness of discs limits how much mass they can have accreted, and noted that most of the energy a sinking satellite deposits goes into planar rather than vertical motion; simulations have since revised the size of the effect \citep{velazquez1999sinking,benson2004heating,kazantzidis2008cold} and measured the migration it drives \citep{quillen2009radial,bird2012radial}. We have not included this type of transport in our theory, for reasons discussed in \S\ref{sec:limitations}.

\textit{Kinetic theory of self-gravitating discs.}
A fourth strand, largely developed since SB02, applies the machinery of kinetic theory for long-range interacting systems to stellar discs. The most sustained programme is that of Fouvry, Pichon and collaborators \citep{fouvry2015secular2, fouvry2015secular, fouvry2015secular3, fouvry2015self, fouvry2017resonant, petersen2024predicting, roule2025long}, with significant formal work by Chavanis (much of it reviewed in \citealt{chavanis2023secular}); for a pedagogical account see \citet{hamilton2024kinetic}. Some authors have computed dressed, resonant (Balescu--Lenard) diffusion coefficients from first principles in the quasilinear regime, and have reproduced the behaviour of idealized $N$-body discs at the ensemble-averaged level \citep{roule2025long}. The diffusive part of their calculations supply exactly what \S\ref{sec:Quasilinear_Regime} takes as input---their method has a self-consistency that ours lacks, at least for the case of purely stellar discs. On the other hand, their formalism is quasilinear by construction and so does not account for orbital trapping (\S\ref{sec:Nonlinear_Regime}).

\textit{The resolved interstellar medium.}
A fifth strand replaces the classical compact cloud with the actual, resolved ISM, or some proxy for it \citep{fujimoto2023efficient, modak2026interstellar, zhang2026enhanced}. We discussed this at length in \S\ref{sec:ism}; the key point is that a realistic ISM is much better at radial migration, and much worse at radial heating, than the classical cloud models imply.

\textit{Spurious numerical transport.}
A sixth and final strand concerns transport that is produced by a simulation and not by the galaxy it represents. The dark matter particles of a simulated halo are each far more massive than a star, and \citet{Ludlow2021-wk} showed that they heat the stars of the disc as they pass through it, vertically and radially, by enough to thicken and enlarge the discs of current cosmological simulations. Our theory adds that the same particles must also make the stars migrate, because they are an isotropic impulsive bath (\S\ref{sec:dm-substructures}), and every such bath drives heating and migration in the ratio \eqref{eqn:impulsive_ratio}. For example, particles that heated the stars near the Solar radius by the amount observed in the Milky Way \eqref{eqn:rmsJR} would also change their angular momenta by about $280\,\mathrm{kpc\,km\,s^{-1}}$ rms (\S\ref{sec:white_noise_examples}), which is more than $1$\,kpc in guiding radius. We know of no measurement of this artificial migration.
\section{Summary}
\label{sec:Summary}

In this paper we have developed a theory of radial heating and migration of disc stars subjected to stochastic perturbations. Subject to a certain set of assumptions and simplifications (\S\ref{sec:assumptions}), we wrote down a unified framework describing this `radial transport' (\S\ref{sec:Kinetic_theory}), built around the single-step transition density $W$, and showed how it simplifies when the transport is diffusive (\S\ref{sec:diffusion_approximation}). The key insight was that interactions between stars and fluctuations in the gravitational potential fall into three regimes according to the fluctuations' coherence time (\S\ref{sec:demonstration}). Sufficiently short-lived fluctuations drive transport that is impulsive (\S\ref{sec:White_Noise_Regime}); those of intermediate duration produce quasilinear transport (\S\ref{sec:Quasilinear_Regime}); and the longest-lived fluctuations may give rise to nonlinear trapping (\S\ref{sec:Nonlinear_Regime}). We developed the transport theory in each regime, showing how one can calculate observables like the AVR and the Green function for radial migration.

We also turned the formal theory into an algorithm that can be applied to specific astrophysical perturbations, including fuzzy dark matter (FDM) (\S\ref{sec:white_noise_examples}); subhaloes and compact clouds (\S\ref{sec:dm-substructures}); density fluctuations in the turbulent ISM (\S\ref{sec:ism}); and transient spiral structure (\S\ref{sec:spiral_structure}). In every case we verified our predictions numerically, and we make the associated code freely available. We brought these insights together in \S\ref{sec:MW_anchor} to argue that transient spirals have driven most of the transport of old stars near the Sun, with the ISM as a secondary contributor. These spirals are probably concentrated about their own corotation radii, but our experiments do not constrain how long they live.

Finally we listed the limitations of our work (\S\ref{sec:limitations}), commented on how one might more usefully infer transport measurements from Milky Way data, and discussed how our theory relates to seven decades of prior literature on orbital transport (\S\ref{sec:Literature}).

Several outstanding questions remain. For instance, how should this framework be extended to capture vertical transport and disc thickening?  Also, our action-only theory reproduces the full angle-action space behaviour for ISM-driven transport \citep{wintergranic2026stochastic}, but does this result extend to other regimes? And how should we extend the simple model of corotation-driven trapping of \S\ref{sec:trapping_kernel} so that it works at Lindblad resonances, where the pendulum model can break down? We do not yet have answers to any of these questions, but rest assured the influx of galactic data will soon demand that we find them.

\section*{Acknowledgements}
We are grateful to the many colleagues whose insights on this topic over several years have contributed to our work, including U. Banik, J. Binney, J. Bland-Hawthorn, R. Carlberg, A. Cheng, R. Chiba, L. Widrow, K. Daniel, W. Dehnen, C. Lacey, M. Fall, J.-B. Fouvry, A. Kalnajs, J. Magorrian, E. Ostriker, N. Frankel, A. Price-Whelan, C. Pichon, R. Rafikov, M. Roule, R. Sch\"onrich, J. Sellwood, S. Tremaine, A. Toomre, and M. Weinberg. We used the large language model Claude (Anthropic) to help with code development and text editing, and we take full responsibility for the content of this paper. The Flatiron Institute is a division of the Simons Foundation.

\section*{Data availability}
The code used to generate every figure in this paper is available at \url{https://github.com/hamiltonchris20/radial-heating-migration}. The particle-mesh integrations of Appendix~\ref{sec:SB02} use the publicly available \texttt{mestel2d} code of \citet{fouvry2015secular, roule2025long}; all other simulations use our own numerical integration methods. The TIGRESS-NCR simulations underlying \S\ref{sec:ism} are described by \citet{Kim2023}; the fluctuation field characterization is developed in \citet{modak2025characterizing}, and the resulting transport is measured in \citet{modak2026interstellar}.

\bibliographystyle{mnras}
\bibliography{sample}

\appendix
\section{Glossary of notation}
\label{app:glossary}

In Tables~\ref{tab:glossary1} and \ref{tab:glossary2} we list the main symbols used in this paper,
with the place where each is defined.
Symbols that are used only within a single derivation are defined there and omitted here.

\begin{table*}
\centering
\caption{Symbols used in this paper.}
\label{tab:glossary1}
\small
\begin{tabular}{p{0.25\textwidth}p{0.5\textwidth}p{0.18\textwidth}}
\hline
Symbol & Meaning & Defined in \\
\hline
\multicolumn{3}{l}{\textit{Orbits and the disc}} \\
$(R,\varphi)$; $\br$ & Polar coordinates in the plane of the disc; position & \S\ref{sec:assumptions} \\
$V(R)$; $V_0$ & Circular speed; its value, $220\,\mathrm{km\,s^{-1}}$, on the flat rotation curve of our examples & \S\ref{sec:assumptions} \\
$R_0$ & Unit of length in our examples, $1$\,kpc & \S\ref{sec:assumptions} \\
$\Omega$, $\kappa$ & Circular and radial epicyclic frequencies & \S\ref{sec:assumptions} \\
$\gamma$ & $2\Omega/\kappa$ ($\sqrt{2}$ for a flat rotation curve) & \eqref{eqn:epsilon_def} \\
$t_\mathrm{dyn}$; $T_\varphi$ & Orbital period $2\pi R/V$ ($223$\,Myr at $8R_0$), used as the typical orbital time; the same at the centre of a shearing sheet & \S\ref{sec:assumptions}; \S\ref{sec:white_noise_examples} \\
$\bJ = (J_\varphi, J_R)$ & Angular momentum and radial action & \S\ref{sec:assumptions} \\
$\btheta = (\theta_\varphi, \theta_R)$; $\bOm = (\Omega_\varphi, \Omega_R)$ & Angles conjugate to $\bJ$; orbital frequencies, $\simeq (\Omega, \kappa)$ & \S\S\ref{sec:assumptions}, \ref{sec:Quasilinear_Regime} \\
$R_\mathrm{g}$; $a$ & Guiding radius, $J_\varphi = R_\mathrm{g}V$; epicyclic amplitude, $(2J_R/\kappa)^{1/2}$ & \eqref{eqn:epicycle} \\
$\sigma$ & Radial velocity dispersion, $\sigma^2 = \kappa\langle J_R\rangle$ & \eqref{eqn:epicycle} \\
$\epsilon$ & $(\langle J_R\rangle/J_\varphi)^{1/2}$, the small parameter of the epicyclic expansion & \eqref{eqn:epsilon_def} \\
$f_0$ & Angle-averaged distribution function of the disc & \eqref{eqn:f0_definition} \\
$H$; $\xi$ & Scale height of the disc; vertical suppression factor & \S\ref{sec:assumptions} \\
\multicolumn{3}{l}{\textit{Transport}} \\
$t_\mathrm{relax}$ & Time over which the mean field and the actions change appreciably & \S\ref{sec:assumptions} \\
$N$ & Number of stars in a disc, a population or a simulation & \S\ref{sec:assumptions} \\
$P(\bJ,t)$; $\mathcal{P}(J_\varphi,t)$ & Distribution of a population over actions; its marginal over $J_R$ & \S\ref{sec:Kinetic_theory}; \S\ref{sec:radial_migration_theory} \\
$G(\bJ,t\vert\bJ_0)$ & Green function: $P$ for a population born at $\bJ_0$ & \S\ref{sec:Kinetic_theory} \\
$W(\Delta\bJ\vert\bJ)$; $\Delta t$ & Transition density: probability of a kick $\Delta\bJ$ in a time $\Delta t$ & \eqref{eqn:Delta_t_window} \\
$D_{ij}$ & Diffusion tensor & \eqref{eqn:diffusion_tensor} \\
$d_{RR}$, $\alpha_R$; $d_{\varphi\varphi}$, $\alpha_\varphi$ & Prefactors and indices of $D_{RR}\propto J_R^{\alpha_R}$ and $D_{\varphi\varphi}\propto J_R^{\alpha_\varphi}$ & \eqref{eqn:DRR_power}, \eqref{eqn:Dphiphi_power} \\
$\mathrm{rms}\,\delta J_R$, $\mathrm{rms}\,\delta J_\varphi$ & Rms changes in the actions since birth: heating and migration & \eqref{eqn:rms_delta_JR_definition}, \eqref{eqn:rms_delta_Jphi_definition} \\
$\mathrm{Kurt}$; $f_\mathrm{core}$ & Excess kurtosis of the accumulated change in a star's slow action or angular momentum; fraction of stars that no transient has yet carried across its resonance & \eqref{eqn:kurtosis_definition}; \eqref{eqn:trapping_core} \\
\hline
\end{tabular}
\end{table*}

\begin{table*}
\centering
\caption{Symbols used in this paper (continued).}
\label{tab:glossary2}
\small
\begin{tabular}{p{0.25\textwidth}p{0.5\textwidth}p{0.18\textwidth}}
\hline
Symbol & Meaning & Defined in \\
\hline
\multicolumn{3}{l}{\textit{Fluctuations}} \\
$\delta\phi$ & Potential fluctuation & \S\ref{sec:demonstration} \\
$\bk$, $k$; $\lambda$ & Wavevector and wavenumber of a fluctuation; its wavelength $2\pi/k$ & \S\ref{sec:demonstration} \\
$m$ & Azimuthal harmonic $\vert k_\varphi\vert R_\mathrm{g}$; for a spiral, the number of arms & \S\ref{sec:demonstration} \\
$\eta$ & Dimensionless amplitude $\vert\delta\phi\vert/(V^2/2)$; for a white-noise bath, its dimensionless strength & \S\ref{sec:demonstration}; \eqref{eqn:GRF_Power_Spectrum} \\
$t_\mathrm{coh}$; $t_k$; $t_\mathrm{trap}$ & Coherence time; time for the epicycle to reverse the torque; trapping time & \S\ref{sec:demonstration}; \eqref{eqn:t_k}; \eqref{eqn:t_lib_CR} \\
$\pattern$ & Pattern speed & \S\ref{sec:demonstration} \\
$Q(\bk)$; $p$ & Potential spectrum of a white-noise bath; its power-law index & \eqref{eqn:sum_to_integral}, \eqref{eqn:GRF_Power_Spectrum} \\
$k_\mathrm{ref}$, $V_\mathrm{ref}$; $k_\mathrm{min}$, $k_\mathrm{max}$ & Reference wavenumber and velocity of the spectrum; limits of its band & \eqref{eqn:GRF_Power_Spectrum} \\
$C_{\bk}(s)$; $\tau_{\bk}$ & Temporal autocorrelation of $\delta\Sigma_{\bk}$; its integral over lag & \eqref{eqn:autocorrelation}, \eqref{eqn:poisson_conversion} \\
$\ln\Lambda$ & Coulomb logarithm & \eqref{eqn:D_phiphi_k_log}, \eqref{eqn:chandrasekhar_second_moment} \\
$\mu$; $\sigma_\mathrm{halo}$ & FDM particle mass; one-dimensional velocity dispersion of the halo & \S\ref{sec:white_noise_examples} \\
$\bar\lambda_\mathrm{dB}$; $\rho_0$; $v_\mathrm{rel}$ & Reduced de Broglie length; local halo density; speed of a granule or a perturber relative to a disc star & \eqref{eqn:fdm_scales}, \eqref{eqn:fdm_density_spectrum}, \eqref{eqn:amplitude_FDM} \\
$\eta_\mathrm{FDM}$; $\chi$ & Dimensionless strength of the FDM bath; the share of the observed $\sigma$ it may supply & \eqref{eqn:amplitude_FDM}; \eqref{eqn:fdm_bound} \\
$m_\mathrm{p}$, $n_\mathrm{p}$, $\rho_\mathrm{p}$, $\sigma_\mathrm{p}$ & Mass, number density, mass density and velocity dispersion of discrete perturbers & \S\ref{sec:dm-substructures} \\
$\lambda_*$, $k_*$; $J_\times^\varphi$, $J_\times^R$ & Scale that dominates ISM transport; radial actions at which the ISM coefficients change slope & \S\ref{sec:ism}; \eqref{eqn:ism_break} \\
\multicolumn{3}{l}{\textit{Trapping and spirals}} \\
$\bm{N} = (N_\varphi, N_R)$ & Integers labelling a resonance, $\bm{N}\cdot\bOm = N_\varphi\pattern$ & \S\ref{sec:trapping_kernel} \\
$J_\mathrm{f}$, $J_\mathrm{s}$; $\theta_\mathrm{f}$, $\theta_\mathrm{s}$ & Fast and slow actions; fast and slow angles ($J_\mathrm{s} = J_\varphi/m$, $\theta_\mathrm{s} = m(\theta_\varphi - \pattern t)$ at corotation) & \S\ref{sec:trapping_kernel} \\
$j_\mathrm{s}$; $j_\varphi$ & Distance from resonance in slow action; from corotation in angular momentum, $J_\varphi - J_\mathrm{CR} = m\,j_\mathrm{s}$ & \S\S\ref{sec:trapping_kernel}, \ref{sec:spiral_structure} \\
$R_\mathrm{CR}$; $J_\mathrm{CR}$ & Corotation radius; angular momentum $R_\mathrm{CR}V$ of a circular orbit there & \S\ref{sec:demonstration} \\
$J_\mathrm{h}$; $I_\mathrm{h}$ & Island half-width in $J_\varphi$; in slow action, $J_\mathrm{h}/m$ at corotation & \eqref{eqn:island_half_width}; \eqref{eqn:separatrix} \\
$J_\mathrm{trap}$; $I_\mathrm{trap}$ & Trapping half-width, $(2/\pi)J_\mathrm{h}$; the same in slow action & \S\ref{sec:spiral_structure}; \eqref{eqn:I_trap} \\
$\mathcal{R}$; $\mathcal{J}$, $\mathcal{J}_\varphi$ & Poisson rate of transients; range over which their resonances fall, in slow action and in angular momentum ($\mathcal{J}_\varphi = m\mathcal{J}$ at corotation) & \S\S\ref{sec:trapping_kernel}, \ref{sec:spiral_structure} \\
$p$ & Probability that one transient carries a given star across its resonance, $J_\mathrm{trap}/\mathcal{J}_\varphi$ (not the index of $Q$) & \eqref{eqn:capture_probability} \\
$N$ & Mean number of times a star is carried across a resonance, $p\mathcal{R}t$ (not the number of stars) & \S\ref{sec:MW_analytic_arguments} \\
$\alpha$ & Pitch angle of a spiral & \eqref{eq:spiral_potential} \\
$\tau$; $\zeta$, $R_\zeta$ & Lifetime of a transient (standard deviation of its Gaussian rise and fall); width of its radial patch & \eqref{eqn:spiral_density} \\
$\delta\Sigma$, $\Sigma_\mathrm{s}$; $S(R)$ & Surface density of a transient spiral and its amplitude; radial profile of its potential & \eqref{eqn:spiral_density}; \eqref{eqn:spiral_envelope} \\
UHR & Ultraharmonic resonance, $m(\Omega-\pattern) = \pm\kappa/2$ (the 4:1 resonance for $m = 2$) & \eqref{eqn:UHR_overlap} \\
$N_\mathrm{sp}$ & Number of transients in one run & \S\ref{sec:MW_numerical} \\
\hline
\end{tabular}
\end{table*}

\section{Verifying the test particle paradigm}
\label{app:friction}

Throughout this paper, we have simplified our analysis by treating our stars as test particles---see
Simplification 2 in \S\ref{sec:assumptions}.
Here, we assess the validity of this simplification with some numerical simulations.
We first estimate how strong dynamical friction is compared with diffusion,
and explain how we measure friction in a simulation (Appendix~\ref{app:friction_theory}).
We then reproduce the spiral instability of SB02 (Appendix~\ref{sec:SB02}),
for which the test-particle paradigm is essentially exact for the purposes of calculating transport, because the fluctuations reach the same amplitude regardless of $N$.
Finally, we turn to experiments with a two-dimensional shearing sheet (Appendix~\ref{app:sheet}),
where the finite value of $N$ plays a somewhat more important role.

\subsection{Friction and diffusion}
\label{app:friction_theory}

Dynamical friction is the force that a star feels from the perturbation that the star itself
induces in the rest of the disc.
If this induced perturbation is proportional to the mass of the star, so is the friction,
and at fixed surface density the friction therefore falls as $1/N$.
Friction does not depend on any fluctuation that the star did not cause.
In contrast, every fluctuation that the star feels makes the star diffuse, whatever the source of
the fluctuation.
Suppose that the fluctuations of the potential have a total power $P_\mathrm{tot}$,
of which the discreteness of the stars produces a part $P_\mathrm{disc}$.
Then
\begin{equation}
  \frac{\mathrm{friction}}{\mathrm{diffusion}} \sim
  \frac{P_\mathrm{disc}}{P_\mathrm{tot}} .
  \label{eqn:friction_over_diffusion}
\end{equation}
In a stable, isolated $N$-body disc the discreteness of the particles produces all of the
fluctuations, so $P_\mathrm{disc} = P_\mathrm{tot}$ and the ratio
\eqref{eqn:friction_over_diffusion} is of order unity however large $N$ is.
In a real disc most of the power comes from the interstellar medium, from spirals and from the
halo, so the ratio is tiny.
The discreteness of $N\sim10^{11}$ disc stars produces fluctuations of the potential of order
$V_0^2/\sqrt{N} \sim (0.4\,\mathrm{km\,s^{-1}})^2$,
whereas the interstellar medium alone produces fluctuations of
$\sim(3\text{--}6\,\mathrm{km\,s^{-1}})^2$ (\S\ref{sec:ism}).
The power is proportional to the square of these fluctuations,
so in a real disc the ratio \eqref{eqn:friction_over_diffusion} is of order $10^{-5}$--$10^{-4}$.
If this estimate holds, Simplification 2 is comfortably valid.

We test the estimate \eqref{eqn:friction_over_diffusion} with two populations of particles --- one massive, one massless ---
which we draw from the same distribution function.
In every case, massive `stars' produce the gravitational potential fluctuations in the disc, while the massless `test particles' feel the same field but do not contribute to it, so no friction acts on them.
Any systematic difference between the changes in the actions of the two populations therefore
comes from friction.
We write $\langle \delta J_R \rangle$ for the mean change in $J_R$ of a population since the
start of a run, and we measure friction with the offset
\begin{equation}
  {\delta}_\mathrm{fric}(t) \equiv \langle {\delta} J_R\rangle_\mathrm{test}
  - \langle {\delta} J_R\rangle_\mathrm{star} ,
  \label{eqn:friction_offset}
\end{equation}
which is the mean change in $J_R$ of the tracers minus that of the massive particles.

\subsection{The spiral instability of SB02}
\label{sec:SB02}

SB02 simulated a disc with a flat rotation curve and circular speed $V_0$ (their Model S).
Half of the mass of the disc is in a rigid axisymmetric component,
and the other half is in stars with Toomre $Q = 1.5$.
SB02 tapered the stellar disc inside a radius $R_i$ and outside $15R_i$,
and they cut a narrow groove into the distribution of angular momentum of the stars at
$J_\varphi = 6.5\,R_iV_0$ (SB02 write $L$ for $J_\varphi$).
The groove makes the disc unstable to a two-armed spiral whose corotation radius lies near the
groove, and we call this spiral the groove mode.
We repeated the experiment of SB02 with the two-dimensional particle-mesh code \texttt{mestel2d}
\citep{fouvry2015secular,roule2025long}, which, like the code of SB02,
keeps only the $m = 2$ part of the gravity of the stars.
We used $N = 6\times10^5$ massive particles of equal mass.
In our main run we placed these particles with a `quiet start',
in which the particles come in groups of three, $60^\circ$ apart in azimuth on the same orbit.
The $m = 2$ surface densities of the three particles in each group cancel,
so the groove mode grows from a very small initial amplitude.
We also placed $3.6\times10^5$ massless tracers, which we drew from the same distribution function
with a different random seed.
We ran each simulation for a time $600\,R_i/V_0$.
The code conserves the total angular momentum of the massive particles to $0.1$ per cent.

\begin{figure}
    \centering
    \includegraphics[width=\columnwidth]{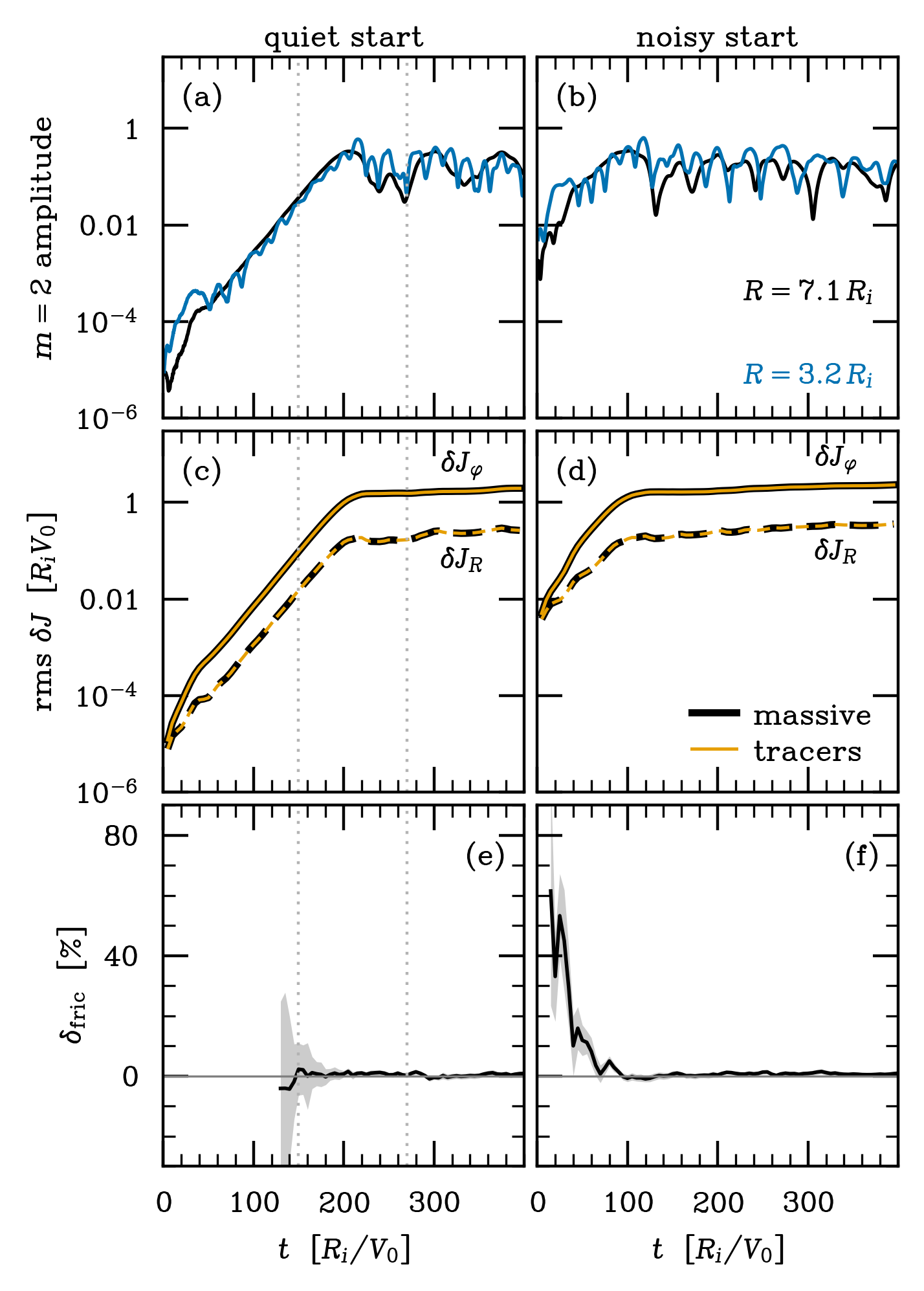}
    \caption{Massive stars and massless tracer particles in the SB02 disc over the first
    $400\,R_i/V_0$ of each run, from the quiet (left) and noisy (right) starts.
    In panels (a) and (b) we plot the relative amplitude of the $m = 2$ surface density at the
    corotation radius of the groove mode (black) and of the spiral that follows it (blue).
    In panels (c) and (d) we plot the rms $\delta J_\varphi$ and rms $\delta J_R$ of the massive
    particles and the tracers that start with $5.6 < J_\varphi < 8.6\,R_iV_0$.
    In panels (e) and (f) we plot the friction offset $\delta_\mathrm{fric}$
    \eqref{eqn:friction_offset} of the particles that start with $2 < J_\varphi < 14\,R_iV_0$,
    as a percentage of the mean change in $J_R$ of the massive particles,
    with a grey band of $\pm1$ standard deviation between eight subsamples.
    In the left-hand panels, dotted vertical lines mark $t = 150$ and $270\,R_i/V_0$,
    when the groove mode rises above and then falls below a tenth of its peak amplitude.}
    \label{fig:sb02_tracers}
\end{figure}

\begin{figure}
    \centering
    \includegraphics[width=\columnwidth]{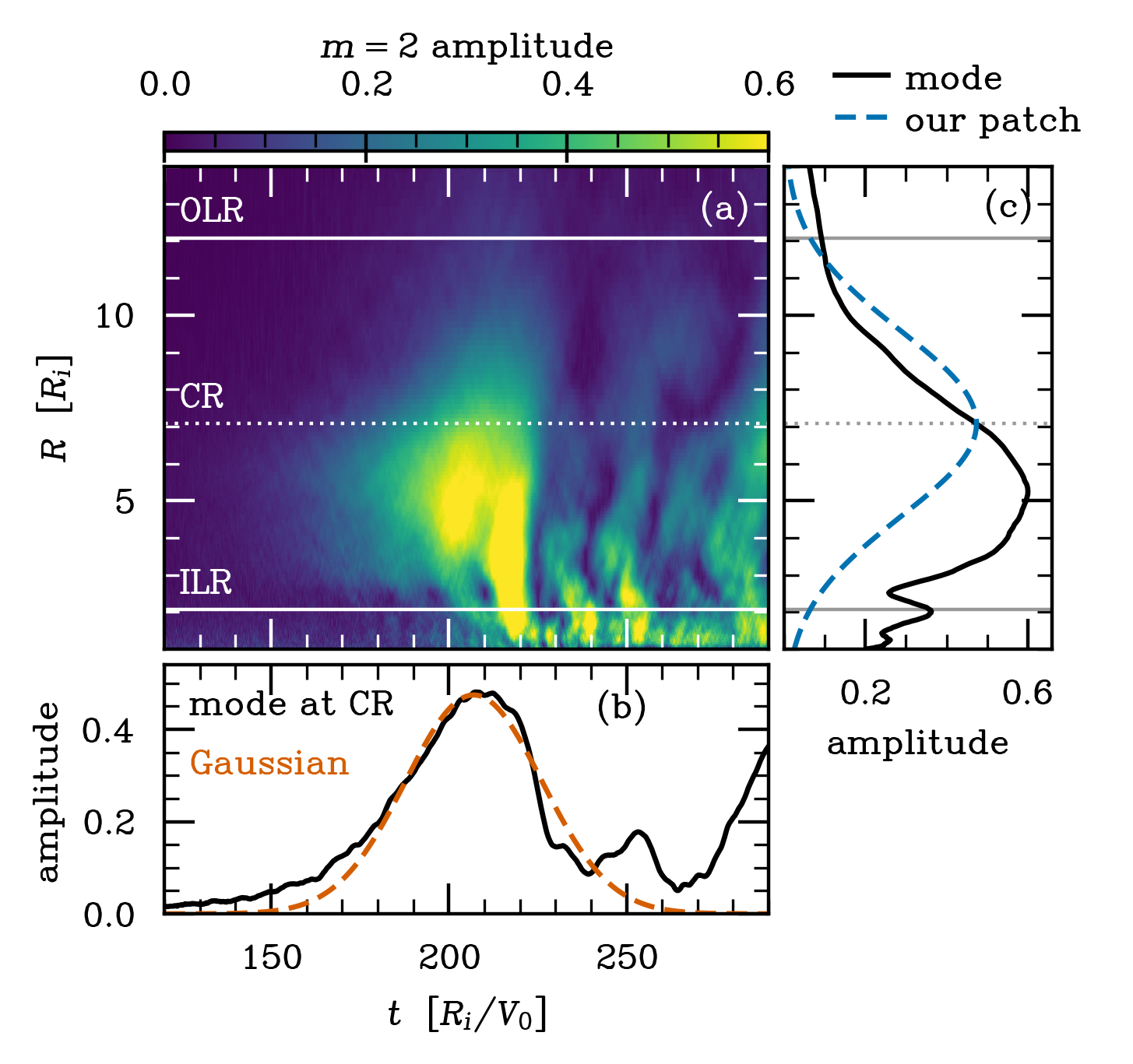}
    \caption{Dissecting the groove mode from the quiet start simulation (left column of Figure \ref{fig:sb02_tracers}) across space and time.
    In panel (a) we plot the relative amplitude of the $m = 2$ surface density,
    with horizontal lines at the inner Lindblad (ILR), corotation (CR) and outer Lindblad (OLR)
    radii of the mode.
    In panel (b) we plot this amplitude at corotation (solid) and the Gaussian fitted to it
    (dashed).
    In panel (c) we plot it as a function of radius at the peak (solid), with our Gaussian patch
    \eqref{eqn:spiral_density} scaled to the same amplitude at corotation (dashed).
    Here we measure the amplitude locally in radius,
    so it peaks higher than in Figure~\ref{fig:sb02_tracers}(a), which averages over a range of
    radii.}
    \label{fig:sb02_envelope}
\end{figure}

In Figure~\ref{fig:sb02_tracers}(a) we plot the amplitude of the $m = 2$ surface density at the
corotation radii of the two spirals that appear in the quiet start.
From this panel we see that the groove mode grows exponentially out of the particle noise,
reaches a relative amplitude of $0.33$ at $t \simeq 206\,R_i/V_0$, and then decays.
The groove mode has a frequency $\omega = 0.283 + 0.052i$ in units of $V_0/R_i$
(SB02 found $0.282 + 0.047i$), and its corotation radius is $R = 7.06\,R_i$.
If we place this corotation radius at $8$\,kpc,
then $R_i = 1.13$\,kpc and $R_iV_0 = 249\,\mathrm{kpc\,km\,s^{-1}}$,
and the unit of time $R_i/V_0$ is $5.0$\,Myr, so each run lasts $3.0$\,Gyr.
As the groove mode decays, a second spiral grows, whose corotation radius lies near
$R = 3.2\,R_i$.
This sequence follows the recurrent cycle that \citet{sellwood2014transient} described (see also C. Hamilton, in prep.).

In Figure~\ref{fig:sb02_envelope} we compare the groove mode with the transients of
\S\ref{sec:spiral_structure}.
In panel (a) we plot the relative amplitude of its $m = 2$ surface density as a function of radius
and time.
From this panel we see that the groove mode lies mostly inside its corotation radius.
In panel (b) we plot this amplitude at corotation as a function of time.
From this panel we see that the amplitude rises and falls much like the Gaussian
$\exp[-(t-t_\mathrm{pk})^2/2\tau^2]$ of our transients \eqref{eqn:spiral_density}.
Fitting this Gaussian where the amplitude exceeds a third of its peak gives
$\tau \simeq 19\,R_i/V_0$, which is $0.4$ of a rotation period at corotation.
At the peak the $m = 2$ potential of the groove mode has an amplitude $\eta \simeq 0.09$ at
corotation, so its trapping time \eqref{eqn:t_lib_CR} is $53\,R_i/V_0$ and
$\tau \simeq 0.36\,t_\mathrm{trap}$.
This value lies in the crossover between the quasilinear and the trapping regimes that we found in
\S\ref{sec:spiral_structure}, where isolated transients already carry many stars across their
corotation radius.
SB02 found that the groove mode does the same.
Since $\tau$ is the standard deviation of the Gaussian,
the amplitude at corotation stays above half of its peak for longer than $\tau$:
for $43\,R_i/V_0$, which is $0.8\,t_\mathrm{trap}$.
In panel (c) we plot the amplitude as a function of radius at the peak,
with our Gaussian patch \eqref{eqn:spiral_density} scaled to the same amplitude at corotation.
From this panel we see that the groove mode, unlike our patch, is not centred on its corotation
radius, and that it is much stronger than our patch at its inner Lindblad resonance.
Its surface density is largest at $0.74$ of its corotation radius, and its potential at $0.69$,
near its inner ultraharmonic resonance.

The number of particles affects only the initial amplitude of the groove mode.
The groove mode grows at the rate that linear theory predicts, which does not depend on $N$.
It stops growing once it begins to trap stars near its corotation radius (\citealt{sellwood2022spiral}; C. Hamilton, in prep.).
This happens when the libration period of the trapped stars becomes comparable to the growth time
of the groove mode, at an amplitude that is far above the finite-$N$ noise and independent of $N$.

In Figure~\ref{fig:sb02_tracers}(c) we plot the rms changes in $J_\varphi$ and $J_R$ of the
massive particles and of the tracers that start with $5.6 < J_\varphi < 8.6\,R_iV_0$,
around the corotation radius of the groove mode.
From this panel we see that the actions of the massive particles and of the tracers change in the
same way.
In every range of initial $J_\varphi$ and every interval of time that we examined,
the rms changes in $J_\varphi$ and in $J_R$ of the two populations agree to $0.6$ per cent or
better, and the percentiles of $\vert\delta J_\varphi\vert$ agree to three significant figures.
In panels (e) and (f) we plot the friction offset $\delta_\mathrm{fric}$ \eqref{eqn:friction_offset}
only where the mean change in $J_R$ of the massive particles is at least five times its standard
error.
From panel (e) we see that once the groove mode has grown,
the tracers gain less than one per cent more radial action than the massive particles.

We also repeated the experiment from a `noisy start', in which each particle starts at its own
random azimuth.
The initial $m = 2$ amplitude is then a hundred times larger than in the quiet start.
We plot the results in the right-hand panels of Figure~\ref{fig:sb02_tracers}.
From panel (b) we see that the groove mode now stops growing about $100\,R_i/V_0$ earlier than
in the quiet start, at the same amplitude.
From panel (d) we see that the rms changes in the actions of the two populations again agree to
within one per cent at all times.
The two populations differ only in their mean change in $J_R$.
From panel (f) we see that before the groove mode has grown, the tracers gain tens of per cent
more radial action than the massive particles, and that this difference disappears as the groove
mode grows.
This difference is friction, and its size agrees with
equation~\eqref{eqn:friction_over_diffusion}.
Before the groove mode has grown, the discreteness of the particles produces all of the
fluctuations, so friction is comparable to diffusion.
Once the groove mode dominates the fluctuations, the discreteness of the particles produces a
negligible part of them, and so the friction is negligible too.
The number of particles therefore matters only before the groove mode has grown,
and not for the transport that the groove mode then causes.

\subsection{Shearing sheet}
\label{app:sheet}

We simulate a two-dimensional shearing sheet centred on a guiding radius $R_\mathrm{g}=8\,R_0$,
where $R_0 = 1\,$kpc.
The rotation curve is flat, so $\kappa=\sqrt{2}\,\Omega$.
With a circular speed $V_0 = 220\,\mathrm{km\,s^{-1}}$ the circular period is
$T_\varphi = 223\,\mathrm{Myr}$ and $\kappa = 38.9\,\mathrm{km\,s^{-1}\,kpc^{-1}}$.
The sheet is a square with sides of length $2\,R_0$.
It contains $N$ massive particles, which we draw from a Schwarzschild distribution with
$\sigma_0 = 0.03\,V_0 = 6.6\,\mathrm{km\,s^{-1}}$ and Toomre $Q_0=2$.
The surface density of the sheet is then $\Sigma = 8.9\,M_\odot\,\mathrm{pc^{-2}}$,
and each particle has a mass $3.6\times10^7 M_\odot/N$.
The sheet also contains $3\times10^4$ massless tracers, which we draw independently from the same
distribution.
The critical wavelength is $\lambda_\mathrm{crit} = 4\pi^2 G\Sigma/\kappa^2 = 1.00\,R_0$.
We compute the gravitational forces on a $128^2$ mesh.
We integrate the orbits with a kick--drift--kick scheme in which each drift follows the exact
epicyclic motion \citep{ReinTremaine2011}, with a timestep $T_\varphi/400$.
Halving the timestep changes the measured heating by less than one per cent.

In some runs we also impose an external random potential on the sheet, which every particle
feels.
We build this external potential as a sum of plane waves in shearing coordinates
\citep{modak2025characterizing}.
The complex amplitude of each wave follows an Ornstein--Uhlenbeck process (a random walk with a
restoring force) of coherence time $178\,\mathrm{Myr}$.
The variance of this amplitude depends on the wavenumber of the wave at that moment,
which changes with time because of the shear.
The variance is zero unless the wavenumber lies in the band $3 \le k R_0 \le 12$.
We normalize the external potential to $\mathrm{rms}\,\delta\phi_\mathrm{ext} = \eta\,V_0^2/2$
with $\eta = 1.5\times10^{-4}$.
This external potential is deliberately weak.
Over the $15\,T_\varphi = 3.35\,\mathrm{Gyr}$ of a run the external potential raises the radial
velocity dispersion of the sheet from $6.6$ to $9.3\,\mathrm{km\,s^{-1}}$, much less than the
heating that the observed AVR of the Solar neighbourhood implies.
The stars feel the external potential plus the response of the sheet to it,
and we measured the coherence time of this total potential to be $128\,\mathrm{Myr}$.
This coherence time lies between $t_k = 79\,\mathrm{Myr}$ \eqref{eqn:t_k} and
$t_\mathrm{trap} \simeq 430\,\mathrm{Myr}$ \eqref{eqn:t_lib_CR},
so the stars respond to the external potential in the quasilinear regime.

To test equation~\eqref{eqn:friction_over_diffusion} we ran two sets of simulations,
which are identical except that the second set also has the external potential.
The external potential adds to the total power $P_\mathrm{tot}$ of the fluctuations but not to the
power $P_\mathrm{disc}$ that the discreteness of the particles produces,
so at fixed $N$ it lowers the ratio \eqref{eqn:friction_over_diffusion}.

\begin{figure*}
  \centering
  \includegraphics[width=0.99\textwidth]{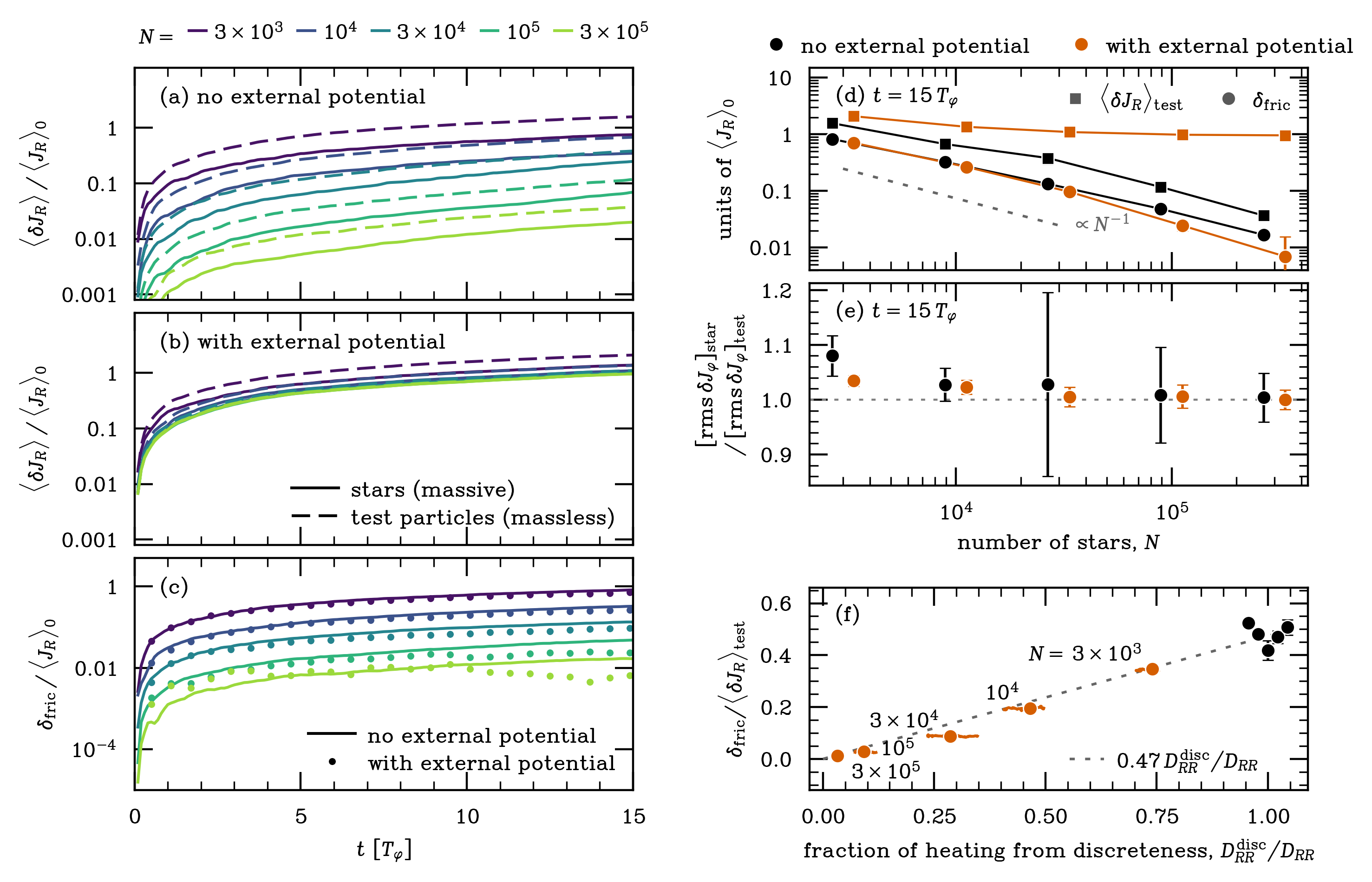}
  \caption{Dynamical friction in the shearing sheet.
  The massive particles are the `stars' and the tracers are the `test particles' of
  equation~\eqref{eqn:friction_offset}.
  Curves and symbols are averages over three realizations of the simulation with different random seeds for the initial conditions, and error bars show their standard deviation.
  In panels (a)--(c) colours give the number $N$ of massive particles.
  In panels (a) and (b) we plot the mean change $\langle\delta J_R\rangle$ in radial action of each
  population, in units of the initial mean $\langle J_R\rangle_0 = 1.12\,\mathrm{kpc\,km\,s^{-1}}$, for simulations without (a) and with (b) the external potential, while in panel (c) we plot the corresponding values of $\delta_\mathrm{fric}$ \eqref{eqn:friction_offset}. In panels (d)--(f) black symbols are the runs without the external potential and vermilion symbols are the runs with it. Panels (d) and (e) show results at the end of the simulations.
  In panel (d) we plot $\delta_\mathrm{fric}$ and $\langle\delta J_R\rangle_\mathrm{test}$, while in panel (e) we plot the rms $\delta J_\varphi$ of the massive particles divided by that of the
  tracers; in both we have shifted the black and the vermilion symbols apart in $N$ by a
  quarter, so that neither hides the other.
  In panel (f) we plot $\delta_\mathrm{fric}/\langle\delta J_R\rangle_\mathrm{test}$ as a function
  of the fraction $D^\mathrm{disc}_{RR}/D_{RR}$ of the heating that the discreteness of the
  particles causes.
  Each symbol is an average over the last three quarters of the runs at one $N$.
  The short line through each vermilion symbol shows how the two ratios changed over that time,
  and the bars on the black symbols show their scatter over that time.
  The black symbols all belong at $1.00$ on the horizontal axis but we have again spread them out for clarity, in order of increasing $N$ from left to right.
  The dotted line is the fit \eqref{eqn:friction_calibrated}.}
  \label{fig:friction}
\end{figure*}
In Figure~\ref{fig:friction}(a) we plot the results for the sheet without the external potential,
in which the massive particles produce all of the fluctuations.
From this panel we see that the tracers heat $1.5$ to $2.1$ times faster than the massive
particles at every $N$ that we ran.
This ratio does not approach unity as $N$ grows,
because ${\delta}_\mathrm{fric}$ and the heating both scale as $1/N$, as expected
\citep{Sellwood2012-ro,fouvry2015secular,roule2025long}.
In panel (b) we plot the results with the external potential,
and we see that the two populations now heat at very nearly the same rate.
In panel (c) we plot ${\delta}_\mathrm{fric}$.
From this panel we see that over the first few orbits ${\delta}_\mathrm{fric}$ is the same with
and without the external potential, to about ten per cent,
even though by then the external potential has multiplied the heating by a factor of a few.
The reason is that friction depends only on the power $P_\mathrm{disc}$ that the discreteness of
the particles produces.
The external potential therefore changes the denominator of
equation~\eqref{eqn:friction_over_diffusion} but not its numerator.
In panel (d) we see that with the external potential ${\delta}_\mathrm{fric}$ falls as $1/N$ over
two decades in $N$, whereas the heating of the tracers barely depends on $N$.
From panel (e) we see that friction does not make the stars migrate,
because the distribution function that we assumed has no gradient in angular momentum.

In panel (f) we test equation~\eqref{eqn:friction_over_diffusion} quantitatively.
On the horizontal axis we plot the fraction $D^\mathrm{disc}_{RR}/D_{RR}$ of the heating that the
discreteness of the particles causes.
We estimate this fraction as the heating rate of the tracers without the external potential
divided by that with the external potential, at the same $N$.
From this panel we see that treating a star as a test particle overestimates its heating rate by a
fraction $0.45\pm0.06$ without the external potential, with no trend over a factor of $100$ in
$N$.
With the external potential this fraction is smaller, in proportion to
$D^\mathrm{disc}_{RR}/D_{RR}$.
At every $N$, and at every time in the last three quarters of each run, the measurements lie
close to the
line
\begin{equation}
  \frac{{\delta}_\mathrm{fric}}{\langle{\delta} J_R\rangle_\mathrm{test}}
  \simeq 0.47 \,\frac{D^\mathrm{disc}_{RR}}{D_{RR}} .
  \label{eqn:friction_calibrated}
\end{equation}
The estimate of Appendix~\ref{app:friction_theory} therefore holds:
for a star in a real disc, friction changes the heating rate by about one part in $10^{4}$ or
less, and Simplification 2 of \S\ref{sec:assumptions} is safe.

\section{Self-averaging of transport by transient spirals}
\label{app:selfaveraging}

\begin{figure}
    \centering
    \includegraphics[width=\columnwidth]{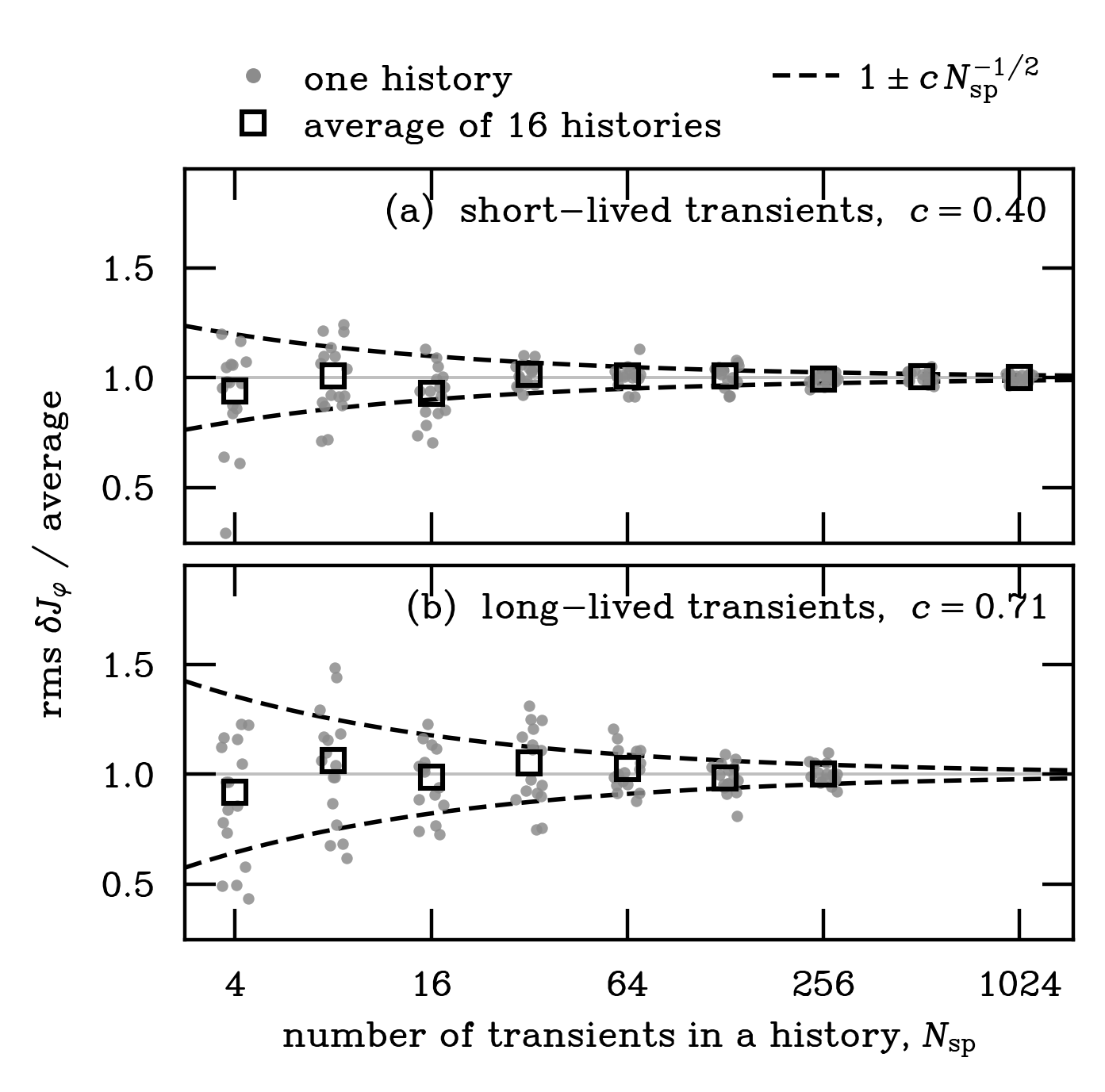}
    \caption{How much does the migration in one realization of a disc differ from the average over
    many realizations?
    In each panel we plot the rms $\delta J_\varphi$ at the end of a simulation as a grey dot, divided by its
    average over all realizations in that panel, as a function of the number
    $N_\mathrm{sp}$ of transients in the realization.
    The transients are short-lived in panel (a) and long-lived in panel (b).
    In each panel we lower the amplitude of the transients as $N_\mathrm{sp}$ grows,
    so that the average over realizations of the mean-square $\delta J_\varphi$ stays the same.
    Grey points are single realizations, and open squares are averages over the $16$ realizations at
    each $N_\mathrm{sp}$.
    Dashed lines show $1 \pm c\,N_\mathrm{sp}^{-1/2}$ \eqref{eqn:selfavg_scatter}.}
    \label{fig:selfavg}
\end{figure}

The theory of this paper predicts averages over all realizations of the fluctuating potential
(Assumption 2 of \S\ref{sec:assumptions}), whereas a galaxy is a single realization.
The average over realizations describes a single realization well when many independent fluctuations
move the stars that we follow.
For transient spirals the average might not describe a single realization well,
because a disc experiences only a finite number of transients:
between about ten and a hundred in the populations of \S\ref{sec:MW_numerical}.
Here we measure how far the migration in a single realization departs from the average over realizations.

We integrated the orbits of $4000$ stars with guiding radii of $7$--$9$\,kpc through
$N_\mathrm{sp}$ transients that do not overlap in time, as in Figure~\ref{fig:spiral_kernel}.
These simulations are controlled experiments, not models of a galaxy.
The transients are the two-armed spirals of \S\ref{sec:spiral_structure},
with random phases and with corotation radii distributed uniformly between $4$ and $12$\,kpc.
In one set of realizations the transients are short-lived
($\tau = 0.35$ rotation periods at corotation, the quasilinear regime),
and in the other set they are long-lived ($\tau = 1.4\,t_\mathrm{trap}$, the trapping regime).
Within each set we vary $N_\mathrm{sp}$ and the amplitude $\eta$ together,
so that the mean-square change $\langle(\delta J_\varphi)^2\rangle$ at the end of a realization,
averaged over realizations, stays the same.
A short-lived transient adds an amount proportional to $\eta^2$ to this mean-square change.
A long-lived transient carries a fraction $p \propto \eta^{1/2}$ of the stars across its
corotation radius \eqref{eqn:capture_probability}, each by an amount of order
$J_\mathrm{trap} \propto \eta^{1/2}$,
so it adds an amount proportional to $p\,J_\mathrm{trap}^2 \propto \eta^{3/2}$.
We therefore hold $N_\mathrm{sp}\eta^2$ fixed in the first set and $N_\mathrm{sp}\eta^{3/2}$ in the
second.
Fixing a mean-square change does not assume diffusion: the quantity is defined in any regime,
and with few long-lived transients the distribution of $\delta J_\varphi$ is far from a Gaussian.
We ran $16$ independent realizations for each $N_\mathrm{sp}$.

In Figure~\ref{fig:selfavg} we plot the rms $\delta J_\varphi$ at the end of every realization,
divided by its average over all of the realizations in the same set.
From this figure we see that the average over the $16$ realizations at each $N_\mathrm{sp}$
(squares) stays within $8$ per cent of the average over the whole set,
while $N_\mathrm{sp}$ changes by a factor of $64$ or more and $\eta$ by a factor of $16$.
This result confirms the two scalings with $\eta$.
However, the rms $\delta J_\varphi$ of a single realization scatters about the average by
\begin{equation}
    \frac{\mathrm{scatter\ of\ rms}\,\delta J_\varphi}{\mathrm{average}}
    \simeq \frac{c}{\sqrt{N_\mathrm{sp}}},
    \label{eqn:selfavg_scatter}
\end{equation}
with $c = 0.40$ for the short-lived transients and $c = 0.71$ for the long-lived ones
(dashed lines).
The reason is that $\langle(\delta J_\varphi)^2\rangle$ builds up in $N_\mathrm{sp}$ unequal steps,
one for each transient, whose size depends on where the transient's corotation radius falls
relative to the stars.
The steps vary by about as much as their mean,
so their sum scatters by a fraction $\sim N_\mathrm{sp}^{-1/2}$ of its mean,
and its square root by half of that.
According to equation~\eqref{eqn:selfavg_scatter}, the rms $\delta J_\varphi$ of a single realization
scatters by $10$ per cent when the realization has $16$ short-lived or $50$ long-lived transients,
and by $3$ per cent only when it has $170$ or $560$.
In the populations of Figure~\ref{fig:spiral_realizations} between $11$ and $116$ transients
reach their peaks during the run, and the transients overlap in time.
In that figure we see that the migration differs between the ten realizations of each population
by about $10$ per cent.
For the short-lived transients this is about three times what equation~\eqref{eqn:selfavg_scatter}
predicts, partly because the drift of the stars (\S\ref{sec:MW_conclusions}) differs more between
these realizations than between the realizations of this appendix.
For the two longer lifetimes the migration differs by about as much as
equation~\eqref{eqn:selfavg_scatter} predicts, or less.

The shape of the distribution of $\delta J_\varphi$ in a single realization also differs from that of
the average over realizations.
In the long-lived set with $N_\mathrm{sp} \leq 32$ the excess kurtosis of $\delta J_\varphi$
in a single realization is on average about half that of all $16$ realizations together,
and it is negative in about a third of the realizations (not shown).

If about twenty transients shaped the disc of the Milky Way,
we therefore cannot predict its migration to better than about $10$ per cent,
even if we knew the statistics of its spirals perfectly.
The scatter \eqref{eqn:selfavg_scatter} that we measured applies to stars that start within a range
of guiding radii $2$\,kpc wide, which feel mostly the same transients,
and to transients that are independent of one another.

\section{Constructing the impulsive-regime numerical experiments}
\label{app:impulsive_check}

The experiments of \S\ref{sec:white_noise_examples} and \S\ref{sec:dm-substructures} do not use the
particle-mesh codes of Appendix~\ref{app:friction}.
In these experiments we prescribe the fluctuating potential instead of letting the disc produce
it, so we can evaluate its force exactly.
We write the fluctuating potential as a sum of plane waves,
\begin{equation}
    \delta\phi(\bx,t) = \sum_{j} \big[a_j(t)\cos(\bk_j\cdot\bx) + b_j(t)\sin(\bk_j\cdot\bx)\big],
    \label{eqn:app_modesum}
\end{equation}
and we evaluate the force $-\p\delta\phi/\p\bx$ at the position of each star directly,
without a mesh or interpolation.
We place the wavenumbers $\vert\bk_j\vert$ on a logarithmic grid from $k_\mathrm{min}$ to
$k_\mathrm{max}$.
At each wavenumber we place $n_\mathrm{ang}=8$ waves whose directions we space evenly in angle,
starting from a random angle.
We give each wave a trapezoidal weight $w_j \propto \vert\bk_j\vert Q(\vert\bk_j\vert)$,
which we rescale slightly so that the sum over the waves equals the integral
$\int\md^2\bk\, k_ik_j Q$ exactly.
We make each $a_j$ and each $b_j$ an independent Ornstein--Uhlenbeck process with coherence time
$\tau_\mathrm{c}$ and stationary variance $w_j/(2\tau_\mathrm{c})$.
Then $\int\md s\,\langle
\partial_i\delta\phi(\bx,t)\,\partial_j\delta\phi(\bx,t+s)\rangle_\mathrm{ens}$ $= \int\md^2\bk\,
k_ik_jQ(\bk)$, which is exactly what
equations~\eqref{eqn:impulsive_Delta_vphivphi}--\eqref{eqn:impulsive_Delta_vRvR} require.
Because $\tau_\mathrm{c}$ is finite, the fluctuating potential is not exactly white noise.
We take $\tau_\mathrm{c} = 0.05\,R_0/V_0 = 0.22$\,Myr, which satisfies the condition
\eqref{eqn:white_noise_def} comfortably at every wavenumber that we include.

We advance each star exactly along its unperturbed epicycle,
and at each timestep we give the star the velocity kick that the fluctuating potential produces.
For each star we add a fixed random phase to every wave in equation~\eqref{eqn:app_modesum},
so that stars closer together than the longest wavelength do not all feel the same force.
Our main runs follow $N = 3000$ stars in a single realization of the fluctuating potential
for a time $3\,T_\varphi$, from an initial $\sigma_0 = 0.003\,V_0$.
The main runs have $\eta = 1.6\times10^{-8}$ and $k_\mathrm{ref} = 2\pi/(0.1R_0)$,
wavelengths between $0.1$ and $2\,R_0$, and a timestep $\md t = 0.00625\,R_0/V_0$.
For the marginal index $p=-4$ these values give $D_{\varphi\varphi} = 6.02\times10^{-4}\,R_0V_0^3$
and $d_{RR} = 1.60\times10^{-4}\,V_0^2$.
The runs of Figure~\ref{fig:scales}, in which we vary $k_\mathrm{min}$ or $k_\mathrm{max}$,
differ only in that $\eta = 1.6\times10^{-9}$ and $N = 1500$, and in that they last $T_\varphi$.

In the experiments with discrete perturbers (\S\ref{sec:dm-substructures};
Figures~\ref{fig:clouds} and \ref{fig:subhalo}) we advance the stars along their epicycles in the
same way, but we replace the fluctuating potential by $N_\mathrm{p}$ Plummer spheres of mass $m_\mathrm{p}$ and
scale radius $r_\mathrm{P}$.
The Plummer spheres move on straight lines through a periodic box,
with velocities that we draw from an isotropic Maxwellian distribution with dispersion
$\sigma_\mathrm{p}$ and zero mean in the frame of the sheet.
We truncate the force of each Plummer sphere beyond a distance $r_\mathrm{cut}$.
The subhalo runs of Figure~\ref{fig:subhalo} use $r_\mathrm{P} = 50$\,pc,
$r_\mathrm{cut} = 1$\,kpc and $\sigma_\mathrm{p} = \sigma_\mathrm{halo} = 150\,\mathrm{km\,s^{-1}}$;
the runs of Figure~\ref{fig:clouds} use $r_\mathrm{P} = 4$\,pc,
$r_\mathrm{cut} = 80$\,pc and the three values of $\sigma_\mathrm{p}$ given in its caption.
A perturber that passes a star on a straight line at impact parameter $b$ gives the star the
impulse
$\Delta v_\perp = 2Gm_\mathrm{p} b\ell/[v_\mathrm{rel}(b^2+r_\mathrm{P}^2)(b^2+r_\mathrm{P}^2+\ell^2)^{1/2}]$
with $\ell = (r_\mathrm{cut}^2-b^2)^{1/2}$.
If we integrate $\vert\Delta v_\perp\vert^2$ over the encounter rate
$n_\mathrm{p} v_\mathrm{rel}2\pi b\,\md b$, we recover equation~\eqref{eqn:chandrasekhar_second_moment} with
\begin{equation}
    \ln\Lambda = \frac{1}{r_\mathrm{cut}^2+r_\mathrm{P}^2}
    \int_0^{r_\mathrm{cut}}\frac{b^3(r_\mathrm{cut}^2-b^2)}{(b^2+r_\mathrm{P}^2)^2}\,\md b = 2.01
    \label{eqn:app_lnLambda}
\end{equation}
for the values above.
The familiar approximation $\ln(r_\mathrm{cut}/r_\mathrm{P}) - 1$ gives $2.00$ for the same values,
within one per cent of equation~\eqref{eqn:app_lnLambda}.
We use equation~\eqref{eqn:app_lnLambda} in our predictions,
because it describes the force law of the experiment exactly.
All of these runs have a timestep $\md t = 0.01\,R_0/V_0$.
The subhalo runs last $2\,T_\varphi$ and start from $\sigma_0 = 0.005\,V_0$,
with three independent realizations of the perturbers at each $m_\mathrm{p}$.
The cloud runs follow $1500$ stars for $24\,T_\varphi$ from $\sigma_0 = 8\,\mathrm{km\,s^{-1}}$,
with one realization of the perturbers at each $\sigma_\mathrm{p}$.
For the predictions of Figure~\ref{fig:clouds} we integrate
equation~\eqref{eqn:diffusion_general} with a finite-volume method on a grid of $260\times 200$
cells in $(J_\varphi, J_R)$, with implicit time steps.
A grid with $1.5$ times as many cells in each direction, with time steps half as long,
changes these predictions by less than $0.5$ per cent.

\label{lastpage}
\end{document}